\documentclass[twocolumn,twocolappendix]{aastex702}
\usepackage{lmodern}
\usepackage{amsmath}
\usepackage{mathtools}
\usepackage{multirow}
\usepackage[capitalise]{cleveref}
\usepackage{tabularx}
\usepackage{booktabs}
\usepackage{physics}
\usepackage{xspace}
\usepackage{dsfont}
\usepackage{xcolor}
\usepackage{subfig}
\usepackage[squaren]{SIunits}

\crefname{equation}{Equation}{Equations}
\Crefname{equation}{Equation}{Equations}

\addunit{\mass}{M_\odot}
\addunit{\Gpc}{Gpc}
\addunit{\massh}{\mathit{h}^{-1}M_\odot}
\addunit{\Mpch}{\mathit{h}^{-1}Mpc}
\addunit{\Mpc}{Mpc}
\addunit{\Gpch}{\mathit{h}^{-1}Gpc}
\addunit{\kpch}{\mathit{h}^{-1}kpc}
\addunit{\kms}{km\ s^{-1}}
\addunit{\invMpch}{\mathit{h}\ Mpc^{-1}}
\addunit{\GHz}{GHz}
\addunit{\sqamin}{arcmin^2}
\addunit{\sqdeg}{deg^2}

\usepackage{printlen}
\usepackage{scalefnt}
\newcommand\smaller[2][0.85]{{\scalefont{#1}#2}}

\newcommand{\FRONTIERE}{\mbox{Frontier-E}\xspace}

\newcommand{\LJ}{\mbox{Last Journey}\xspace}
\newcommand{\FARPOINT}{\mbox{Farpoint}\xspace}
\newcommand{\CRKHACC}{\smaller{CRK-HACC}\xspace}

\newcommand{\OPENCOSMO}{\textsc{OpenCosmo}\xspace}
\newcommand{\HACC}{\smaller{HACC}\xspace}
 
\newcommand{\CRKSPH}{\smaller{CRKSPH}\xspace}

\newcommand{\CLOUDY}{\smaller{CLOUDY}\xspace}

\newcommand{\FIIIRE}{\smaller{FIRE-3}\xspace}
\newcommand{\Illustris}{\smaller{Illustris}\xspace}
\newcommand{\IllustrisTNG}{\smaller{IllustrisTNG}\xspace}

\newcommand{\TNGTHREE}{TNG300\xspace}
\newcommand{\MTNG}{\smaller{MillenniumTNG}\xspace}
\newcommand{\MAGNETICUM}{\smaller{MAGNETICUM}\xspace}

\newcommand{\HORIZON}{\smaller{Horizon-AGN}\xspace}
\newcommand{\EAGLE}{\smaller{EAGLE}\xspace}
\newcommand{\BAHAMAS}{\smaller{BAHAMAS}\xspace}
\newcommand{\FLAMINGO}{\smaller{FLAMINGO}\xspace}
\newcommand{\COLIBRE}{\smaller{COLIBRE}\xspace}
\newcommand{\SIMBA}{\smaller{SIMBA}\xspace}
\newcommand{\UM}{\smaller{UniverseMachine}\xspace}

\newcommand{\ASTRID}{\smaller{ASTRID}\xspace}
\newcommand{\SLOW}{\smaller{SLOW}\xspace}
\newcommand{\OWLS}{\smaller{OWLS}\xspace}
\newcommand{\cOWLS}{\smaller{cosmo-OWLS}\xspace}
\newcommand{\MASSIVEBLACK}{\smaller{MassiveBlack-II}\xspace}
\newcommand{\CROCODILE}{\smaller{CROCODILE}\xspace}

\defcitealias{frontiere2023}{FRO23}
\defcitealias{frontiere2025mod}{FRO25}%

\begin{document}

\title{The \FRONTIERE Simulation: Exascale Hydrodynamics for Cosmological Surveys}

\author[0009-0005-8598-4292]{Nicholas~Frontiere}
\affiliation{CPS Division,  Argonne National Laboratory, Lemont, IL 60439, USA}
\affiliation{HEP Division, Argonne National Laboratory, Lemont, IL 60439, USA}
\email{nfrontiere@anl.gov}
\author[0000-0003-1406-0744]{J.D.~Emberson}
\affiliation{CPS Division, Argonne National Laboratory, Lemont, IL 60439, USA}
\email{jemberson@anl.gov}
\author[0000-0002-8469-4534]{Michael~Buehlmann}
\affiliation{CPS Division, Argonne National Laboratory, Lemont, IL 60439, USA}
\email{mbuehlmann@anl.gov}
\author[0000-0001-9592-4676]{Patricia~Larsen}
\affiliation{CPS Division, Argonne National Laboratory, Lemont, IL 60439, USA}
\email{prlarsen@anl.gov}
\author[0000-0002-7832-0771]{Salman~Habib}
\affiliation{CPS Division, Argonne National Laboratory, Lemont, IL 60439, USA}
\affiliation{HEP Division, Argonne National Laboratory, Lemont, IL 60439, USA}
\email{habib@anl.gov}
\author[0000-0003-1468-8232]{Katrin~Heitmann}
\affiliation{HEP Division, Argonne National Laboratory, Lemont, IL 60439, USA}
\email{heitmann@anl.gov}
\author[0000-0001-7772-0346]{Nesar~Ramachandra}
\affiliation{CPS Division, Argonne National Laboratory, Lemont, IL 60439, USA}
\affiliation{HEP Division, Argonne National Laboratory, Lemont, IL 60439, USA}
\email{nramachandra@anl.gov}
\author[0000-0002-4900-6628]{Claude--Andr\'e Faucher--Gigu\`ere}
\affiliation{Department of Physics and Astronomy and Center for Interdisciplinary Exploration and Research in Astrophysics (CIERA), Northwestern University, Evanston, IL 60201, USA}
\email{cgiguere@northwestern.edu}

\begin{abstract}

We present the first scientific results from \FRONTIERE, a four-trillion-particle cosmological hydrodynamic simulation evolved to $z=0$ in a 4.656 Gpc box using the \CRKHACC framework. By jointly evolving gas and dark matter, \FRONTIERE extends the study of baryonic effects on cosmic structure to the volume and statistical reach previously attained only by the largest gravity-only simulations. Encompassing over $550{,}000$ galaxy clusters with $M_{500c}>10^{14}\,M_\odot$, including more than $2{,}000$ above $10^{15}\,M_\odot$, the large domain enables detailed characterization of the highest-mass systems, where sampling has historically been limited. The adopted astrophysical model yields group and cluster gas profiles and scaling relations that are consistent with low-redshift observations, as well as a resolved galaxy population that broadly reproduces observed abundances and stellar mass assembly. Using a matched gravity-only realization, we quantify how baryonic physics modifies matter clustering, halo populations, and assembly histories throughout this multi-gigaparsec volume. For survey applications, we construct a full-sky lightcone containing 50.2 trillion particle records, identify halos and galaxies directly from its particle distribution, and generate high-resolution maps of X-ray emission, the thermal and kinetic Sunyaev--Zel'dovich effects, and gravitational lensing. The resulting catalogs and maps connect simulated cosmic structures to multi-wavelength observables, supporting the development of realistic mock surveys and cross-correlation studies.

\end{abstract}

\keywords{{\centering cosmology: theory -- galaxies: clusters: general -- galaxies: evolution -- galaxies: formation --\\ large-scale structure of universe -- methods: numerical\endgraf}}

\section{Introduction} \label{sec:intro}
Modern wide-field cosmological surveys map the distribution of matter and galaxies across extremely large regions of the Universe with high precision. Interpreting these observations depends on theoretical models capable of reproducing the statistical properties and complex clustering of cosmic structure, as well as generating synthetic realizations of the entire sky. These demands place stringent requirements on numerical simulations. In particular, such calculations must span cosmologically representative volumes while simultaneously maintaining sufficient mass resolution to resolve the halos hosting faint galaxies. Satisfying both constraints calls for simulations extending over gigaparsec scales with particle masses of order $10^8$–$10^9\,M_\odot$, implying trillions of resolution elements \citep{battaglia2020}.

Simulations operating in this regime play a distinct role within the broader landscape of cosmological modeling. Their extreme computational cost means that only a small number of such “hero” calculations can typically be performed, and they complement the more numerous simulations carried out in smaller volumes to explore galaxy formation physics or sample cosmological parameter space. Rather than sweeping across many models, survey-scale simulations aim to produce realizations of the Universe large enough to capture the full statistical properties of structure formation across cosmological volumes. This allows robust predictions for statistical measures such as galaxy clustering and cluster abundance, as well as detailed studies of individual systems, including massive galaxy clusters and other rare objects that are poorly sampled in smaller computational domains. In this role, they enable the construction of synthetic observations and realistic sky maps that can be directly compared with astronomical data and inform analysis pipelines. These simulations thus provide an opportunity to test the consistency of the underlying physical model across a broad range of observables.

Gravity-only simulations first achieved the combination of volume and resolution required for modern survey-scale predictions. Several numerical campaigns have evolved trillions of particles in multi-gigaparsec domains, including the Euclid Flagship \citep{potter2017pkdgrav3}, Outer Rim \citep{heitmann2019}, Last Journey \citep{heitmann2021}, and Uchuu \citep{ishiyama2021uchuu} simulations. These efforts play an important role in modeling the large-scale distribution of dark matter and generating mock galaxy catalogs for survey analysis. However, gravity-only simulations omit the baryonic processes that shape galaxy formation and can modify the matter distribution on smaller scales \citep{vandaalen2011,chisari2019}.

Cosmological hydrodynamic simulations account for these effects by simultaneously evolving dark matter and gas while incorporating sub-resolution prescriptions for galaxy formation processes such as star formation and feedback (see \citealp{vogelsberger2020} for a review). Among the largest-volume efforts to date are the \MTNG \citep{pakmor2023}, \MAGNETICUM \citep{bocquet2016,dolag2025}, and \FLAMINGO \citep{schaye2023flamingo} simulations. The inclusion of baryonic physics comes at a significant computational cost, with workloads typically exceeding those of equivalent gravity-only calculations by more than an order of magnitude. As a result, previous hydrodynamic simulations have been unable to reach the trillion-particle scales achieved by the largest gravity-only simulations.

The emergence of exascale computing platforms provides a path toward overcoming this limitation. Modern leadership-class supercomputers increasingly rely on GPU-based architectures, which offer the throughput necessary to evolve trillions of resolution elements within practical runtimes, but also require hydrodynamic solvers capable of scaling efficiently on massively parallel accelerator hardware.

\begin{figure}
    \centering
    \includegraphics[width=\linewidth]{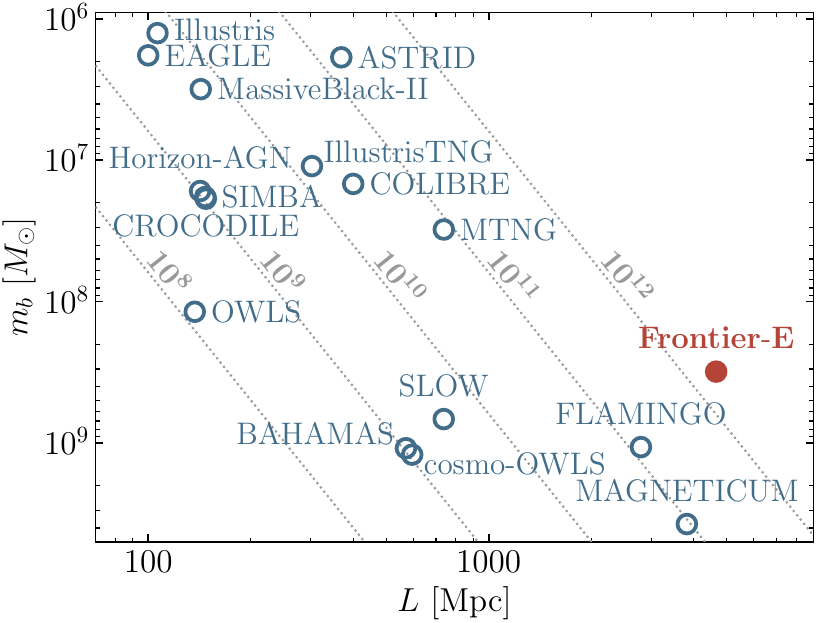}
    \caption{Comparison of baryonic mass resolution and box size for large-volume ($L \geq 100\;\Mpc$) cosmological hydrodynamic simulations from the literature. Diagonal dotted lines indicate constant total baryon particle counts. For campaigns with multiple runs, we show the highest-resolution configuration at the largest box size that was evolved to $z = 0$. The comparison includes \OWLS (L100N512; \citealt{schaye2010owls}), \cOWLS \citep{lebrun2014cosmoowls}, \HORIZON \citep{dubois2014}, \Illustris \citep{Vogelsberger2014}, \EAGLE (L100N1504; \citealt{schaye2015eagle}), \MASSIVEBLACK \citep{khandai2015}, \BAHAMAS \citep{mccarthy2017bahamas}, \IllustrisTNG (\TNGTHREE; \citealt{nelson2019}), \SIMBA (m100n1024; \citealt{dave2019}), \MTNG (MTNG740; \citealt{pakmor2023}), \FLAMINGO (L2p8\_m9; \citealt{schaye2023flamingo}), \SLOW (SLOW-FP1536; \citealt{hernandez-martinez2024slow}), \MAGNETICUM (Box0; \citealt{dolag2025}), \ASTRID \citep{zhou2026astrid}, \CROCODILE (L100N1024; \citealt{zhang2025crocodile}), and \COLIBRE (L400m7; \citealt{schaye2026}). For \HORIZON, the plotted mass resolution is taken to be the mean initial gas mass per cell of the uniform base grid. \FRONTIERE extends cosmological hydrodynamics to the trillion-particle regime through its combination of volume and mass resolution.}
    \label{fig:simres}
\end{figure}

\begin{table*}[!t]
\centering
\caption{Overview of the scientific analyses presented in \FRONTIERE.}
\label{tab:science_overview}
\footnotesize

\begin{minipage}{\textwidth}
\setlength{\parindent}{0pt}
\setlength{\parskip}{0pt}

\newcommand{\FEhead}[1]{\noindent\textbf{#1}\par}
\newcommand{\FEentry}[2]{%
    \noindent\makebox[\linewidth][s]{%
        \hspace*{1.2em}#1\hfill#2}\par}

\hrule height \heavyrulewidth
\vspace{7pt}

\newsavebox{\FEbodybox}
\sbox{\FEbodybox}{%
\begin{minipage}[t]{\dimexpr0.5\linewidth-2.65em\relax}
\setlength{\parskip}{0pt}
\setlength{\baselineskip}{12pt}

\FEhead{Simulation and calibration (Sections~\ref{sec:intro}--\ref{sec:sim})}

\FEentry{Simulation scale and particle lightcone}{Figures~\ref{fig:simres}--\ref{fig:sim}}
\FEentry{Galaxy and gas profile calibration}{Figures~\ref{fig:gsmf}--\ref{fig:rhogasprofile}}
\FEentry{Matter power spectrum comparison}{Figure~\ref{fig:powerresponse}}
\FEentry{Integrated analysis framework}{Figure~\ref{fig:analysis_products}}

\vspace{0.8ex}

\FEhead{Galaxy properties and evolution (Section~\ref{sec:galaxy})}

\FEentry{Stellar and black hole growth}{Figure~\ref{fig:cosmic_growth}}
\FEentry{Scaling relations and demographics}{Figure~\ref{fig:galaxy_properties}}
\FEentry{Star formation rate distributions}{Figure~\ref{fig:sfr2d}}

\vspace{0.8ex}

\FEhead{Groups and clusters (Section~\ref{sec:clusters})}

\FEentry{Cluster census}{Table~\ref{tab:cluster_counts}}
\FEentry{Rare merging systems}{Figure~\ref{fig:rare_cluster}}
\FEentry{Gas and stellar mass fractions}{Figure~\ref{fig:fgas}}
\FEentry{X-ray and SZ scaling relations}{Figures~\ref{fig:cluster_scaling}--\ref{fig:lx_mstar}}
\FEentry{Evolution of intracluster gas profiles}{Figure~\ref{fig:icm_profiles}}

\end{minipage}%
\hspace{4.4em}
\begin{minipage}[t]{\dimexpr0.5\linewidth-1.75em\relax}
\setlength{\parskip}{0pt}
\setlength{\baselineskip}{12pt}

\FEhead{Baryonic effects on structure (Section~\ref{sec:baryonic_structure})}

\FEentry{Matter power spectrum and bispectrum}{Figures~\ref{fig:power}--\ref{fig:bispec}}
\FEentry{Halo abundance and mass shifts}{Figures~\ref{fig:hmf}--\ref{fig:massratio}}
\FEentry{Halo bias and sample selection}{Figure~\ref{fig:halobias}}
\FEentry{Halo concentration--mass relation}{Figure~\ref{fig:cmr}}
\FEentry{Halo infall mass functions}{Figure~\ref{fig:infall_hmf}}
\FEentry{Galaxy merger hierarchies}{Figure~\ref{fig:infall_gmf}}

\vspace{1.6ex}

\FEhead{Lightcone observables (Section~\ref{sec:lightcone})}

\FEentry{Lightcone cluster census}{Figure~\ref{fig:LC_cluster_counts}}
\FEentry{Multi-wavelength sky maps}{Figures~\ref{fig:combined_maps}--\ref{fig:big_maps}}
\FEentry{Angular auto- and cross-power spectra}{Figure~\ref{fig:angular_spectra}}
\FEentry{Aperture measurement geometry}{Figure~\ref{fig:aperture_example}}
\FEentry{Projected cluster scaling relations}{Figure~\ref{fig:aperture_total}}
\FEentry{Correlations among observables}{Figure~\ref{fig:residual_correlations}}
\FEentry{Individual line-of-sight configurations}{Figure~\ref{fig:outliers}}

\end{minipage}%
}

\noindent\makebox[0pt][l]{%
    \hspace*{\dimexpr0.5\linewidth-0.175pt\relax}%
    \raisebox{-\dp\FEbodybox}[0pt][0pt]{%
        \rule{0.35pt}{\dimexpr\ht\FEbodybox+\dp\FEbodybox\relax}}}%
\usebox{\FEbodybox}\par

\vspace{7pt}
\hrule height \lightrulewidth
\vspace{7pt}

\setlength{\baselineskip}{12pt}

\FEhead{Appendices}

\noindent\makebox[\linewidth][s]{%
    \hspace*{1.2em}%
    Appendix~\ref{app:analysis}: Analysis methods\hfill
    Appendix~\ref{app:lensing_validation}: Lensing power spectra
    (Figures~\ref{fig:lensing_validation}--\ref{fig:lensing_response})\hfill
    Appendix~\ref{app:correlationfunction}: BAO clustering
    (Figure~\ref{fig:cfunction})}%
\par

\vspace{7pt}
\hrule height \heavyrulewidth

\end{minipage}
\end{table*}

In this work we present the first scientific results from the Frontier Exascale simulation (\FRONTIERE), a cosmological hydrodynamic simulation designed to operate in this regime. \FRONTIERE was run on the Frontier supercomputer\footnote{\url{https://www.olcf.ornl.gov/frontier/}} and evolved four trillion dark matter and baryonic particles in a $\unit{4.656}{\Gpc}$ box, reaching the trillion-particle class previously achieved only by the largest gravity-only simulations. By particle count, \FRONTIERE\ is more than an order of magnitude larger than any previous cosmological hydrodynamic simulation evolved to $z=0$, achieving both a larger volume and finer mass resolution than earlier multi-gigaparsec runs (Figure~\ref{fig:simres}). The numerical methods and subgrid physics models employed in the simulation are described in \citet{frontiere2023} and \citet{frontiere2025mod} (hereafter \citetalias{frontiere2023} and \citetalias{frontiere2025mod}), while the performance characteristics and scaling on the Frontier system are presented in \citet{frontiere2025GB}.

We assess the physical realism of the galaxy and cluster populations in \FRONTIERE, quantify the effects of baryonic physics on cosmic structure, and demonstrate its capabilities for survey-scale predictions. These analyses draw on an extensive set of interlinked data products, including snapshot halo and galaxy catalogs, merger trees and substructure tracking, and a full-sky particle lightcone from which high-resolution maps of X-ray emission, the thermal (tSZ) and kinetic (kSZ) Sunyaev--Zel'dovich effects, and gravitational lensing are constructed. Derived from the same cosmological realization, these products support self-consistent studies of structure formation, as well as individual and joint analyses of observational probes, including their cross-correlations.

The remainder of this paper is organized as follows. Section~\ref{sec:sim} describes the simulation setup, numerical framework, subgrid physics, calibration, and data products. Section~\ref{sec:galaxy} examines the properties and evolution of the galaxy population, while Section~\ref{sec:clusters} characterizes the baryonic content, observable scaling relations, and intracluster gas profiles of groups and clusters. In Section~\ref{sec:baryonic_structure}, we use a matched gravity-only realization to investigate the effects of baryonic physics on matter clustering, halo populations and structure, and hierarchical assembly. Section~\ref{sec:lightcone} presents the multi-wavelength sky maps constructed from the full-sky particle lightcone and examines their angular power spectra and aperture measurements centered on individual halos. Finally, Section~\ref{sec:conclude} summarizes the main findings and discusses future applications.

The appendices provide additional methodological details and supporting analyses. Appendix~\ref{app:analysis} describes the construction of the snapshot and lightcone data products. In Appendix~\ref{app:lensing_validation}, we demonstrate the numerical accuracy of the gravitational lensing calculation down to sub-arcminute scales and examine the baryonic response of the convergence power spectrum. Appendix~\ref{app:correlationfunction} uses measurements of matter clustering on baryon acoustic oscillation (BAO) scales to illustrate the statistical precision afforded by the large simulation volume. For reference, Table~\ref{tab:science_overview} provides an overview of the scientific analyses and corresponding figures.

\section{Simulation}\label{sec:sim}

The \FRONTIERE simulation evolved $2\times12600^3$ particles, equally divided between dark matter and baryons, in a $\unit{3.15}{\Gpch}$ comoving box from redshift $z = 200$ to $z=0$. Initial conditions were generated using the Zel'dovich approximation \citep{zel1970,Doroshkevich1980,klypin1983}, with the two species displaced from uniform meshes offset by half the mean interparticle separation in each dimension to reduce spurious particle coupling \citep{Yoshida2003}. A single random realization of the total matter density field, computed from the backscaled $z = 0$ CAMB \citep{lewis2000} transfer function, was used to initialize both species. This approach avoids large-scale biased growth associated with using species-specific transfer functions \citep{Angulo2013, bird2020, hahn2021, liu2023}. Baryons were initialized with a uniform temperature of $\unit{847}{K}$, chosen such that adiabatic cooling recovers the cosmic microwave background (CMB) temperature at the thermal decoupling epoch of $z = 129$. The simulation adopts the Planck 2018 cosmology \citep{Planck2018}, with parameters ($\Omega_c$, $\Omega_b$, $\sigma_8$, $n_s$, $h$) = ($0.26067$, $0.04897$, $0.8102$, $0.9665$, $0.6766$), where $\Omega_m=\Omega_c+\Omega_b=0.30964$. The corresponding particle mass resolutions are $m_{\rm cdm}=\unit{1.13\times10^9}{\massh}$ and $m_{\rm bar}=\unit{2.12\times10^8}{\massh}$. The gravitational softening is set to a comoving length of $10$\,\kpch\ and capped at $6$\,\kpch\ in proper units.

\begin{figure*}[ht!]
    \centering
    \includegraphics[width=\textwidth]{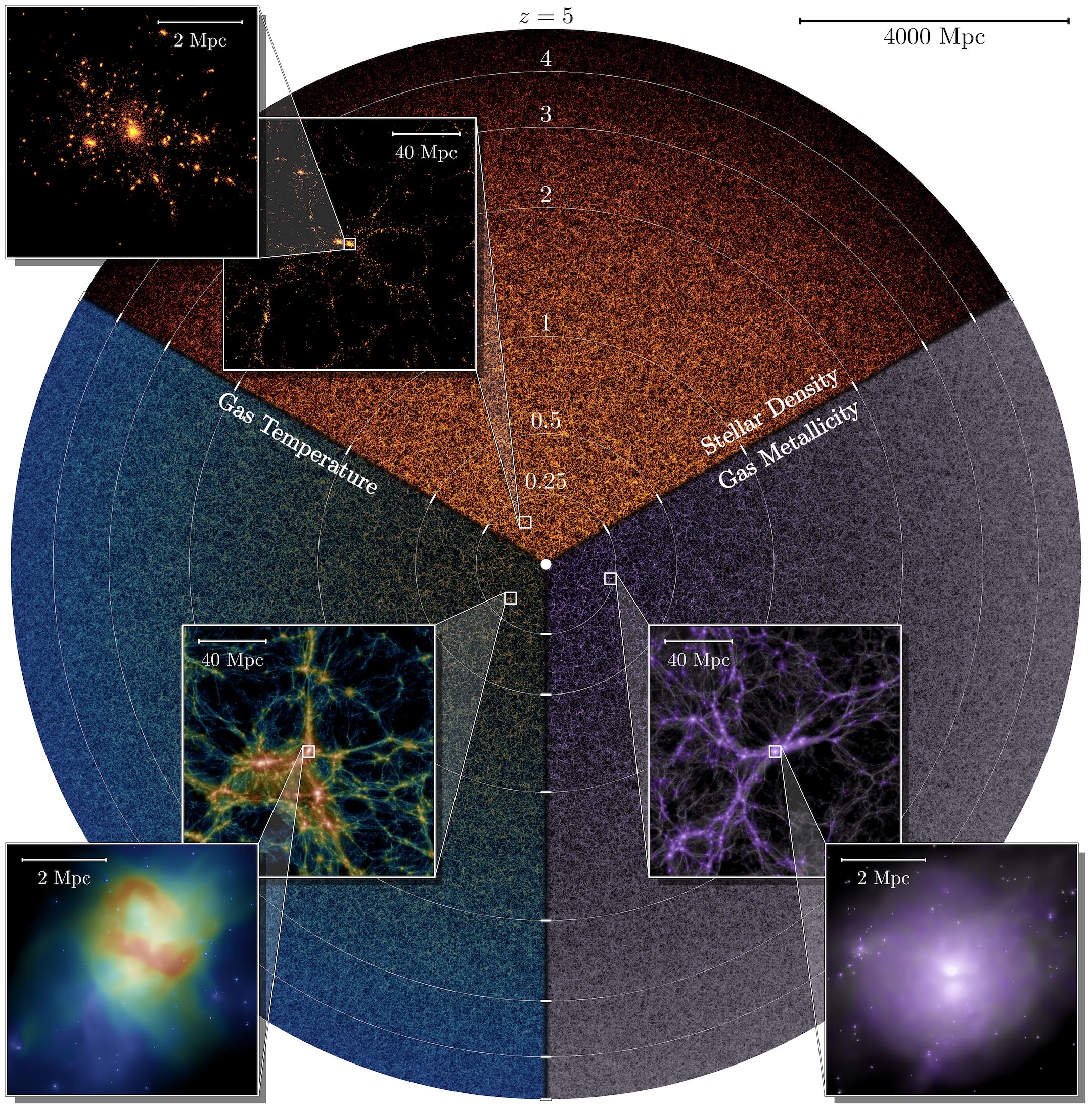}
    \caption{Slice of thickness \unit{12}{Mpc} through the \FRONTIERE\ particle lightcone, which contains 50.2 trillion particle records. The three sectors show the stellar density (top), gas temperature (left), and gas metallicity (right). Concentric circles centered on the observer indicate redshift, illustrating the evolution of the universe toward higher temperatures, increasing metal content, and stronger stellar clustering at late times. In each sector, two successive $25\times$ zoom-ins highlight individual massive \unit{\sim10^{15}}{M_\odot} clusters at low redshift. The views span the $\sim16\,{\rm Gpc}$ comoving lightcone diameter down to megaparsec scales.}
    \label{fig:sim}
\end{figure*}

During the simulation evolution, particles were recorded in situ as they intersected a full-sky lightcone extending to $z=5$. While snapshots capture the matter distribution within the simulation volume at selected epochs, the lightcone traces the evolution of cosmic structure across redshift, providing the foundation for synthetic sky maps and mock survey analyses (Section~\ref{sec:lightcone}). The completed lightcone contains $50.2$ trillion particle records, with a thin slice visualized in \Cref{fig:sim}. A matched gravity-only simulation was also evolved with the same box size, cosmology, initial density realization, redshift range, and gravitational softening, using $12600^3$ particles of mass $\unit{1.34\times10^9}{\massh}$. Both simulations generated the same set of snapshot and lightcone outputs, enabling direct comparisons throughout this work to isolate the effects of baryonic physics.

\subsection{Numerical Framework and Subgrid Physics}\label{sec:subgrid}

\FRONTIERE\ uses the \CRKHACC\ framework, which couples the \HACC\ N-body gravity solver \citep{habib2016hacc} with a conservative reproducing-kernel smoothed particle hydrodynamics (\CRKSPH) method for modeling gas dynamics (\citealp{frontiere2017}; \citetalias{frontiere2023}). The gravity solver employs a hybrid TreePM approach, combining a spectral particle-mesh method for long-range forces with a tree-based solver for short-range interactions. Hydrodynamics is evolved using a higher-order formulation that improves kernel accuracy while maintaining exact conservation of mass, momentum, and energy. The method provides an accurate treatment of fluid mixing and viscosity without the need for artificial conductivity and has been shown to produce results consistent with adaptive mesh refinement (AMR) codes in cosmological fluid simulations \citep{chabanier2023}. The combined dark matter and baryonic solver is optimized for GPU-accelerated architectures and is designed to efficiently scale to trillions of resolution elements \citep{frontiere2025GB}.

\begin{figure*}[htp]
\centering
\includegraphics[width=0.95\textwidth]{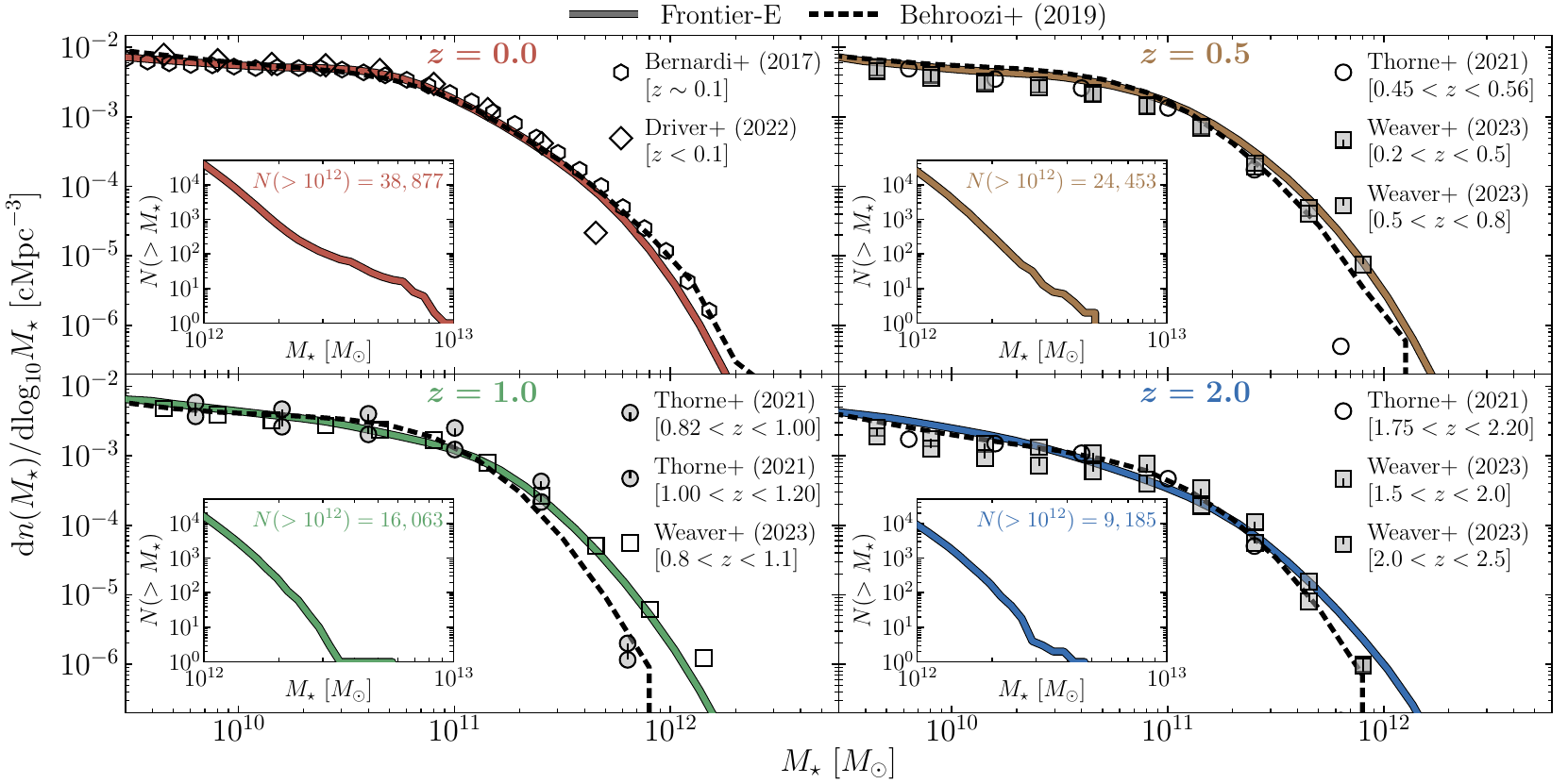}
\caption{Galaxy stellar mass function measured from \FRONTIERE\ at redshifts $z=0$, $0.5$, $1$, and $2$, using stellar masses within a 50~pkpc aperture. Colored solid curves show the simulation results, while black dashed curves trace the empirical predictions from the \UM\ model \citep{behroozi2019}, which served as the reference calibration target for the evolving GSMF. Observational measurements from \citet{bernardi2017} and \citet{driver2022} are included at low redshift, and those from \citet{thorne2021} and \citet{weaver2023} at higher redshifts, with the corresponding redshift intervals indicated in each case. The inset panels display cumulative galaxy counts as a function of stellar mass, with the totals for $M_\star>10^{12}\,M_\odot$ annotated. The \FRONTIERE\ results closely follow both the calibration target and the observations while extending the GSMF far into the rare, high-mass tail.}
\label{fig:gsmf}
\end{figure*}

The effects of unresolved astrophysical processes are modeled through a set of subgrid prescriptions operating below the resolution scale of the simulation. Radiative cooling and heating are calculated assuming optically thin gas in photoionization equilibrium with a spatially uniform, time-dependent ultraviolet background \citep{faucher2020}. In this model, hydrogen and He~II reionization occur at $z_{\rm rei,HI}=7.8$ and $z_{\rm rei,HeII}=3.5$, respectively. Metal-line cooling is incorporated through tabulated rates from \CLOUDY version~17.02 \citep{ferland2017}\footnote{\url{https://gitlab.nublado.org/cloudy/cloudy/-/wikis/home}}, following an approach similar to \citet{wiersma2009effect}. Star formation is implemented using a multiphase interstellar medium (ISM) model, with stochastic conversion of gas into stars tied to a local star formation timescale \citep{springel2003cosmological}. The subsequent evolution of the stellar population contributes to chemical enrichment, with rates consistent with the \FIIIRE\ model \citep{hopkins2023fire}.

Feedback from stars and black holes is modeled using kinetic galactic winds and active galactic nucleus (AGN) prescriptions similar to those implemented in \IllustrisTNG. The launch velocities of decoupled galactic wind particles follow a scaling relation based on the local dark matter velocity dispersion \citep{pillepich2018}. Black holes are seeded in galaxies and grow through gas accretion, with feedback implemented in both thermal and kinetic modes \citep{weinberger2017}. A full description of the subgrid model implementation is given in \citetalias{frontiere2025mod}.

\subsection{Calibration}\label{sec:calib}

Subgrid treatments introduce a set of model parameters that influence the predictions of the simulation. As discussed in \citetalias{frontiere2025mod}, many of these inputs are fixed by the adopted physical model and numerical considerations, while five parameters controlling galactic winds and AGN feedback are treated as free calibration variables. Selected observational constraints are then used to tune these remaining parameters. Table~2 of \citetalias{frontiere2025mod} provides the full set of parameter definitions and corresponding values for \FRONTIERE.

The calibration draws on measurements spanning galaxy and cluster scales, including the galaxy stellar mass function (GSMF) over the redshift range $0<z<2$, the gas fractions of groups and clusters, and the radial gas density profiles of massive clusters. As shown in the companion emulation study \citep{ramachandra2026}, no single parameter choice for the current \CRKHACC\ model simultaneously reproduces all three calibration targets. In particular, stronger kinetic feedback is favored by the observed gas fractions of groups and low-mass clusters, while weaker feedback yields more realistic gas density profiles in massive clusters. Related trade-offs have also emerged in recent work, where more ejective feedback models that reduce halo gas fractions can substantially modify cluster thermodynamic profiles and group-scale X-ray scaling relations \citep[e.g.,][]{braspenning2024,li2023,hough2024,eckert2026}. These modeling uncertainties also have implications for cosmological inference: the stronger feedback favored by recent kSZ measurements can alleviate discrepancies in matter clustering inferred from cosmic shear, but has comparatively little impact on the discrepancies between predicted and observed tSZ power spectra on large angular scales \citep{mccarthy2025}.

For the fiducial \CRKHACC\ model used in \FRONTIERE, we therefore adopt the parameter set that reproduces the evolving GSMF and uses the weaker kinetic feedback favored by the radial gas density profiles of massive clusters. This choice is particularly relevant, as producing realistic predictions for cluster observables is a central scientific aim of the simulation, given the statistical reach afforded by its large domain. The parameter set was validated at the same mass resolution in the \mbox{$L = 256\; \Mpch$} simulation analyzed in \citetalias{frontiere2025mod} before being applied to the full \FRONTIERE\ volume.

\Cref{fig:gsmf} shows the GSMF measured from \FRONTIERE\ at redshifts $z=0$, $0.5$, $1$, and $2$, using stellar masses within an aperture of 50 proper kiloparsecs (pkpc). We compare these results with the empirical predictions from the \UM\ model \citep{behroozi2019}, which provided the reference calibration target for the evolving GSMF. At low redshift, we also draw on observations from the SDSS and GAMA surveys reported by \citet{bernardi2017} and \citet{driver2022}, respectively. At higher redshifts, we include measurements from the DEVILS survey \citep{thorne2021} and the COSMOS2020 catalog \citep{weaver2022,weaver2023}, using the available redshift bins that overlap or bracket each simulation snapshot. Throughout this work, observational quantities that depend on the adopted stellar initial mass function (IMF) are converted to a Chabrier IMF \citep{chabrier2003} where necessary.

At each epoch, the \FRONTIERE\ GSMF closely follows the \UM\ prediction and observational measurements over the mass range directly probed by current surveys, reproducing both the characteristic knee and the decline toward high stellar masses. The large volume extends the GSMF measurement far into the rare, high-mass tail. The inset panels quantify this reach through cumulative galaxy counts, showing $38{,}877$, $24{,}453$, $16{,}063$, and $9{,}185$ galaxies with \mbox{$M_\star>10^{12}\,M_\odot$} at $z=0$, $0.5$, $1$, and $2$, respectively.

\begin{figure}[t]
    \centering
    \includegraphics[width=\linewidth]{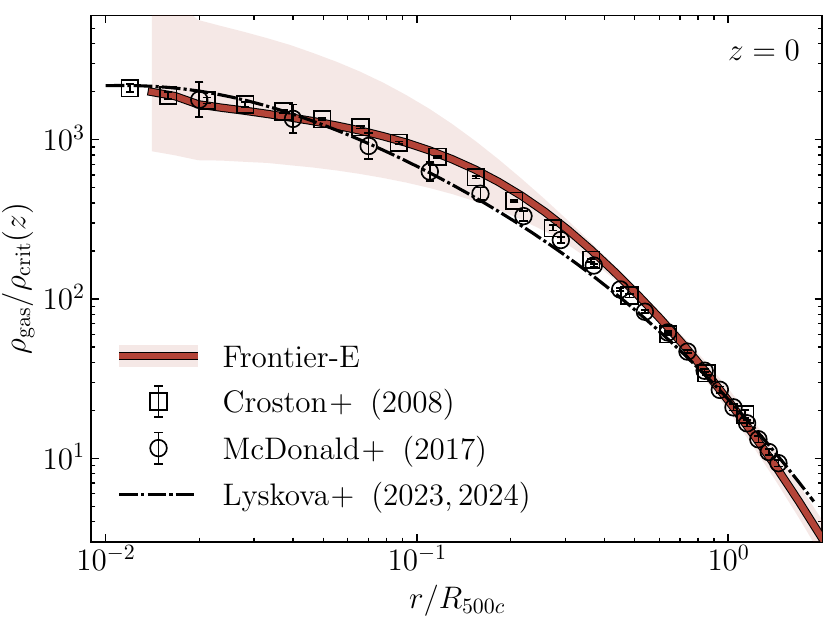}
    \caption{Median intracluster gas density profile measured from \FRONTIERE\ at $z=0$ for $63{,}713$ halos with $10^{14.5}<M_{500c}/M_\odot<10^{15}$. Gas density is normalized by the critical density $\rho_{\rm crit}(z)$ and radius by $R_{500c}$. The shaded region indicates the 16th--84th percentile range of the cluster population. The comparison includes measurements from \citet{croston2008} restricted to the same mass interval, alongside the profile from \citet{mcdonald2017} and the corrected fitting function from \citet{lyskova2023,lyskova2024}. The \FRONTIERE\ curve is in good agreement with the range spanned by the observational measurements, consistent with the adopted cluster-scale calibration.}
    \label{fig:rhogasprofile}
\end{figure}

\Cref{fig:rhogasprofile} shows the median intracluster gas density profile measured from \FRONTIERE\ at $z=0$ for halos with $10^{14.5}<M_{500c}/M_\odot<10^{15}$. We denote by $M_{\Delta c}$ the mass enclosed within $R_{\Delta c}$, where the mean interior density is $\Delta$ times the critical density $\rho_{\rm crit}(z)$. We compare this profile with measurements from the REXCESS survey of \citet{croston2008}, the low-redshift \textit{Chandra} sample of \citet{mcdonald2017}, and the corrected fitting function for the SRG/\textit{eROSITA} all-sky survey stack of \citet{lyskova2023,lyskova2024}. The \citet{mcdonald2017} profile, derived from 27 massive low-redshift clusters drawn from the \citet{vikhlinin2009} sample, provided the primary cluster gas density reference for the calibration described in \citetalias{frontiere2025mod} and \citet{ramachandra2026}. 

For the \citet{croston2008} comparison, we restrict the observational sample to the same mass interval as the simulated halos and convert the reported electron densities ($n_e$) to gas mass density ($\rho_{\rm gas}$) using $\rho_{\rm gas}=\mu_e m_p n_e$, where $m_p$ is the proton mass and $\mu_e=1.14$ is the mean molecular weight per free electron. The \citet{lyskova2023,lyskova2024} curve uses the same $\mu_e$, with the fitted proton number density ($n_p$) converted using $n_e=n_p/0.83$. The \FRONTIERE\ sample of $63{,}713$ halos enables a statistically precise measurement of the median gas density profile. The simulated prediction is consistent with the range spanned by the observational measurements and follows the mass-matched \citet{croston2008} measurements particularly closely.

\begin{figure}[t]
    \centering
    \includegraphics[width=\linewidth]{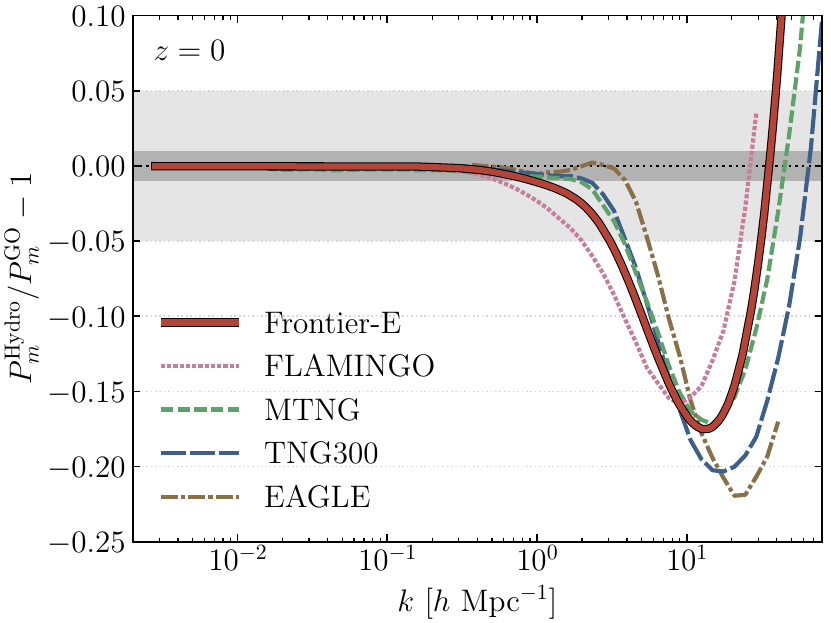}
    \caption{Fractional change in the total matter power spectrum at $z=0$ induced by baryonic physics, relative to the corresponding gravity-only simulation. The dark and light gray bands indicate deviations of $\pm1\%$ and $\pm5\%$, respectively. The \FRONTIERE\ response is compared with predictions from the \FLAMINGO\ (L2p8\_m9; \citealt{schaye2023flamingo}), \MTNG\ (MTNG740; \citealt{pakmor2023}), \TNGTHREE\ \citep{springel2018tng}, and \EAGLE\ (L100N1504; \citealt{hellwing2016}) simulations. The \FRONTIERE\ curve lies within the range of these predictions, most closely matching \MTNG\ in both the location and depth of the baryonic suppression minimum.}
    \label{fig:powerresponse}
\end{figure}

To place the fiducial model in a broader cosmological context, \Cref{fig:powerresponse} shows the fractional change in the total matter power spectrum at $z=0$ relative to the matched gravity-only simulation. We compare this response with predictions from the \FLAMINGO\ \citep{schaye2023flamingo}, \MTNG\ \citep{pakmor2023}, \TNGTHREE\ \citep{springel2018tng}, and \EAGLE\ \citep{hellwing2016} simulations. Although the matter power spectrum was not used as a calibration target, it provides a compact measure of the net redistribution of matter produced by the adopted baryonic model. The \FRONTIERE\ result falls within the spread of these predictions and closely follows \MTNG\ across the suppression regime, including both the scale and amplitude of the minimum. This similarity is qualitatively consistent with their comparable mass resolutions and the fact that several key elements of the \CRKHACC\ subgrid model were drawn from the \IllustrisTNG framework, including the treatments of galactic winds and two-mode thermal and kinetic AGN feedback. These elements were nevertheless implemented and calibrated independently in \CRKHACC. The scale and redshift dependence of the baryonic response is examined in greater detail in Section~\ref{subsec:matter_stats}.

\begin{figure*}[htp]
    \centering
    \includegraphics[width=0.95\textwidth]{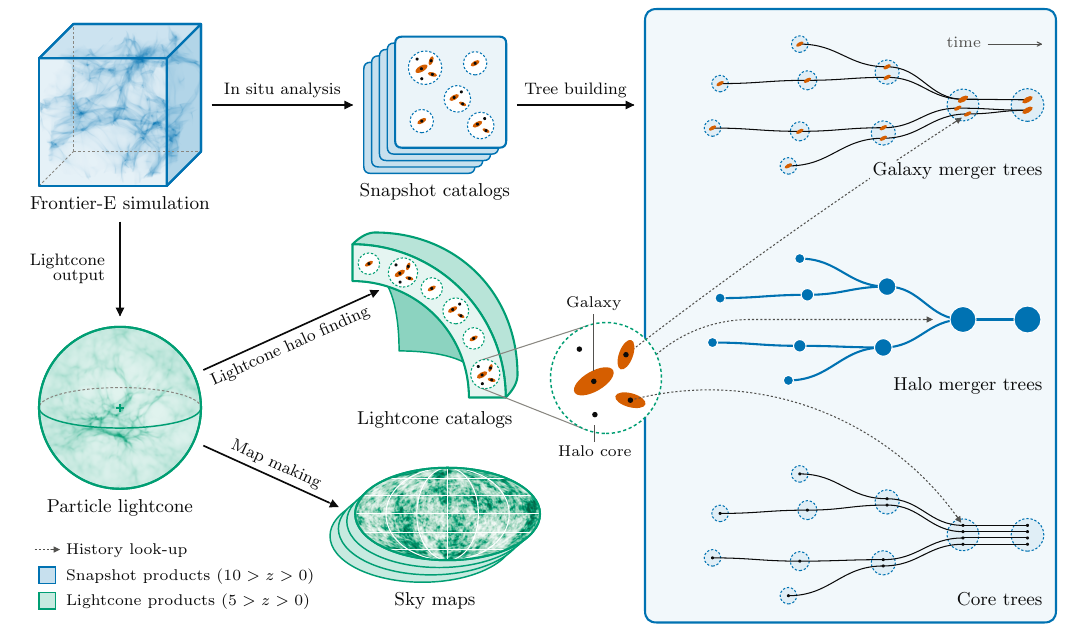}
    \caption{Overview of the integrated \FRONTIERE\ analysis framework. Snapshot outputs (blue) were generated at more than 100 epochs spanning $z\simeq10$ to the present and include detailed halo and galaxy catalogs, corresponding merger trees, and dark matter core histories. The full-sky particle lightcone (green) provides the basis for halo and galaxy catalogs out to $z=3$ and synthetic X-ray, tSZ, kSZ, and gravitational-lensing maps out to $z=5$. Dotted history look-up connections associate objects on the lightcone with their evolution through the snapshot sequence. This integration facilitates joint, self-consistent analyses of structure, assembly history, and projected multi-wavelength observables for mock survey applications.}
    \label{fig:analysis_products}
\end{figure*}

\subsection{Analysis Framework and Data Products}\label{sec:analysis_framework}

\FRONTIERE\ provides a linked, self-consistent set of analysis products designed to support survey-scale studies of large-scale structure, galaxy and halo evolution, and multi-wavelength observables. These outputs span discrete simulation epochs, the assembly histories of individual structures, and the simulated past lightcone, providing complementary views of the same underlying cosmological volume. They include detailed snapshot catalogs of halos and galaxies and their merger trees, dark matter core histories, a full-sky particle lightcone with its own halo and galaxy catalogs, and synthetic sky maps. \Cref{fig:analysis_products} summarizes the principal datasets and their connections, while further details of their construction are given in Appendix~\ref{app:analysis}.

\begin{figure*}
    \centering
    \includegraphics[width=0.45\textwidth]{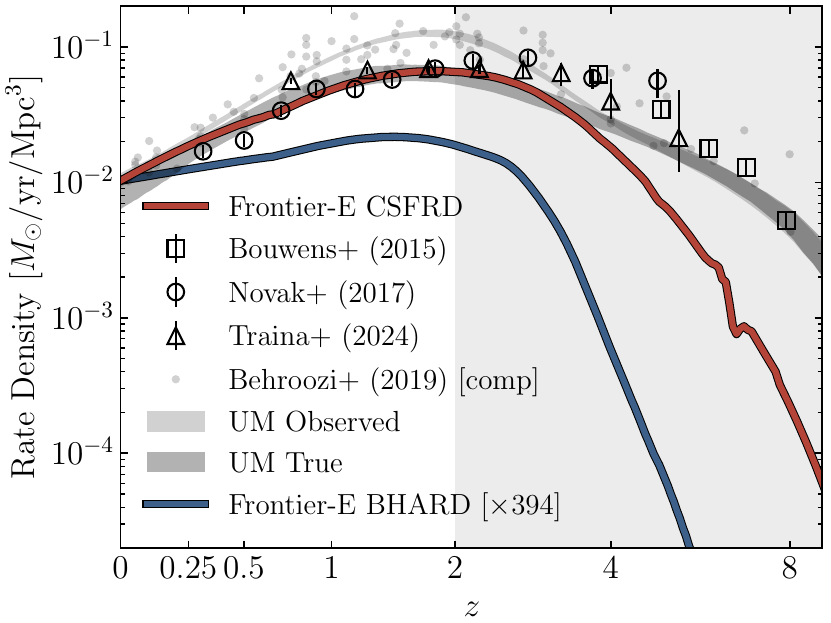}
    \includegraphics[width=0.45\textwidth]{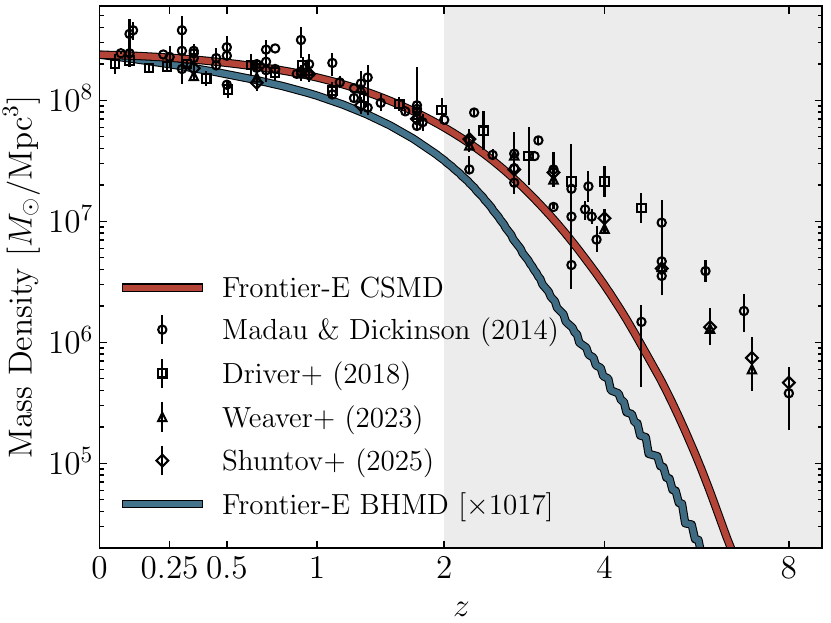}
    \caption{Cosmic histories of stellar and black hole growth in \FRONTIERE. The left panel shows the cosmic star formation rate density (CSFRD), together with observational estimates from \citet{bouwens2015}, \citet{novak2017}, and \citet{traina2024}, and the observational compilation and empirical \UM\ (UM) predictions of \citet{behroozi2019}. The \UM\ bands distinguish the inferred ``observed'' history from the bias-corrected ``true'' CSFRD. The right panel shows the cosmic stellar mass density (CSMD), measured from stellar mass within 50~pkpc apertures around identified galaxies, together with observational estimates from \citet{madau2014}, \citet{driver2018}, \citet{weaver2023}, and \citet{shuntov2025}. Across $0\leq z\lesssim3$, the \FRONTIERE\ CSFRD closely follows the bias-corrected \UM\ prediction and recent measurements, while the CSMD remains within the spread of the observational constraints. At higher redshifts, both quantities fall below the observational estimates, consistent with an increasing contribution from unresolved low-mass galaxies. The black hole accretion rate density (BHARD) and black hole mass density (BHMD) are multiplied by factors of 394 and 1017, respectively, to match the corresponding stellar quantities at $z=0$. The stellar and black hole histories broadly track one another, with black hole assembly shifted toward later times. The shaded region at $z>2$ indicates epochs beyond the redshift range directly calibrated by the galaxy stellar mass function.}
    \label{fig:cosmic_growth}
\end{figure*}

At 113 redshifts spanning $z\simeq10$ to the present (sampled roughly uniformly in $\log a$), \FRONTIERE\ produced detailed snapshot catalogs of the halo and galaxy populations. Dark matter halos were identified with a friends-of-friends (FOF; \citealt{davis1985}) algorithm and used to construct associated spherical overdensity (SO; \citealt{lacey1994}) halos (including dark matter, gas, and stellar mass contributions), with integrated properties and radial profiles measured for each system. Galaxy catalogs were constructed from the stellar particle distribution using density-based spatial clustering (DBSCAN; \citealt{ester1996}). Particle membership information was retained for both populations and used to connect objects across successive epochs, producing halo and galaxy merger trees. Compact sets of dark matter particles near halo centers (halo ``cores'') were also tracked through time, yielding core histories that trace halo substructure after accretion \citep{sultan2021,korytov2023,vitorio2025}. In addition to their established use in gravity-only simulations, these cores can be used to follow galaxies and their associated dark matter substructure in the hydrodynamic simulation.

In parallel with the snapshot analysis, a full-sky particle lightcone was constructed in situ during the evolution of \FRONTIERE, recording particles at their estimated lightcone-crossing times rather than reconstructing the past lightcone from discrete outputs. The large simulation box limits periodic replication, with any fixed comoving location sampled at most twice along an individual line of sight out to $z=5$; the full lightcone intersects fewer than 60 box tiles, whereas even a $1\,{\rm Gpc}$ box would require thousands under the same observer geometry (see Appendix~\ref{app:particle_lightcone}). The full particle population was stored over $0<z<3$ and a 10\% subsample over $3<z<5$, with stellar and black-hole particles retained in full. Halos and galaxies were identified directly from the fully sampled portion of the lightcone using the same FOF/SO and DBSCAN approaches as for the snapshot catalogs. Synthetic maps of X-ray emission, the tSZ and kSZ effects, and gravitational lensing were constructed over the full redshift extent of the lightcone, with particle weights scaled to account for the subsampling at $z>3$. The lightcone catalogs and sky signals are thus generated self-consistently from the same underlying particle distribution.

Particle ID matching links the snapshot and lightcone representations, associating systems identified on the lightcone with their corresponding core histories and halo and galaxy merger trees from the snapshot outputs. Individual structures can therefore be studied jointly in terms of their lightcone properties, full formation histories, and projected multi-wavelength signals.

In total, \FRONTIERE\ generated over 12~PB of scientific data. To facilitate analysis at this scale, the outputs are stored in the format described by \citet{wells2026}, enabling their integration with the \OPENCOSMO\ framework. We intend to make these data products publicly available in stages.

\section {Galaxy Properties and Evolution}\label{sec:galaxy}

Having established the simulation framework and its calibration, we now turn to the scientific predictions of \FRONTIERE, beginning with an overview of the galaxy population and the cosmic buildup of stellar and black hole mass. A more detailed characterization of the galaxy formation model, including comparisons with other cosmological simulations, is given in \citetalias{frontiere2025mod}.

Section~\ref{subsec:cosmic_growth} presents the global histories of stellar and black hole growth, while Section~\ref{subsec:galaxy_properties} examines the properties and demographics of the galaxy population. The large volume extends these measurements into the rare high-mass regime, with many thousands of galaxies having stellar mass $M_\star>10^{12}\,M_\odot$, as quantified by the cumulative counts in the inset panels of \Cref{fig:gsmf}. Results for galaxies with $M_\star\lesssim10^{10}\,M_\odot$, corresponding to approximately 30 star particles, are shaded to indicate the nominal stellar-mass resolution limit. Our emphasis is on galaxy population statistics and integrated properties rather than detailed internal morphology or spatially resolved chemical structure, which require higher spatial resolution.

\subsection{Cosmic Stellar and Black Hole Growth}\label{subsec:cosmic_growth}

The cosmic star formation rate density (CSFRD) and cosmic stellar mass density (CSMD) provide complementary measures of the growing stellar population across the full simulation volume. The CSFRD traces the conversion of gas into stars, while the CSMD records the cumulative buildup of long-lived stellar mass after accounting for stellar evolution and mass loss. \Cref{fig:cosmic_growth} shows both quantities measured from \FRONTIERE. The CSFRD is computed from the instantaneous star formation rates of gas particles, while the CSMD includes stellar mass within 50~pkpc apertures around identified galaxies, providing a direct comparison with observational estimates derived from galaxy stellar mass functions. To place this assembly history alongside the growth of supermassive black holes, we also show the cosmic black hole accretion rate density (BHARD) and black hole mass density (BHMD). All four quantities are normalized by the comoving simulation volume. The black hole curves are rescaled by independent constant factors, indicated in the figure, so that they match the corresponding stellar quantities at $z=0$, facilitating comparison of their redshift evolution.

The \FRONTIERE\ CSFRD is compared with measurements based on rest-frame ultraviolet, radio, and infrared/submillimeter observations \citep{bouwens2015,novak2017,traina2024}, together with the observational compilation and empirical \UM\ predictions of \citet{behroozi2019}. From $z\sim3$ to the present, the simulated CSFRD follows the overall evolution inferred from recent observations and closely tracks the bias-corrected ``true'' \UM\ history. At higher redshifts, the predicted CSFRD falls below the observational estimates, consistent with an increasing contribution from low-mass galaxies that are unresolved at the mass resolution of \FRONTIERE\ (see \citetalias{frontiere2025mod}).

The corresponding CSMD is compared with measurements from \citet{madau2014}, \citet{driver2018}, \citet{weaver2023}, and \citet{shuntov2025}. Over the same redshift range ($z\lesssim3$), the \FRONTIERE\ CSMD reproduces the observed buildup of stellar mass, remaining within the broad spread of the measurements. At earlier times, the suppression of star formation seen in the CSFRD is also reflected in an underprediction of the stellar mass density.

In both the rate-density and mass-density comparisons, the rescaled black hole histories are shifted toward later times relative to their stellar counterparts. The BHARD rises more gradually at early epochs and peaks at a somewhat lower redshift than the CSFRD, while the scaled BHMD falls increasingly below the CSMD toward high redshift. The early delay is consistent in part with black holes being seeded only in resolved galaxies, after stellar assembly is already underway. Despite these differences, the black hole histories broadly track those of the stellar population, highlighting the connected buildup of stellar and black hole mass across cosmic time \citep{madau2014}.

\subsection{Scaling Relations and Demographics}\label{subsec:galaxy_properties}

\begin{figure*}[htp]
    \centering
    \includegraphics[width=0.95\textwidth]{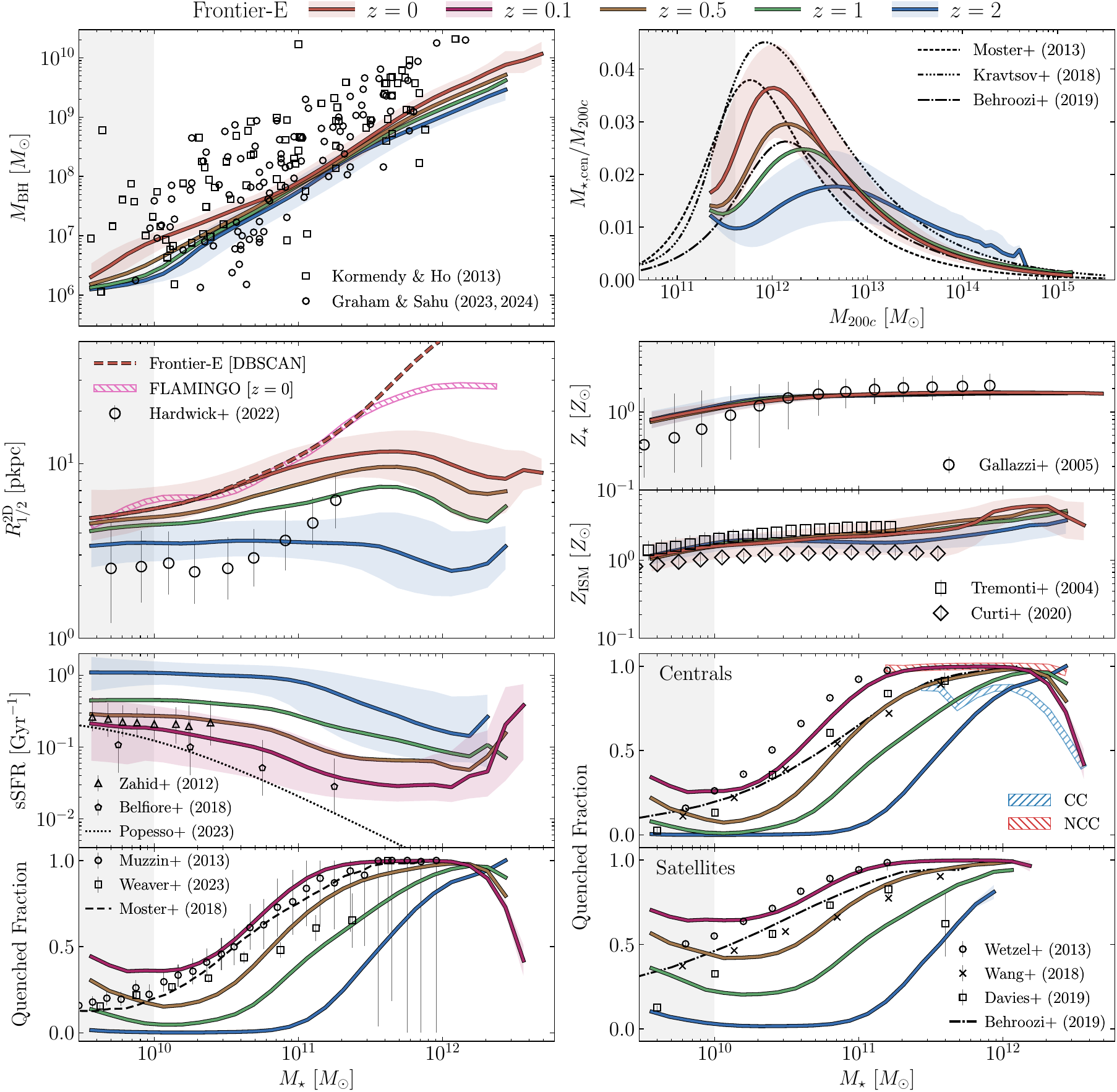}
    \caption{Galaxy scaling relations and demographics in \FRONTIERE. From upper left to lower right: black hole mass--stellar mass relation, central stellar mass fraction, projected stellar half-mass radius, stellar and star-forming ISM mass--metallicity relations, median specific star formation rate (sSFR) for star-forming galaxies, and quenched fractions of all, central, and satellite galaxies. Colored curves trace \FRONTIERE\ median relations and quenched fractions at $z=0$ ($z=0.1$ for star formation diagnostics), $0.5$, $1$, and $2$, with 16th--84th percentile bands where shown. Blue and red hatched bands denote $z=0.1$ quenched fractions of cool-core (CC) and non-cool-core (NCC) cluster centrals, respectively. Gray regions mark masses below the nominal resolution limit. Low-redshift comparisons include observations and empirical relations \citep{kormendy2013,graham2023,graham2024,moster2013,kravtsov2018,behroozi2019,hardwick2022,gallazzi2005,tremonti2004,curti2020,popesso2023,moster2018,zahid2012,belfiore2018,muzzin2013,weaver2023,wang2018,wetzel2013,davies2019}. Stellar masses use 50~pkpc spherical apertures. In the size--mass panel, projected \FRONTIERE\ radii use stars within this sphere (solid curves) or all DBSCAN-assigned stars (dashed $z=0$ curve). The pink hatched band shows the $z=0$ \FLAMINGO\ L2p8\_m9 relation using a 50~pkpc projected circular aperture \citep{schaye2023flamingo,helly2026}. \FRONTIERE\ broadly reproduces observed low-redshift relations, with its large volume enabling robust statistics for massive galaxies. Size offsets reflect limited spatial resolution, while high-mass measurements are increasingly aperture-dependent.}

    \label{fig:galaxy_properties}
\end{figure*}

Beyond reproducing the overall evolution of cosmic star formation and stellar mass assembly, \FRONTIERE\ also captures many observed trends in the properties of individual galaxies. \Cref{fig:galaxy_properties} brings together a set of scaling relations and demographic measurements that probe the connections among galaxies, their supermassive black holes, and their host halos, as well as galaxy sizes, chemical enrichment, and star formation activity. Most of the observational constraints shown here are drawn from the low-redshift universe and therefore provide a benchmark for the present-day galaxy population, while the \FRONTIERE\ curves trace the evolution of these relations to $z=2$ and extend into the high-mass regime poorly sampled by observations and smaller-volume simulations.

We begin with the black hole mass--stellar mass ($M_{\rm BH}$--$M_\star$) relation, considering only the most massive black hole associated with each galaxy. The $z=0$ \FRONTIERE\ prediction follows the overall slope of the local measurements from \citet{kormendy2013} and \citet{graham2023,graham2024} and lies within their broad scatter, albeit with a lower normalization. As discussed in \citetalias{frontiere2025mod}, this modest offset is partly resolution dependent, since finer mass resolution allows black holes to be seeded earlier in lower-mass galaxies, shifting the relation toward lower stellar masses at fixed black hole mass while preserving a similar slope. We find limited evolution in the slope and normalization of the \FRONTIERE\ relation to $z=2$, consistent with the weak redshift dependence seen across multiple cosmological simulations (see, e.g., the comparison in \citealt{habouzit2021}). We note that \citet{kormendy2013} report bulge stellar masses, whereas \citet{graham2023} use total galaxy stellar masses, making a direct comparison with the total stellar masses measured here approximate.

The stellar mass--halo mass relation of central galaxies shows a peak in stellar mass fraction ($M_{\star,\rm cen}/M_{200c}$) near $M_{200c}\sim10^{12}\,M_\odot$ at $z=0$, with lower fractions toward both smaller and larger halo masses. The \FRONTIERE\ relation lies within the range of observationally constrained estimates from \citet{kravtsov2018} and \citet{behroozi2019} and most closely follows the abundance-matching relation of \citet{moster2013}, although it is shifted slightly toward higher halo mass. The \UM\ prediction is converted to $M_{200c}$ assuming $M_{\rm peak}\simeq M_{\rm vir}$ \citep{bryan1998} and an NFW profile with concentrations from \citet{diemer2019}. At group and cluster masses, differences among these inferences are driven in part by the treatment of extended stellar envelopes and intracluster light, with the fixed 50~pkpc aperture used here yielding lower stellar fractions than the more inclusive \citet{kravtsov2018} estimate. With increasing redshift, the peak stellar fraction decreases and shifts toward higher halo mass, while the high-mass relation remains nearly unchanged between $z=0$ and $z=1$ before broadening and shifting upward at $z=2$.

The projected stellar half-mass radii ($R^{\rm 2D}_{1/2}$) of \FRONTIERE\ galaxies are systematically larger than the observational measurements of \citet{hardwick2022}, particularly at lower stellar masses. Similar offsets are seen in other large-volume simulations and are mainly attributed to limited spatial resolution \citep[e.g.,][]{pakmor2023,schaye2023flamingo}. For comparison, we show the $z=0$ size--mass relation of the comparably resolved \FLAMINGO\ L2p8\_m9 simulation, computed from its public galaxy catalogs \citep{helly2026}, which agrees well with \FRONTIERE\ for stellar masses $M_\star \lesssim 10^{11}\,M_\odot$.

At higher masses, the measured sizes become increasingly sensitive to the adopted aperture definition. Both simulations use stellar masses measured within 3D spherical apertures of radius $50$~pkpc, but \FRONTIERE\ computes projected radii from particles selected within this sphere, whereas \FLAMINGO\ uses bound stellar particles within a projected 2D circular aperture of the same radius. The more restrictive \FRONTIERE\ selection produces smaller radii and stronger high-mass flattening. In contrast, the projected radii of all DBSCAN-assigned stars (dashed curve), measured without a fixed aperture, follow the \FLAMINGO\ relation more closely at intermediate masses before exceeding it at higher masses. The \FRONTIERE\ size relations also shift toward smaller radii at higher redshift, consistent with the smaller virial scales of halos in the denser early Universe.

Stellar ($Z_\star$) and star-forming ISM ($Z_{\rm ISM}$) metallicities are mass-weighted, with both simulated and observational values expressed in units of the adopted solar metal mass fraction, $Z_\odot=0.012947$, based on the \CLOUDY\ solar composition \citep{grevesse1998,holweger2001,prieto2001,prieto2002}. At $z=0$, the stellar mass--metallicity relation closely follows the SDSS-based measurements of \citet{gallazzi2005} across the resolved mass range. For the ISM, we convert observed oxygen abundances to total metallicities assuming a solar abundance pattern. The simulated ISM metallicity lies between the strong-line calibration of \citet{tremonti2004} and the lower normalization inferred by \citet{curti2020}, with both relations generally falling within the simulated scatter. From $z=0$ to $z=2$, the \FRONTIERE\ stellar metallicity relation changes little, while the ISM relation exhibits modest evolution that is most apparent at high stellar masses, where metallicities are lower at earlier epochs.

The lower panels of \Cref{fig:galaxy_properties} characterize star formation activity using the specific star formation rate (${\rm sSFR}\equiv{\rm SFR}/M_\star$) and quenched fraction. We classify galaxies as quenched when ${\rm sSFR}<0.2/t_{\rm H}(z)$, where $t_{\rm H}(z)\equiv H(z)^{-1}$ is the Hubble time. The median sSFR and its percentile range are calculated for the remaining star-forming galaxies. At $z=0.1$, the median \FRONTIERE\ sSFR declines with stellar mass over most of the resolved range and is bracketed by the local spectroscopic measurements of \citet{zahid2012} and \citet{belfiore2018}, while broadly following the declining trend of the empirical relation of \citet{popesso2023}. With increasing redshift, the median sSFR shifts to higher values across most of the resolved mass range, qualitatively consistent with the observed increase in galaxy star formation activity at earlier epochs.

The quenched fraction provides the complementary view, rising strongly with stellar mass across the main resolved range at $z=0.1$ and remaining in general agreement with the low-redshift measurements of \citet{muzzin2013} and \citet{weaver2023}, as well as the empirical prediction of \citet{moster2018}. The low-mass upturn occurs within the shaded resolution-limited region and reflects sparse sampling of star-forming gas, which artificially inflates the inferred quenched fraction. At higher redshift, the transition from predominantly star-forming to predominantly quenched galaxies shifts toward higher stellar mass, consistent with the corresponding increase in sSFR.

Separating the population into centrals and satellites shows that satellites are more frequently quenched at fixed stellar mass. This difference is consistent with environmental quenching after infall, when satellites lose access to fresh gas accretion and may have their remaining gas removed through ram-pressure and tidal stripping \citep[see][for a review]{cortese2021}. At $z=0.1$, over the stellar-mass range probed by the comparisons, both populations lie within the broad range spanned by \citet{wang2018}, \citet{wetzel2013}, and \citet{davies2019}, together with the \UM\ prediction of \citet{behroozi2019}. The satellite comparison is approximate because the observational samples preferentially probe group and cluster environments, whereas \FRONTIERE\ includes the full satellite population.

\begin{figure}
    \centering
    \includegraphics[width=\linewidth]{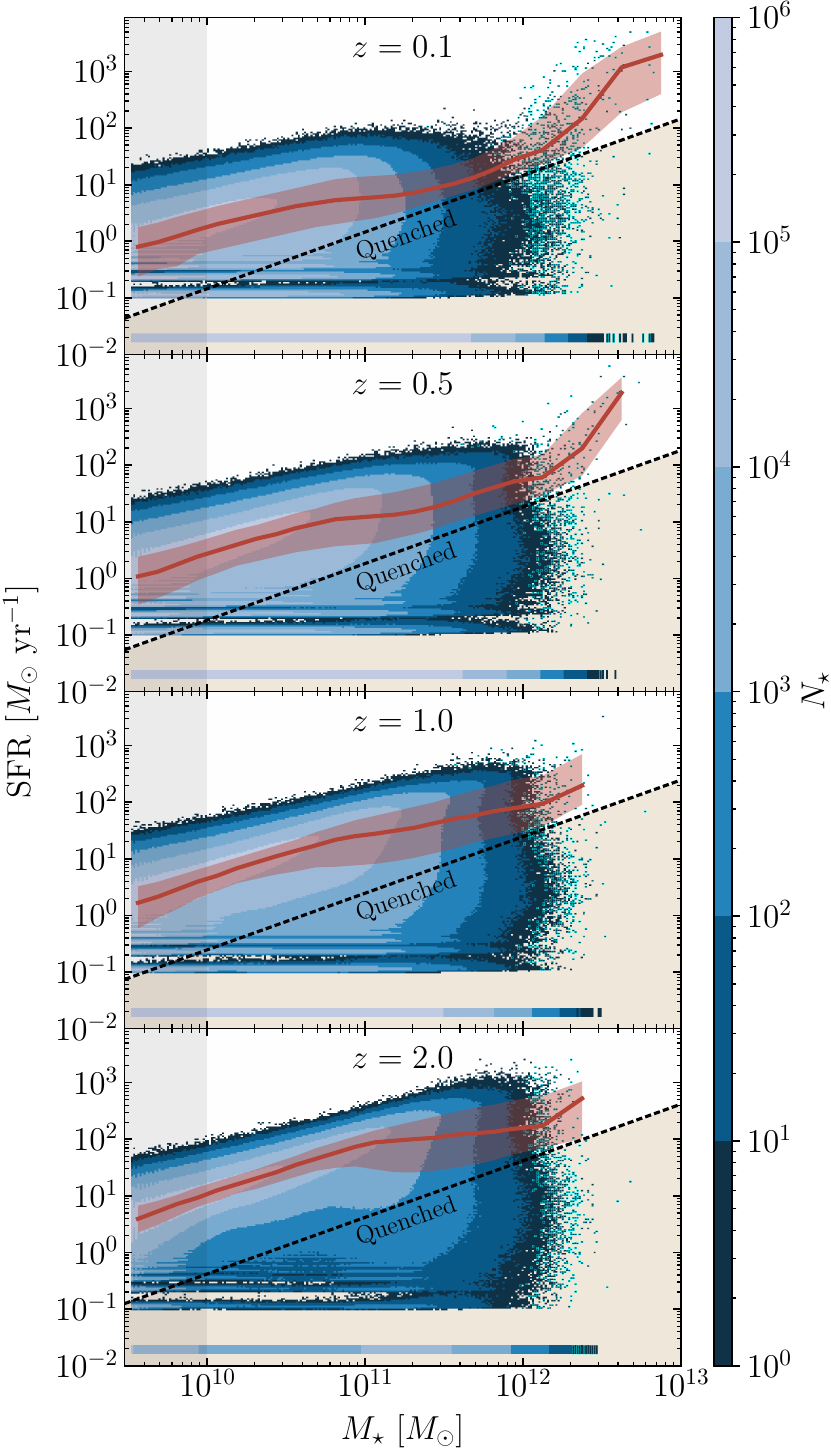}
    \caption{Distribution of \FRONTIERE\ galaxies in the SFR--stellar mass plane at the four redshifts shown. Color indicates the number of galaxies in each two-dimensional bin, while the red curve and surrounding band show the median SFR and 16th--84th percentile range for star-forming galaxies as a function of stellar mass. The shaded region below the adopted ${\rm sSFR}=0.2\,t_{\rm H}(z)^{-1}$ threshold identifies galaxies classified as quenched, while the vertical gray shading marks the nominal stellar-mass resolution limit, $M_\star\lesssim10^{10}\,M_\odot$. Galaxies with zero SFR are placed at ${\rm SFR}=2\times10^{-2}\,M_\odot\,{\rm yr}^{-1}$ for visualization, producing the horizontal band at the bottom of each panel. Additional horizontal structure at low SFR reflects discrete sampling by a small number of star-forming gas particles, with a characteristic single-particle SFR of order $0.1\,M_\odot\,{\rm yr}^{-1}$. Cyan outlines mark bins containing only centrals of cool-core clusters ($M_{200c}\geq10^{14}\;\mass$ and $t_{\rm cool}<1$ Gyr), which dominate the high-SFR extension at $z=0.1$.}

    \label{fig:sfr2d}
\end{figure}

To examine the distribution underlying these summary statistics, \Cref{fig:sfr2d} shows the galaxy population in the SFR--stellar mass plane, with the median and percentile range calculated for star-forming galaxies. The distribution shifts toward higher SFR at earlier epochs, while an increasingly prominent population lies below the adopted quenching threshold at later times. The horizontal structure at low SFR arises from discrete sampling of instantaneous star formation rather than distinct physical sequences.

For the most massive galaxies with $M_\star\gtrsim10^{12}\,M_\odot$, the large volume of \FRONTIERE\ provides sufficient sampling to reveal a high-SFR population at low redshift that corresponds to the upturn in median sSFR and decline in quenched fraction seen in \Cref{fig:galaxy_properties}. The cyan outlines in \Cref{fig:sfr2d} identify bins of the SFR--stellar mass plane populated exclusively by central galaxies in massive cool-core clusters and show that these systems preferentially occupy the high-SFR extension at low redshift. We classify halos with $M_{200c} \geq 10^{14}\,M_\odot$ as cool-core systems if $t_{\rm cool}<1~{\rm Gyr}$, motivated by the strong cool-core threshold of \citet{hudson2010}. We measure the central cooling time as a mass-weighted average over hot ($T>10^5$~K) gas particles with positive net cooling rates within $r<0.048R_{500c}$, using $t_{\rm cool}=3n_{\rm tot}k_{\rm B}T/(2\Lambda)$, where $n_{\rm tot}$ is the total particle number density, $T$ is the gas temperature, $k_{\rm B}$ is the Boltzmann constant, and $\Lambda$ is the net volumetric radiative cooling rate.\footnote{The cooling time is often written in terms of a density-normalized cooling function, $\Lambda_N\equiv\Lambda/(n_en_i)$ or $\Lambda_N\equiv\Lambda/(n_en_{\rm H})$, using the ion or hydrogen number density.}

With this classification, we revisit the high-mass quenched-fraction trends in \Cref{fig:galaxy_properties}, where the central-galaxy quenched fraction at $z=0.1$ is further separated into cool-core and non-cool-core cluster populations. The corresponding increase in the star-forming fraction above $M_\star \sim 10^{12}\,M_\odot$ is concentrated in the cool-core population, while centrals in non-cool-core clusters remain predominantly quenched. Consistent with the high-SFR extension at $z=0.1$ in \Cref{fig:sfr2d}, which is dominated almost exclusively by cool-core centrals, these results indicate that the unusual high-mass star formation activity is associated specifically with the cool-core population rather than with a general reduction in quenching efficiency among the most massive galaxies.

Residual star formation in cool-core brightest cluster galaxies (BCGs) is well established observationally, with molecular gas and star-forming filaments preferentially occurring in systems with short central cooling times and often spatially associated with AGN-inflated cavities and radio bubbles \citep{tremblay2015,pulido2018,olivares2019}. Related high-mass behavior has also been reported in recent large-volume cosmological simulations, where uncertainties include the treatment of AGN feedback and the measurement of galaxy properties \citep{lim2025,chaikin2026evol}. The association of enhanced star formation with cool-core conditions is therefore physically plausible, although the origin of the particularly prominent high-SFR population in \FRONTIERE\ at the extreme high-mass end remains uncertain, as does its sensitivity to the adopted cooling and feedback prescriptions and numerical resolution.

Overall, \Cref{fig:galaxy_properties,fig:sfr2d} show that \FRONTIERE\ reproduces the broad trends and normalizations of most available low-redshift constraints across the resolved mass range, with galaxy sizes remaining the clearest exception due in part to resolution limitations and aperture sensitivity. The redshift-dependent relations and SFR distributions further trace the evolution of galaxy properties and highlight trends among the most massive galaxies, which are well sampled in \FRONTIERE.

\section {Groups and Clusters}\label{sec:clusters}

Groups and clusters are a primary science target of \FRONTIERE\ given their importance as cosmological probes and laboratories for galaxy formation physics \citep{allen2011,kravtsov2012}. The low abundance of massive clusters places particularly strong demands on simulation volume, while modeling the galaxy populations and hot intracluster medium (ICM) of these systems requires a hydrodynamic treatment of baryons. The combination provided by \FRONTIERE\ therefore yields an exceptionally large, self-consistent cluster population within a single cosmological realization, spanning common group-scale halos to the rarest massive clusters.

\begin{figure}[t]
\centering

\includegraphics[width=\linewidth]{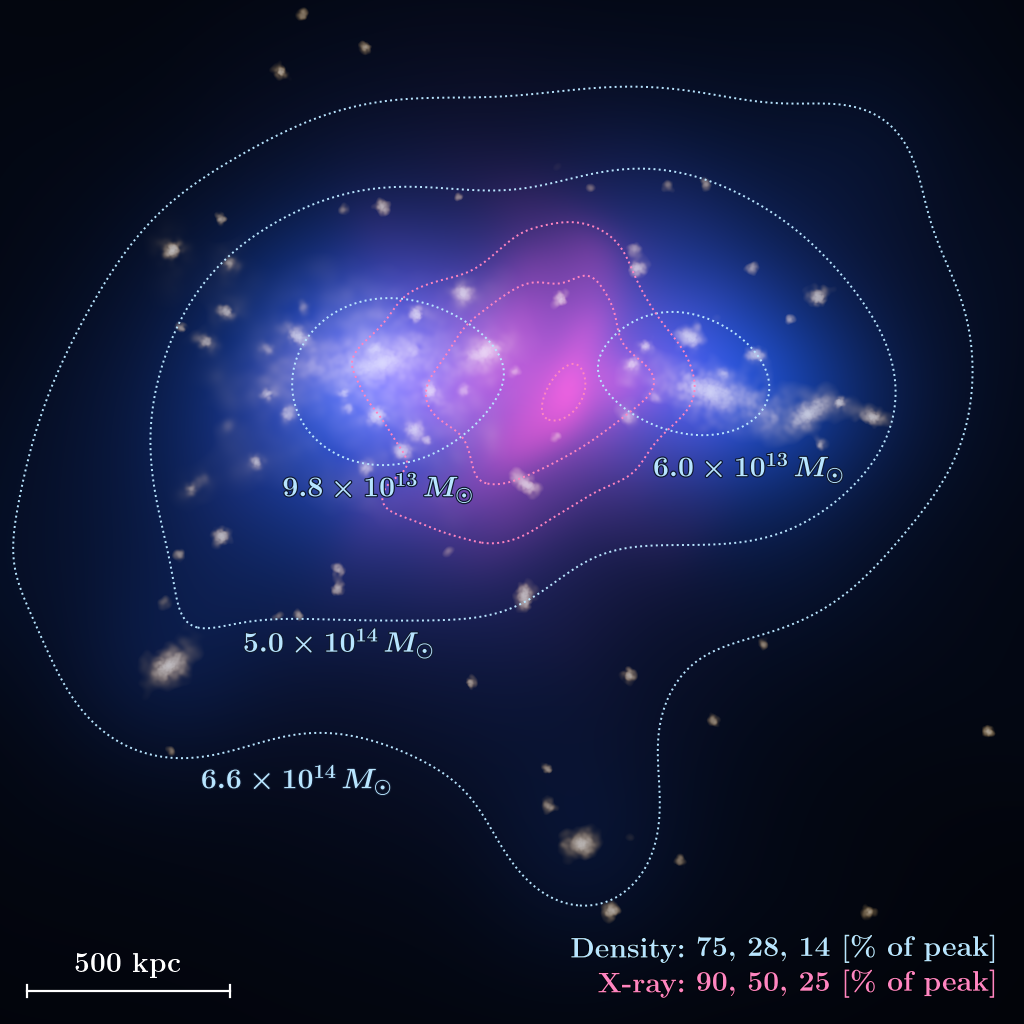}
\caption{Visualization of a rare cluster merger in \FRONTIERE\ with $M_{500c}=6.57\times10^{14}\,M_\odot$ at $z=0$. Stars are rendered in white, while the projected total matter distribution and X-ray emission from the hot intracluster gas are shown in blue and magenta, respectively, with corresponding contours overlaid. The post-collision configuration exhibits a clear spatial separation between the two receding matter concentrations and the centrally located X-ray-emitting gas, closely resembling the observed morphology of the merging cluster MACS J0025.4$-$1222 \citep{bradac2008}. Contours indicate fractions of their respective peak values, and labels on the blue contours give the enclosed projected mass.}

\label{fig:rare_cluster}

\vspace{0.8em}

\begingroup
\makeatletter
\def\@captype{table}
\makeatother

\caption{Cumulative counts of the \FRONTIERE cluster population above selected $\log_{10}(M_{500c}/M_\odot)$ thresholds. The substantial populations at high mass and redshift enable precise statistical characterization while also providing large parent samples for identifying rare systems for targeted analysis.}
\label{tab:cluster_counts}

\small
\renewcommand{\arraystretch}{1.15}

\begin{tabular*}{\columnwidth}{@{\extracolsep{\fill}}c r r r@{}}
\toprule
$z$ &
\multicolumn{1}{c}{$\ge14.0$} &
\multicolumn{1}{c}{$\ge14.5$} &
\multicolumn{1}{c}{$\ge15.0$} \\
\midrule
0.0 & $556{,}109$ & $65{,}965$ & $2{,}252$ \\
0.5 & $264{,}078$ & $17{,}378$ & $214$ \\
1.0 & $75{,}389$  & $1{,}952$  & $6$ \\
2.0 & $1{,}624$   & $3$        & $0$ \\
\bottomrule
\end{tabular*}

\endgroup
\end{figure}

Table~\ref{tab:cluster_counts} summarizes the size of this population through the cumulative number of halos above selected $M_{500c}$ thresholds. At $z=0$, \FRONTIERE contains over half a million clusters with $M_{500c}>10^{14}\,M_\odot$, including more than two thousand above $10^{15}\,M_\odot$. Large samples persist at earlier times, with roughly $75{,}000$ halos above $10^{14}\,M_\odot$ at $z=1$. These counts place even the most massive clusters in a regime where their population can be characterized statistically rather than through a small number of individual examples. For comparison, a rescaling of the measured abundances to a $1\,{\rm Gpc}$ cube would yield only $\sim20$ halos with $M_{500c}>10^{15}\,M_\odot$ at $z=0$, illustrating that even gigaparsec-scale volumes can remain too small for high-statistics studies of the most extreme cluster populations.

This statistical reach greatly expands the range of cluster science accessible with \FRONTIERE. Beyond mean population trends, it allows distributions and intrinsic scatter to be characterized across mass and redshift and supports statistically meaningful studies of subpopulations defined by properties such as cool-core status, morphology, and dynamical state. For survey applications, the same depth enables both direct matching of individual observed systems to simulated analogs and the construction of many non-overlapping mock catalogs that reproduce a survey's sample size and selection. These catalogs allow selection biases and sample-to-sample variance to be quantified more precisely than is possible in smaller simulation volumes. The linked formation histories further support studies of cluster evolution and protocluster progenitors, as well as detailed investigation of rare or dynamically unusual systems, which can also provide targets for higher-resolution resimulation.

Figure~\ref{fig:rare_cluster} illustrates this capability with a $z=0$ halo of mass $M_{500c}=6.57\times10^{14}\,M_\odot$ formed through a recent, near-head-on major merger between two cluster progenitors with a mass ratio of approximately $1{:}2$. The configuration exhibits the gas--matter separation famously observed in the Bullet Cluster \citep{clowe2006}, and its projected morphology bears a striking resemblance to that of the merging cluster MACS J0025.4$-$1222 \citep{bradac2008}.\footnote{For comparison, a Chandra/Hubble composite image of MACS J0025.4$-$1222 is available at \url{https://chandra.harvard.edu/photo/2008/macs/}.} The stellar concentrations and corresponding total matter peaks have passed through one another and are still moving apart, while the X-ray-emitting intracluster gas, slowed by hydrodynamic interactions during the collision, remains concentrated between them. The large \FRONTIERE\ cluster sample enables such systems to be studied within a statistical population, allowing their physical histories to be reconstructed and the frequency of comparable configurations to be quantified.

The remainder of this section compares the integrated and spatially resolved properties of \FRONTIERE\ groups and clusters with observations. We first examine the partition of halo baryons between the gaseous and stellar components (Section~\ref{subsec:fgas}), then consider X-ray and tSZ scaling relations across the group-to-cluster mass range and their evolution with redshift (Section~\ref{subsec:scaling}), and finally characterize the radial profiles of the intracluster gas (Section~\ref{subsec:profiles}). These comparisons demonstrate that \FRONTIERE\ broadly reproduces the observed baryonic and thermodynamic properties of groups and clusters, providing a realistic population for detailed cluster studies and mock survey applications. Particularly noteworthy is the agreement with the observed thermodynamic and chemical profiles of the ICM across the group-to-cluster mass range (Figure~\ref{fig:icm_profiles}). Throughout this analysis, observational measurements are shown as reported in the original sources, and we do not apply additional corrections for hydrostatic mass bias or other mass-calibration systematics unless otherwise noted.

\subsection{Baryon Content}\label{subsec:fgas}
\begin{figure*}
\centering
\includegraphics[width=0.96\textwidth]{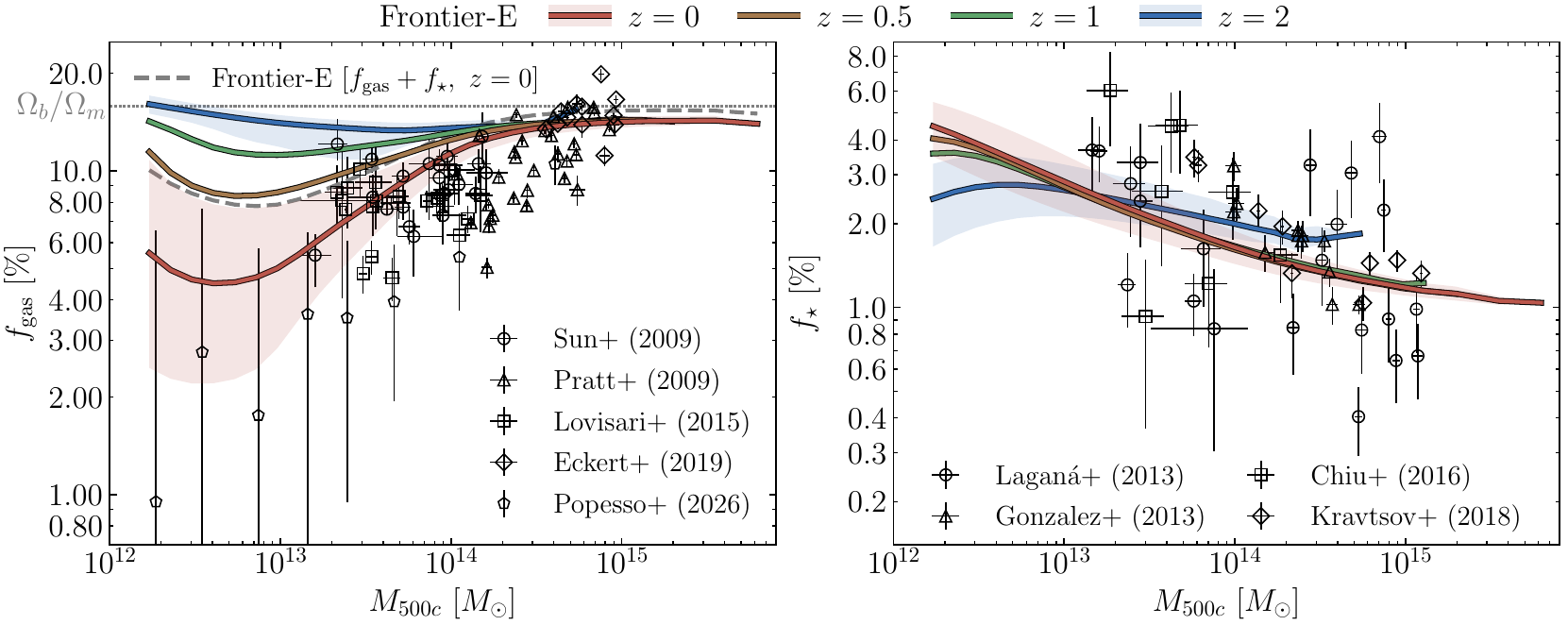}
\caption{Gas and stellar mass fractions of groups and clusters as functions of $M_{500c}$. Colored curves show the \FRONTIERE\ medians at $z=0,\,0.5,\,1,$ and $2$, with 16th--84th percentile bands where shown. The observational comparison is restricted to $z<0.2$, using measurements from \citet{sun2009}, \citet{pratt2009}, \citet{lovisari2015}, \citet{eckert2019}, and \citet{popesso2026} for $f_{\rm gas}$, and from \citet{lagana2013}, \citet{gonzalez2013}, \citet{chiu2016}, and \citet{kravtsov2018} for $f_\star$. The horizontal dotted line in the left panel marks the cosmic baryon fraction, $\Omega_b/\Omega_m$, and the dashed curve shows the combined baryon fraction, $f_{\rm baryon}=f_{\rm gas}+f_\star$, at $z=0$. \FRONTIERE\ broadly reproduces the observed opposing mass trends of the gas and stellar components, although with group-scale gas fractions toward the upper end of the observational range. }
\label{fig:fgas}
\end{figure*}

The baryonic mass in groups and clusters is distributed primarily between the gaseous and stellar components, with the relative contribution of each varying systematically with halo mass. Cooling, star formation, and feedback all contribute to this mass dependence, with feedback able to redistribute gas more efficiently in the shallower potential wells of group-scale halos. We characterize this baryon partitioning in \FRONTIERE through the total gas and stellar mass fractions within $R_{500c}$, $f_{\rm gas}\equiv M_{\rm gas}(<R_{500c})/M_{500c}$ and $f_\star\equiv M_\star(<R_{500c})/M_{500c}$. Figure~\ref{fig:fgas} shows the resulting relations at $z=0,\,0.5,\,1,$ and $2$, together with local ($z<0.2$) observational measurements; the $z=0$ combined baryon fraction, $f_{\rm baryon}\equiv f_{\rm gas}+f_\star$, is additionally shown for reference.

The gas fraction increases with halo mass from $\sim5\%$ at group scales ($M_{500c}\sim10^{13}\,M_\odot$) to approach the cosmic baryon fraction in the most massive clusters. At $z=0$, the \FRONTIERE relation broadly follows the mass dependence measured across the group and cluster samples of \citet{sun2009}, \citet{pratt2009}, \citet{lovisari2015}, and \citet{eckert2019}, while lying toward the upper end of the observational range at group scales. The more recent measurements of \citet{popesso2026}, based on eROSITA stacks of optically selected groups, report lower gas fractions than those found in several earlier X-ray-bright group samples, highlighting the range of observational estimates at fixed halo mass. Differences in sample selection and halo-mass estimation may contribute to this spread.

The somewhat higher group-scale normalization in \FRONTIERE reflects the calibration strategy adopted for the underlying subgrid model. As discussed in \citetalias{frontiere2025mod}, lowering the gas fractions of groups required stronger feedback that worsened agreement with the observed gas density profiles of massive clusters. Given the goal of accurately modeling massive clusters in \FRONTIERE, the fiducial model prioritized the latter constraint, and the resulting $f_{\rm gas}$--$M_{500c}$ relation was found to closely follow those of \IllustrisTNG and \MTNG. Figure~\ref{fig:fgas} also shows that $f_{\rm gas}$ increases at fixed halo mass toward earlier times. This evolution is strongest for group-scale halos and becomes progressively weaker toward the most massive clusters, consistent with the cumulative redistribution of gas by feedback becoming increasingly important toward low redshift.

The stellar fraction exhibits the opposite mass dependence, decreasing steadily from groups toward massive clusters. At $z=0$, the \FRONTIERE relation follows the overall trend measured by \citet{lagana2013}, \citet{gonzalez2013}, \citet{chiu2016}, and \citet{kravtsov2018}, lying within the observational spread across the group and cluster mass range. The agreement in normalization is consistent with the calibration to the galaxy stellar mass function (Section~\ref{sec:calib}), although this constraint does not uniquely determine the stellar content of halos at fixed mass. The decline in $f_\star$ reflects the decreasing integrated efficiency with which halo baryons are converted into stars as halo mass increases, complementing the simultaneous rise in the gas fraction. The redshift evolution differs between the two components, however, with $f_\star$ changing little through $z\sim1$ over most of the presented mass range, in line with the weak redshift dependence inferred observationally over this interval (see, e.g., \cite{chiu2016}). By $z=2$, the relation is noticeably flatter, with $f_\star$ reduced at the group scale and enhanced toward the most massive halos relative to the lower-redshift relations.

Direct comparison of the stellar fractions is complicated by differences in how the extended stellar component is measured. \citet{gonzalez2013} find that the BCG and intracluster light contribute a substantial fraction of the total stellar content, particularly toward group scales, while \citet{kravtsov2018} similarly emphasize that conventional photometric measurements can miss the extended outskirts of massive central galaxies. In \FRONTIERE, $f_\star$ is computed using all stellar mass within the three-dimensional $R_{500c}$ aperture, naturally including both satellite galaxies and diffuse stellar material. Some of the normalization differences among the observational datasets may therefore reflect variations in aperture, projection, and treatment of the BCG and intracluster light rather than differences in the underlying stellar content alone.

Combining the gaseous and stellar components, the $z=0$ baryon fraction (dashed line in Figure~\ref{fig:fgas}) increases with halo mass, paralleling the trend in the gas fraction. At $M_{500c}\sim10^{13}\,M_\odot$, roughly half of the cosmic baryon fraction is contained within $R_{500c}$, indicating that the larger stellar contribution at group scales only partially compensates for their reduced gas content. Toward the most massive clusters, $f_{\rm baryon}$ approaches the cosmic value as gas accounts for an increasingly large fraction of the baryonic mass. Overall, \FRONTIERE reproduces the observed opposing mass trends of the gaseous and stellar components while transitioning from substantial baryon depletion within $R_{500c}$ at group scales to a nearly closed baryon budget in the most massive clusters, despite the somewhat elevated group-scale gas fractions associated with the adopted feedback calibration.

\subsection{X-ray and SZ Scaling Relations}\label{subsec:scaling}

\begin{figure*}[htp]
    \centering
    \includegraphics[width=0.95\textwidth]{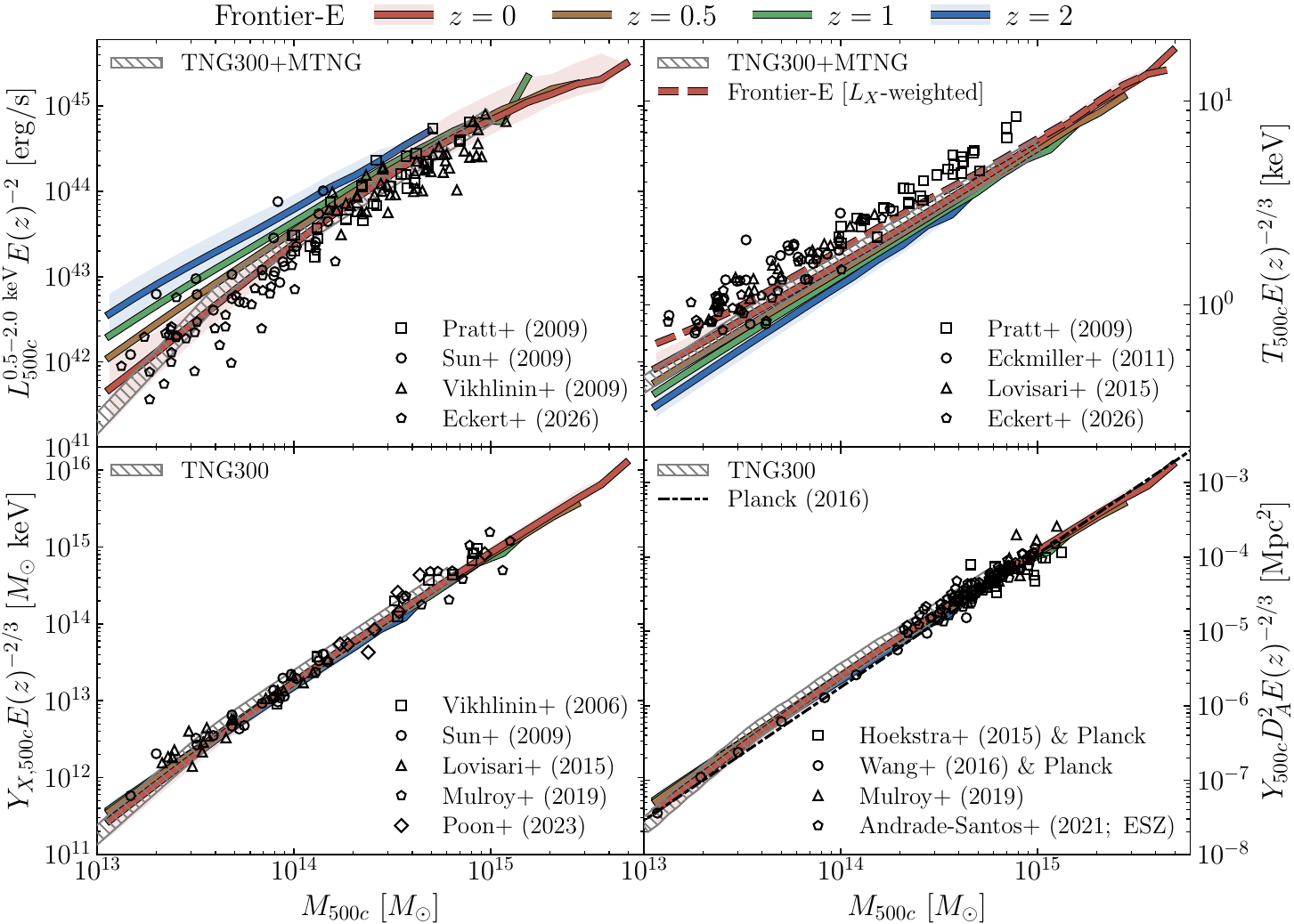}
    \caption{ICM scaling relations with halo mass for the rest-frame $0.5$--$2.0\,{\rm keV}$ X-ray luminosity $L_X$ (upper left), gas temperature $T$ (upper right), $Y_X\equiv M_{\rm gas}T$ (lower left), and integrated SZ signal $D_A^2Y_{\rm SZ}$ (lower right). All quantities are measured within $R_{500c}$. Colored curves trace the \FRONTIERE\ medians at $z=0$, $0.5$, $1$, and $2$, with 16th--84th percentile bands where shown. The $L_X$ and $T$ relations include the cluster core, whereas $Y_X$ uses a core-excised temperature measured over $0.15R_{500c}<r<R_{500c}$. The temperature relation is mass-weighted, with a dashed curve for the $L_X$-weighted result at $z=0$. Observational measurements are identified in each panel. The SZ compilation combines the \citet{hoekstra2015} weak-lensing masses with Planck SZ measurements from the updated PSZ1 catalog \citep{planck2015}, and the \citet{wang2016} weak-lensing-calibrated halo masses with Planck LBG-stacked SZ measurements \citep{planck2013}; the \citet{planck2016} scaling relation is presented separately. The gray hatched bands represent the combined $z = 0$ \TNGTHREE--\MTNG fits of \citet{aldas2026} for $L_X$ and mass-weighted $T$, and the \TNGTHREE results of \citet{pop2022} for $Y_X$ and $Y_{\rm SZ}$. \FRONTIERE\ closely follows these simulation predictions across all four relations and is broadly consistent with observations, albeit with a somewhat lower mass-weighted temperature normalization. At $z=0$, the \FRONTIERE\ relations extend to $M_{500c}\sim5\times10^{15}\,M_\odot$, reaching a mass regime sparsely sampled by observations.}
    \label{fig:cluster_scaling}
\end{figure*}

\begin{figure*}[htp]
    \centering
    \includegraphics[width=0.95\textwidth]{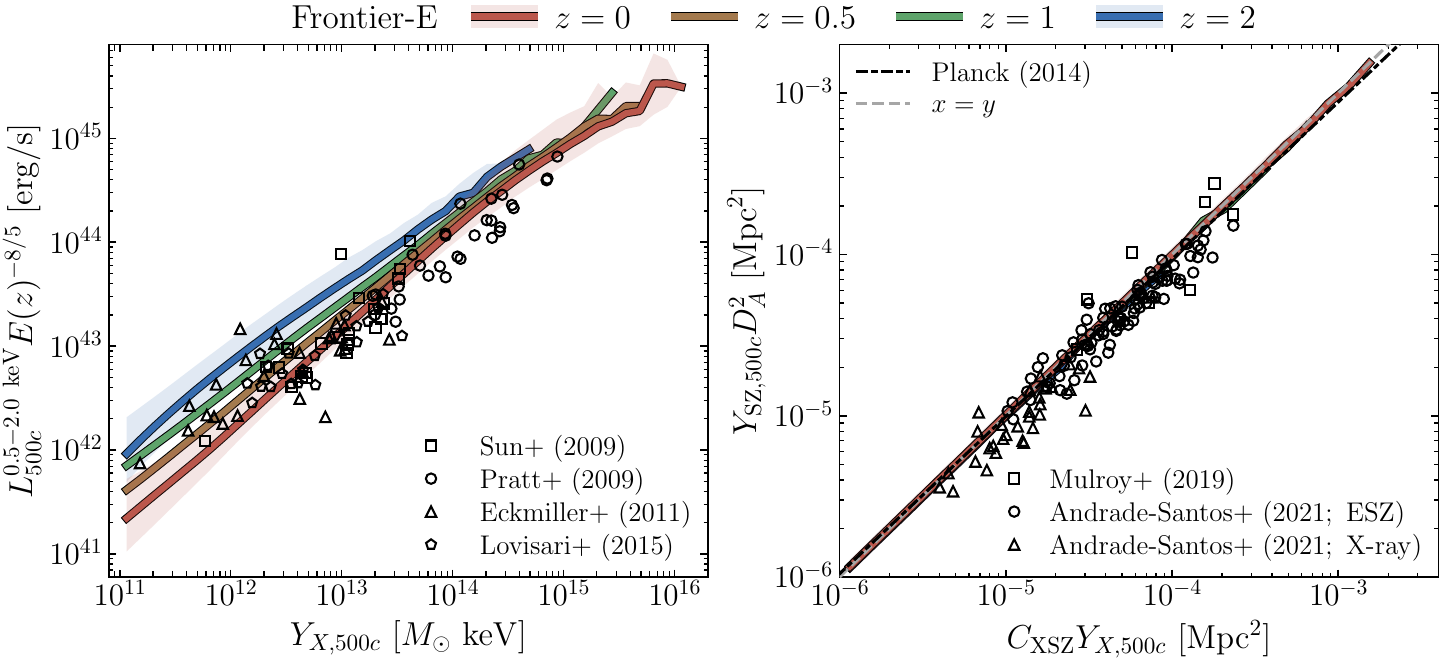}
    \caption{ICM cross-scaling relations for $L_X-Y_X$ (left) and $Y_{\rm SZ}-Y_X$ (right). Colored curves show the \FRONTIERE\ medians at $z=0$, $0.5$, $1$, and $2$. Shading denotes the 16th--84th percentile range. Definitions and data sources follow Figure~\ref{fig:cluster_scaling}. $Y_X$ is converted to SZ-equivalent units using $C_{\rm XSZ}\equiv\sigma_T/(m_ec^2\mu_em_p) = 1.416\times10^{-19}\,{\rm Mpc}^2/(M_\odot\,{\rm keV})$ \citep{arnaud2010}. The gray dashed line marks equality between the thermal proxies. Additional comparisons include the \citet{planck2014} scaling relation and the ESZ and X-ray-selected samples of \citet{andrade-santos2021}. \FRONTIERE\ reproduces both the observed $L_X-Y_X$ scaling and the near-linear correspondence between the X-ray and SZ thermal proxies.}
    
    \label{fig:cluster_cross_scaling}
\end{figure*}

We next examine how gas temperature, luminosity, and integrated thermal measures of the ICM scale with halo mass, providing key observables for X-ray and Sunyaev--Zel'dovich (SZ) cluster surveys. Whereas the gas fractions discussed in Section~\ref{subsec:fgas} characterize the baryonic content of groups and clusters, the quantities examined here also depend on the spatial distribution and thermodynamic state of the gas. We compare these mass scalings with observations in the local Universe and use \FRONTIERE to study the redshift evolution out to $z=2$. We further examine how the ICM observables scale with one another and how X-ray luminosity varies with stellar mass, probing the consistency of different measures of the hot gas and its connection to the stellar component.

For the observational comparison, we combine X-ray measurements of nearby groups and clusters, weak-lensing-calibrated cluster samples, SZ-selected samples and stacked SZ measurements, and stacked X-ray constraints extending to lower-mass systems, drawing on \citet{vikhlinin2006,vikhlinin2009,pratt2009,sun2009,eckmiller2011,lovisari2015,hoekstra2015,wang2016,mulroy2019,poon2023,andrade-santos2021,eckert2026,anderson2015,zhang2024}. For individual observational data points, we restrict the compiled samples to systems at redshifts $z<0.2$. X-ray luminosities reported in the $0.1$--$2.4\,{\rm keV}$ band are converted to the adopted $0.5$--$2.0\,{\rm keV}$ band using the temperature-dependent conversion factors of \citet{bohringer2004}.

Figure~\ref{fig:cluster_scaling} shows the resulting mass scaling relations for the rest-frame $0.5$--$2.0\,{\rm keV}$ X-ray luminosity $L_X$, gas temperature $T$, the X-ray thermal proxy $Y_X$, and the integrated SZ signal $D_A^2Y_{\rm SZ}$, with all quantities measured within $R_{500c}$. To isolate departures from the leading self-similar evolution \citep{kaiser1986,kravtsov2012}, we scale each relation by the corresponding $E(z)$ dependence indicated in the panels, where $E(z)\equiv H(z)/H_0$ is the ratio of the Hubble parameter at redshift $z$ to its present-day value. The nominal soft-band luminosity scaling, $L_X\propto E^2(z)M_{500c}$, assumes an approximately temperature-independent emissivity at fixed emission measure. The same assumption yields $L_X\propto E(z)^{8/5}Y_X^{3/5}$ under self-similarity. 

For the X-ray quantities, we include only hot gas with $T>10^5\,{\rm K}$, neglecting direct contributions from discrete X-ray sources such as AGN and X-ray binaries. $L_X$ is computed by integrating the soft-band \CLOUDY-based volumetric emissivity over the gas particle volumes (Appendix D of \citetalias{frontiere2025mod}). We define $Y_X\equiv M_{\rm gas}T$ \citep{Kravtsov2006}, where $M_{\rm gas}$ is the hot-gas mass within $R_{500c}$ and $T$ is the mass-weighted core-excised temperature measured over $0.15R_{500c}<r<R_{500c}$. By contrast, the standalone $L_X$ and $T$ predictions include the core. For the gas temperature relation, we show mass-weighted temperatures, with an additional $L_X$-weighted result at $z=0$. The latter places greater weight on the gas contributing most strongly to the soft X-ray emission.

The integrated SZ signal is calculated as
\begin{equation}
\begin{aligned}
D_A^2Y_{\rm SZ}
&= \frac{\sigma_T}{m_ec^2}\int_{V_{500c}} P_e\,dV \\
&= \frac{\sigma_T k_{\rm B}}{m_ec^2}
\sum_{i\in V_{500c}}\frac{m_iT_i}{\mu_{e,i}m_p},
\end{aligned}
\end{equation}
where $D_A$ is the angular diameter distance, $P_e$ is the electron pressure, $\sigma_T$ is the Thomson cross-section, $m_e$ is the electron mass, and $\mu_{e,i}$ is the mean molecular weight per free electron for each gas particle. The sum includes gas particles of mass $m_i$ and temperature $T_i$ within $R_{500c}$ without a temperature cut.

At $z=0$, \FRONTIERE broadly reproduces the observed $L_X-M_{500c}$ relation across the group-to-cluster mass range, including both its normalization and the steepening toward group scales. After removing the leading self-similar evolution, the relation retains a modest redshift dependence at group masses, with higher-redshift systems somewhat more X-ray luminous at fixed mass, while the most massive clusters show weaker evolution. The temperature scaling similarly follows the observed mass dependence, albeit with its mass-weighted normalization lying somewhat below the local measurements. Weighting the gas by its X-ray luminosity shifts the inferred temperatures closer to the observed locus, indicating that the gas contributing most strongly to the soft X-ray emission is hotter, on average, than the bulk gas represented by the mass-weighted estimate.

The integrated thermal proxies $Y_X$ and $Y_{\rm SZ}$ are also well reproduced. At $z=0$, the $Y_X-M_{500c}$ relation matches both the observed normalization and mass dependence across the group-to-cluster regime. Since $Y_X$ combines the gas mass with the core-excised temperature, the somewhat elevated gas content of groups discussed in Section~\ref{subsec:fgas} and their lower temperature normalization act in opposite directions, helping to preserve the observed scaling. 
The agreement with the measured $Y_{\rm SZ}-M_{500c}$ relation further indicates that the model captures the total thermal content of the ICM. After removing the leading self-similar evolution, both thermal proxies show comparatively weak redshift dependence.

For comparison, Figure~\ref{fig:cluster_scaling} also includes the combined \TNGTHREE and \MTNG fits of \citet{aldas2026} for $L_X$ and the mass-weighted temperature, together with the \TNGTHREE predictions of \citet{pop2022} for $Y_X$ and $Y_{\rm SZ}$. \FRONTIERE shows very close agreement with these results across all four observables over the full group-to-cluster mass range, spanning quantities with different sensitivities to the gas density and thermal state. The lower temperature normalization is also present in the \TNGTHREE--\MTNG results, while \citet{pop2022} find that a mock X-ray analysis improves the temperature agreement at group scales but leaves the most massive \TNGTHREE clusters systematically cool, indicating that the offset is not simply a consequence of using a mass-weighted temperature. More generally, this close correspondence is qualitatively consistent with the similar subgrid models, including the treatments of galactic winds and two-mode AGN feedback, although these components were implemented and calibrated independently in \CRKHACC.

Figure~\ref{fig:cluster_cross_scaling} compares the ICM observables directly to assess their mutual consistency. The $L_X-Y_X$ relation contrasts the density-sensitive soft X-ray luminosity with an integrated X-ray thermal proxy, while the $Y_{\rm SZ}-Y_X$ relation compares two measures of the thermal content of the ICM derived from X-ray and SZ measurements. These comparisons provide a complementary view of the gas thermodynamics beyond the individual mass scalings shown in Figure~\ref{fig:cluster_scaling}.

The $z=0$ \FRONTIERE $L_X-Y_X$ relation broadly reproduces the observations across the group-to-cluster regime. The agreement indicates that the soft X-ray luminosity produced by the simulated gas density structure is consistent with its integrated thermal content as traced by $Y_X$. The residual redshift evolution of the scaled luminosity follows the same qualitative trend as in the $L_X-M_{500c}$ relation. The $Y_{\rm SZ}-Y_X$ relation is likewise well reproduced, with \FRONTIERE following the observed near-linear scaling and relative normalization of the two thermal proxies. Its redshift evolution is also weak, indicating that the correspondence between the X-ray- and SZ-derived measures of the ICM thermal content remains approximately preserved.

\begin{figure}
    \centering
    \includegraphics[width=\linewidth]{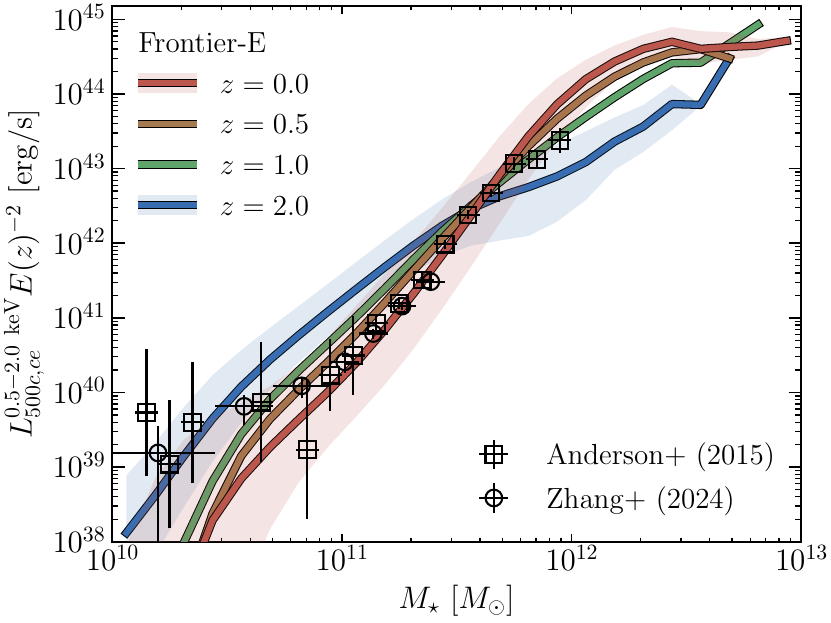}
    \caption{Core-excised X-ray luminosity as a function of stellar mass. Colored curves show the \FRONTIERE\ medians at $z=0$, $0.5$, $1$, and $2$, with shading denoting the 16th--84th percentile range. The X-ray luminosity is measured in the rest-frame $0.5$--$2.0\,{\rm keV}$ band over $0.15R_{500c}<r<R_{500c}$, while stellar masses are measured within the fiducial 50 pkpc galaxy aperture. Low-redshift observations from \citet{anderson2015,zhang2024} are shown for comparison. \FRONTIERE\ reproduces both the overall normalization and mass dependence of the observed relation.}
    \label{fig:lx_mstar}
\end{figure}

Finally, we consider the $L_X-M_\star$ relation shown in Figure~\ref{fig:lx_mstar}, which links the X-ray emission from the hot gaseous atmosphere directly to the assembled stellar population and thereby constrains the coupled stellar and gaseous components of groups and clusters. Here, $L_X$ is measured over $0.15R_{500c}<r<R_{500c}$, in contrast to the core-included luminosities used above, to match the aperture of the observational measurements from \citet{anderson2015}. \citet{zhang2024}, also shown for comparison, instead infer the hot gas luminosity within $R_{500c}$ by accounting for emission from resolved and unresolved point sources. For consistency with the preceding $L_X-M_{500c}$ relation, we retain the same $E(z)^{-2}$ scaling of the X-ray luminosity to remove its nominal self-similar evolution. However, because the connection between stellar and halo mass evolves over time, this scaling is not expected to remove the full redshift evolution of the $L_X-M_\star$ relation.

At $z=0$, \FRONTIERE\ shows excellent agreement with the local observational measurements of the X-ray luminosity--stellar mass relation across most of the stellar-mass range probed by the data. This agreement is particularly informative given the sensitivity of the relation to both the stellar-to-halo mass connection and the amount, density structure, and thermal state of the surrounding hot gas. The scaled relation evolves relatively weakly up to $z=1$, indicating that the $E(z)^{-2}$ scaling captures much of the leading evolution of the X-ray signal. By $z=2$, a more pronounced mass-dependent departure is apparent, with higher luminosities at lower stellar masses and the reverse at the high-mass end, coincident with the stronger evolution of the stellar-to-halo mass relation at the same epoch (Figure~\ref{fig:galaxy_properties}).

\subsection{Intracluster Gas Profiles}\label{subsec:profiles}

\begin{figure*}[htp]
    \centering
    \includegraphics[width=0.95\textwidth]{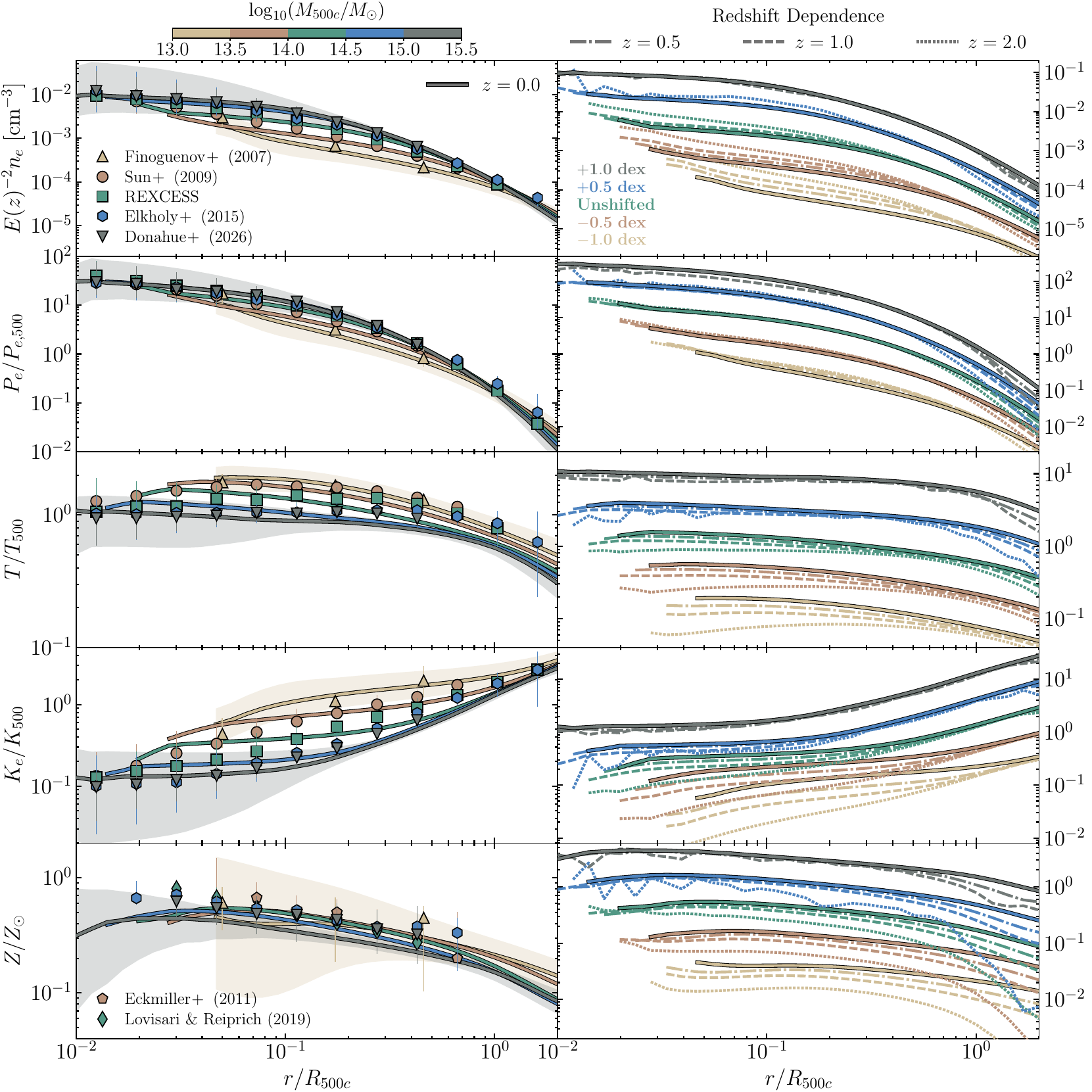}
    \caption{Radial structure of the hot intracluster medium in \FRONTIERE. From top to bottom, the rows show the median electron number density, electron pressure, temperature, entropy, and metallicity profiles for five half-dex mass bins spanning $10^{13}<M_{500c}/M_\odot<10^{15.5}$, distinguished by color. \textbf{Left column:} The $z=0$ \FRONTIERE\ profiles are compared with local X-ray measurements \citep{finoguenov2007,sun2009,sun2011,eckmiller2011,elkholy2015,lovisari2019}, together with the REXCESS analyses \citep{croston2008,pratt2010,arnaud2010} and ACCEPT~2.0 \citep{donahue2026}. Shading denotes the simulated 16th--84th percentile range for the lowest- and highest-mass bins. Observational systems are restricted to $z<0.2$ and the corresponding \FRONTIERE\ mass interval, except for the highest-mass comparison, where ACCEPT~2.0 systems with $10^{14.8}<M_{500c}/M_\odot<10^{15.5}$ are included. Markers are color-matched to their respective simulation mass bins. \textbf{Right column:} The simulated profiles are shown at $z=0$, $0.5$, $1$, and $2$, distinguished by line style and excluding the highest-mass bin at $z=2$. For clarity, the profiles are offset vertically by $+1.0$, $+0.5$, $0$, $-0.5$, and $-1.0$ dex from the highest- to lowest-mass bin, respectively. \FRONTIERE\ broadly reproduces the observed normalization, radial structure, and mass dependence of the local ICM profiles across more than two decades in halo mass. The scaled profiles exhibit little redshift evolution for massive clusters and increasingly pronounced evolution toward group masses, with pressure remaining comparatively stable.}
    \label{fig:icm_profiles}
\end{figure*}

The integrated ICM observables described above characterize the radiative output and thermal content of groups and clusters, but do not by themselves establish whether the gas is distributed realistically within individual halos. We therefore examine the radial structure of the hot intracluster gas in \FRONTIERE. Figure~\ref{fig:icm_profiles} presents the electron density, pressure, temperature, entropy, and metallicity profiles for five half-dex mass bins spanning $10^{13}<M_{500c}/M_\odot<10^{15.5}$, with radius expressed in units of $R_{500c}$. The large simulation volume enables a statistical characterization of the ICM structure across this full mass range, with thousands of clusters populating even the highest mass bin at $z=0$ (Table~\ref{tab:cluster_counts}). The left column compares the present-day profiles with local observations, while the right column shows their evolution within the same mass intervals at $z=0$, $0.5$, $1$, and $2$. For visual clarity, the profiles in the right column are vertically offset by $+1.0$, $+0.5$, $0$, $-0.5$, and $-1.0$ dex across the five mass bins, from highest to lowest mass.

Throughout this analysis, hot gas is defined by $T>10^5\,{\rm K}$, consistent with the X-ray predictions in Section~\ref{subsec:scaling}. Electron density and pressure of this hot phase are evaluated within spherical shells as
\begin{equation}
n_e=\frac{\sum_{i\in\mathrm{hot}} n_{e,i}V_i}{V_{\rm shell}}, \qquad P_e=\frac{\sum_{i\in\mathrm{hot}} n_{e,i}k_{\rm B}T_iV_i}{V_{\rm shell}},
\end{equation}
where $V_i$ is the volume associated with gas particle $i$ and $V_{\rm shell}$ is the geometric shell volume. Temperature and metallicity are mass-weighted over the hot gas according to
\begin{equation}
S=\frac{\sum_{i\in\mathrm{hot}} S_i m_i}{\sum_{i\in\mathrm{hot}} m_i}, \qquad S\in\{T,Z\}.
\end{equation}
For consistency with observational analyses, we construct the entropy profile from the temperature and electron-density profiles as $K_e=k_{\rm B}T/n_e^{2/3}$, rather than by averaging the entropy of individual gas particles.

To assess departures from the self-similar expectations of gravitational structure formation, we normalize the temperature, pressure, and entropy profiles by their characteristic halo scales \citep{arnaud2010,pratt2010}, defined as
\begin{align}
k_{\rm B}T_{500} &= \frac{\mu m_p G M_{500c}}{2R_{500c}}, \label{eq:T500}\\
P_{e,500} &= \frac{1500f_bH^2(z)}{8\pi G\mu_e m_p}\,k_{\rm B}T_{500}, \label{eq:P500}\\
K_{500} &= k_{\rm B}T_{500}\left[\frac{8\pi G\mu_e m_p}{1500f_bH^2(z)}\right]^{2/3}, \label{eq:K500}
\end{align}
where $G$ is the gravitational constant and $m_p$ is the proton mass. For these normalizations, we adopt the \FRONTIERE\ cosmic baryon fraction $f_b\equiv\Omega_b/\Omega_m=0.158$ and mean molecular weights appropriate for a fully ionized primordial gas, $\mu=0.59$ and $\mu_e=1.14$. In the self-similar limit, $n_e$ scales with the critical density, $\rho_{\rm crit}(z)\propto E^2(z)$, without a leading mass dependence. We therefore show $E(z)^{-2}\,n_e$ in Figure~\ref{fig:icm_profiles}. For metallicity profiles, we adopt the same \CLOUDY solar metal mass fraction, $Z_\odot=0.012947$, used for the galaxy metallicity relations (Section~\ref{subsec:galaxy_properties}). Since the \FRONTIERE\ enrichment model tracks total metallicity rather than individual elements, we infer approximate total metal mass fractions from the observed X-ray abundances using the solar composition assumed in each study and normalize them by our adopted $Z_\odot$.

To compare the profiles with observations, we compile local X-ray measurements from \textit{Chandra} and \textit{XMM-Newton}, selecting datasets representative of each of the five halo mass bins. At group scales, we use the measurements of \citet{finoguenov2007} and \citet{sun2009,sun2011}. Intermediate-mass clusters are represented by the REXCESS measurements of electron density \citep{croston2008}, entropy \citep{pratt2010}, and pressure \citep{arnaud2010}, with temperature profiles derived from the pressure and density measurements using $k_{\rm B}T=P_e/n_e$. We supplement the metallicity comparison with the measurements of \citet{eckmiller2011} and \citet{lovisari2019}. At higher masses, we draw on the profiles of \citet{elkholy2015} together with ACCEPT~2.0 \citep{donahue2026}. 

For each dataset, we restrict the observational sample to $z<0.2$ and the assigned $M_{500c}$ interval before constructing the median profiles. The only exception is the highest-mass bin, where the ACCEPT~2.0 interval extends down to $10^{14.8}\,M_\odot$ to retain sufficient statistics. We adopt the published masses and radii and apply the self-similar normalizations (\cref{eq:T500,eq:P500,eq:K500}) using the \FRONTIERE\ cosmology. We do not, however, reproduce the individual sample selection functions or forward-model their X-ray analyses. The comparisons therefore assess the predicted profile normalization, radial structure, and mass dependence rather than provide a formal statistical test of identically selected populations.

The \FRONTIERE\ thermodynamic profiles in Figure~\ref{fig:icm_profiles} show very good agreement with the local measurements, reproducing both the radial structure of the ICM and its departures from self-similarity. Across the four quantities, the separation between mass bins is generally larger at small and intermediate radii and diminishes toward $R_{500c}$. The scaled electron-density and pressure profiles are lower in groups than in massive clusters through much of the halo interior, with a weaker mass dependence for pressure. Similar trends are seen in REXCESS, where \citet{croston2008} found a temperature dependence of the scaled gas density at intermediate radii that weakens toward the cluster outskirts, while \citet{arnaud2010} measured an approximate pressure scaling of $P_e/P_{e,500}\propto M_{500c}^{0.12}$, with no significant mass dependence near $R_{500c}$. The stronger deviations from self-similarity in groups are consistent with feedback redistributing gas more efficiently in shallower potentials \citep{mccarthy2011,braspenning2024}.

For massive clusters, the close correspondence between the simulated and observed density profiles is expected, since these were used to calibrate the fiducial model (Section~\ref{sec:calib}). The continued agreement in the lower-mass bins is of greater interest, as the density profiles at these masses were not explicitly constrained during calibration. Moreover, the model reproduces these profiles despite predicting group gas fractions toward the upper end of the observed range (Figure~\ref{fig:fgas}).

In contrast to the electron-density and pressure predictions, the normalized temperature and entropy profiles reach progressively higher values toward lower halo masses. Groups exhibit more pronounced temperature peaks at intermediate radii than massive clusters, following the trends reported by \citet{sun2009}. The entropy profiles of lower-mass systems also have the shallower slopes at intermediate radii identified by \citet{sun2009} and \citet{pratt2010}, reducing the separation between mass bins toward the outskirts. The combination of elevated normalized entropy and lower gas fractions in groups relative to massive clusters is consistent with the preferential ejection of low-entropy gas from their progenitor halos by AGN feedback \citep{mccarthy2011}. Such a mechanism simultaneously depletes the gas content of groups and raises the characteristic entropy of the ICM primarily by selectively removing its lowest-entropy component, rather than through direct heating of the gas that is ultimately retained.

As shown in Figure~\ref{fig:icm_profiles}, the simulated temperature and entropy profiles agree well with the observational data in both shape and normalization, although the predicted values are slightly lower at some radii in the intermediate- and high-mass bins. The temperature offsets are consistent with the slightly lower normalization of the mass-weighted temperature--mass relation (Figure~\ref{fig:cluster_scaling}). Given the closer agreement in electron density, these offsets are also reflected in the derived entropy profiles ($K_e\propto Tn_e^{-2/3}$). However, these small discrepancies should not be overinterpreted, as the \FRONTIERE\ temperatures are mass-weighted over the hot gas rather than derived from X-ray spectroscopy.

Having characterized the local ICM structure, we examine the redshift evolution of the four thermodynamic quantities (right column of Figure~\ref{fig:icm_profiles}). For massive clusters, the profiles evolve nearly self-similarly, in line with results from the \FLAMINGO\ simulations \citep{braspenning2024}. Observational studies likewise indicate approximately self-similar evolution in cluster outskirts, with stronger departures in the cores \citep{ghirardini2021}, and little evolution in the scaled pressure profiles \citep{melin2023}. 

Toward lower masses, however, the redshift dependence becomes more pronounced, with scaled electron densities increasing and normalized temperatures decreasing with redshift at fixed halo mass. The density trend parallels the evolution of group gas fractions (Figure~\ref{fig:fgas}), with both potentially reflecting cumulative gas redistribution by feedback. Changes in the dynamical state of the halo population may also contribute, as previous simulations have found smaller departures from self-similar evolution in relaxed systems \citep{barnes2017}, with disturbed low-mass clusters exhibiting density and temperature trends similar to those seen here \citep{correamagnus2026}. The opposing redshift trends in density and temperature partially offset one another in the pressure profiles, while both act to reduce the normalized entropy at earlier epochs. The comparatively weak evolution of the pressure profiles is consistent with that of the integrated $Y_{\rm SZ}$--$M_{500c}$ relation (Figure~\ref{fig:cluster_scaling}).

Turning to the chemical structure of the ICM, we find that the metallicity profiles (bottom row of Figure~\ref{fig:icm_profiles}) reproduce the central enhancement and subsequent radial decline seen in the observations. The agreement is particularly close for systems in the mass range $10^{13.5}<M_{500c}/M_\odot<10^{14.5}$, as evidenced by the measurements of \citet{eckmiller2011} and \citet{lovisari2019}. In contrast to the thermodynamic predictions, the metallicity profiles exhibit relatively little mass dependence, especially at intermediate radii. Previous simulations have shown that AGN feedback helps establish this behavior by facilitating the dispersal of metals into the ICM, with its absence leading to substantially lower gas metallicities in groups \citep{truong2019}. The agreement with observations is somewhat weaker toward the high-mass end, where the \FRONTIERE\ predictions tend to lie below the measurements of \citet{elkholy2015} and ACCEPT~2.0, although the latter remain broadly compatible with the predicted halo-to-halo scatter.

As with the thermodynamic quantities, the metallicity profiles show little redshift evolution for the most massive clusters, consistent with observational evidence for predominantly early enrichment of the ICM \citep{mcdonald2016,mantz2017,flores2021}. Simulation studies support this picture, attributing the weak evolution of metallicity in cluster outskirts to the accretion of gas enriched at early times, allowing the metal content of the ICM to grow without a corresponding increase in metallicity \citep{biffi2018,vogelsberger2018}. In groups, by contrast, metallicities decline more steeply with redshift, particularly at larger radii. This stronger evolution may reflect changes in metal redistribution, as well as dilution associated with the larger gas fractions at earlier epochs.

The ICM metallicity results are noteworthy in the context of the chemical enrichment prescription employed in \CRKHACC. As described in \citetalias{frontiere2025mod}, the \FRONTIERE\ configuration adopts a resolution-dependent minimum ISM metallicity to account for unresolved early enrichment and limits direct metal loading by galactic winds. While these choices were motivated by the stellar and star-forming ISM mass--metallicity relations shown in Figure~\ref{fig:galaxy_properties}, reproducing galaxy metallicities does not guarantee a realistic chemical structure of the ICM, which also depends sensitively on the redistribution of gas and metals by feedback. It is therefore encouraging that the combined enrichment and feedback prescriptions yield realistic ICM metallicity profiles without having been calibrated to these measurements.

In summary, our collective results demonstrate that \FRONTIERE\ reproduces the integrated baryonic and thermal properties and the internal thermodynamic and chemical structure of systems ranging from galaxy groups to the most massive clusters. This combination of predictive fidelity and statistical reach makes \FRONTIERE\ particularly well suited for mock survey studies and the interpretation of group and cluster observations.

\section{Baryonic Effects on Structure Formation}\label{sec:baryonic_structure}

We now investigate how baryonic physics affects the formation and distribution of cosmic structure in \FRONTIERE. Accurate modeling of the matter field and halo populations is necessary for cosmological inference from weak-lensing, galaxy-clustering, and cluster surveys, where neglecting baryonic effects can introduce systematic biases \citep[e.g.,][]{bocquet2016,chisari2019,arico2023}. Large cosmological volumes capture long-wavelength modes and provide the statistical reach needed to characterize these effects across a broad range of scales, halo masses, and redshifts. \FRONTIERE\ extends such measurements to a multi-gigaparsec hydrodynamic volume, while its matched gravity-only counterpart provides a direct reference for isolating the impact of the adopted baryonic model.

We use the paired simulations to examine the baryonic response of the matter power spectrum and bispectrum (Section~\ref{subsec:matter_stats}), before considering changes in halo abundance, clustering, and internal structure (Section~\ref{subsec:halo_stats}). Through a matched-halo analysis, we show that the baryonic response of halo bias is predominantly a consequence of shifts in mass-based sample selection (Figure~\ref{fig:halobias}). We then expand the analysis to the hierarchical growth of halos and galaxies using the \FRONTIERE\ merger trees (Section~\ref{subsec:trees}), finding a considerably stronger mass dependence in the relative contribution of higher-order progenitors for galaxies than for halos (Figure~\ref{fig:infall_gmf}). In Appendix~\ref{app:correlationfunction}, we extend the clustering analysis to a comparison of the real-space correlation functions of the two simulations on BAO scales.

\subsection {Matter Clustering}\label{subsec:matter_stats}

\begin{figure*}[htp]
    \centering
    \includegraphics[width=0.48\textwidth]{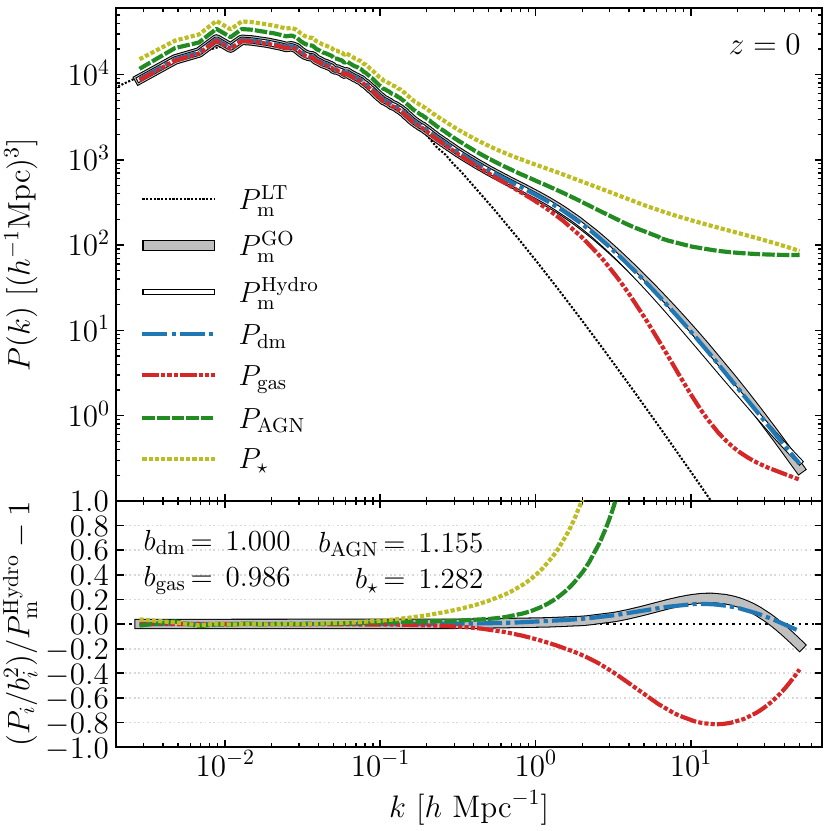}
    \includegraphics[width=0.48\textwidth]{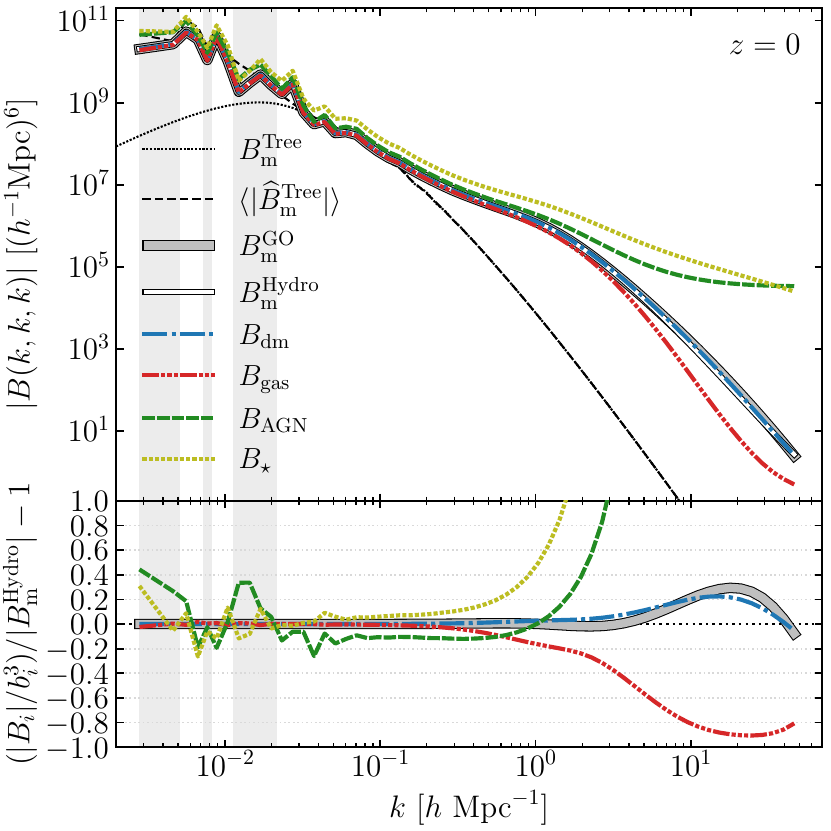} 
    \caption{Power spectrum (left) and equilateral bispectrum (right) at $z=0$ for total matter in the \FRONTIERE\ hydrodynamic and gravity-only simulations, together with the dark matter, gas, stellar, and AGN components of the former. Bispectrum magnitudes are shown, with gray shading marking bins where all measured bispectra are negative. The linear theory power spectrum $P^{\rm LT}_{m}$, tree-level equilateral bispectrum $B^{\rm Tree}_{m}$, and its finite-sampling expectation $\langle |\hat{B}^{\rm Tree}_{m}| \rangle$ are included as reference curves. The lower panels show fractional deviations from the corresponding total hydrodynamic matter statistics after accounting for large-scale relative bias, $P_i/(b_i^2P_m^{\rm Hydro})-1$ and $|B_i|/(b_i^3|B_m^{\rm Hydro}|)-1$, where $i$ denotes the individual hydrodynamic components or the gravity-only total matter field. The component biases indicated in the legend are measured from power spectrum ratios over $0.008\leq k\leq0.04\,h\,{\rm Mpc}^{-1}$, with unity adopted for the gravity-only field. The normalized measurements remain closely aligned on large scales but diverge in the nonlinear regime, with gas suppressed and the stellar and AGN components enhanced relative to total matter. The AGN power spectrum approaches the expected Poisson shot-noise plateau at high $k$.}
    \label{fig:power}
\end{figure*}

To characterize the clustering of the individual matter components in \FRONTIERE, we measure the power spectrum and bispectrum of the density contrast $\delta_i(\boldsymbol{x})=\rho_i(\boldsymbol{x})/\bar{\rho}_i-1$, where $\bar{\rho}_i$ is the mean density of component $i$. Density fields are constructed on a $12600^3$ mesh using cloud-in-cell mass assignment, with the corresponding window function deconvolved in Fourier space \citep{hockney1988,sefusatti2016}. For the AGN component, we use the dynamical particle masses rather than the internal black hole masses, consistent with our decomposition of the total matter density field into individual particle species. The bispectrum is computed using the fast Fourier transform--based estimator of \citet{scoccimarro2000}. To extend the measurements to higher wavenumbers, we combine spectra measured in the original simulation volume with those obtained after three successive folds of the particle distribution, reducing the box length by a factor of eight \citep{jenkins1998,colombi2009,arico2021}. No shot-noise subtraction is applied to the measured spectra.

\begin{figure}[t]
\centering
\includegraphics[width=\linewidth]{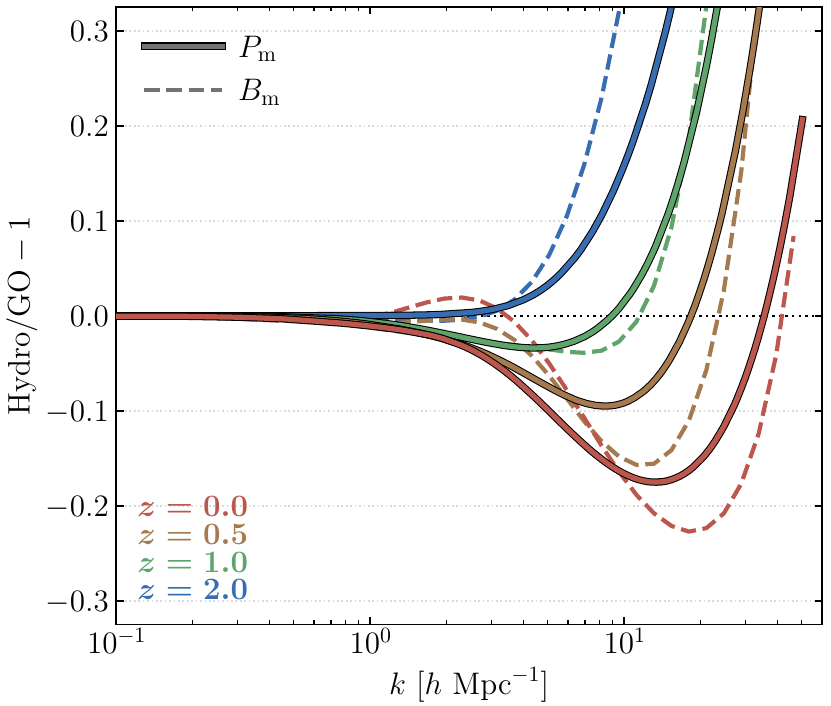}
    \caption{Fractional baryonic response of the total matter power spectrum (solid) and equilateral bispectrum (dashed), measured relative to the matched gravity-only simulation at $z = 0$, $0.5$, $1$, and $2$, as indicated by color. Both statistics remain unchanged on large scales. At $z=2$, the nonlinear response is predominantly positive, consistent with cooling and condensation enhancing clustering at early times. Toward lower redshift, stellar and AGN feedback increasingly suppress matter clustering, with maximum reductions at $z=0$ of approximately 18\% in the power spectrum and 23\% in the bispectrum, followed by a recovery toward higher $k$. The bispectrum also develops a distinct enhancement near $k\sim2\,h\,{\rm Mpc}^{-1}$, absent in the power spectrum.}
    \label{fig:ratio}
\end{figure}

\begin{figure}[t]
    \centering
    \includegraphics[width=\linewidth]{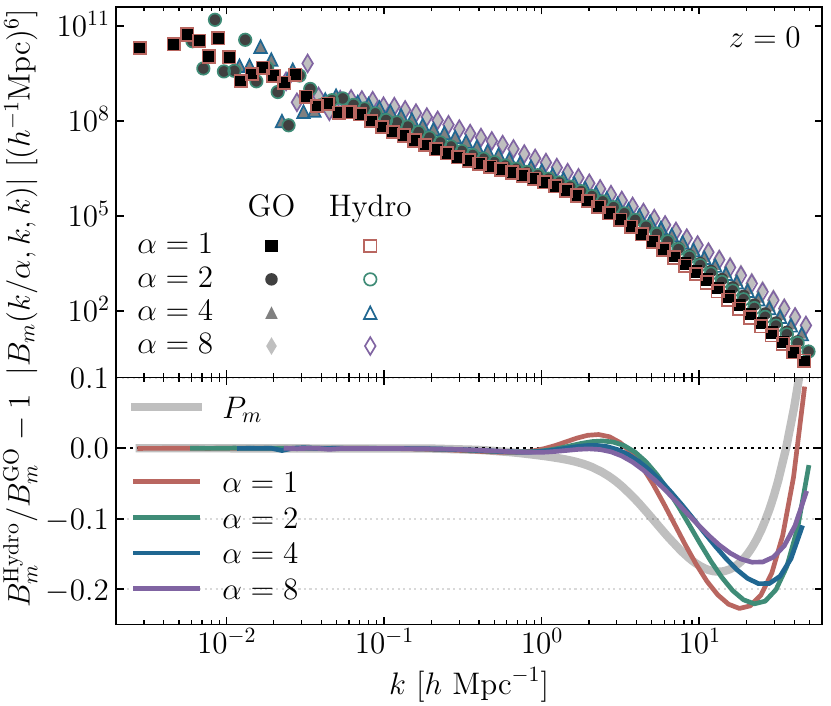}
    \caption{Total matter bispectrum at $z=0$ for isosceles triangles of the form $(k/\alpha,k,k)$, with $\alpha=1,2,4,$ and $8$. The upper panel shows the bispectrum magnitude for the hydrodynamic (open markers) and gravity-only (filled markers) simulations, with marker shape distinguishing triangle configurations. The lower panel shows the fractional baryonic response for each configuration, distinguished by color, together with that of the power spectrum in gray. The $\alpha=1$ case corresponds to the $z=0$ bispectrum curve in Figure~\ref{fig:ratio}. The bispectrum magnitude increases toward more squeezed configurations, while the baryonic response exhibits modest shape dependence and increasingly resembles that of the power spectrum as $\alpha$ increases.}
    \label{fig:bispec}
\end{figure}

Figure~\ref{fig:power} shows the power spectrum and equilateral bispectrum of the total matter in \FRONTIERE\ and its gravity-only counterpart at $z=0$, together with the dark matter, gas, stellar, and AGN components. For reference, we include the linear theory prediction $P^{\rm LT}_{m}(k)$ for the total matter power spectrum and the corresponding tree-level bispectrum prediction $B^{\rm Tree}_{m}(k)=12\left[P^{\rm LT}_{m}(k)\right]^2/\,7$ \citep{bernardeau2002}. Because we plot the magnitude of the bispectrum, we also show the corresponding finite-sampling expectation $\langle |\hat{B}^{\rm Tree}_{m}| \rangle$, which accounts for the effect of estimator variance on the absolute-valued measurement.\footnote{Assuming Gaussian sampling, $\hat{B}^{\rm Tree}_{m}\sim\mathcal{N}(B^{\rm Tree}_{m},\sigma_B^2)$. The expectation of the absolute-valued estimator follows the folded-normal mean: $\langle |\hat{B}^{\rm Tree}_{m}| \rangle=\sigma_B\sqrt{2/\pi}\exp[-(B^{\rm Tree}_{m})^2/(2\sigma_B^2)]+B^{\rm Tree}_{m}\,\mathrm{erf}[B^{\rm Tree}_{m}/(\sqrt{2}\sigma_B)]$. For equilateral configurations, we take the bispectrum variance, $\sigma_B^2=6V[P^{\rm LT}_{m}(k)]^3/N_{\rm tri}(k)$, where $V$ is the simulation volume and $N_{\rm tri}(k)$ is the number of sampled closing triangles in the bin \citep{scoccimarro2000}.}  This distinction matters on the largest scales, where the tree-level signal becomes comparable to the estimator uncertainty and sampling fluctuations can drive the measured bispectrum through zero. At $k\lesssim0.1\,h\,{\rm Mpc}^{-1}$, the total matter power spectrum broadly follows $P^{\rm LT}_{m}$, while the bispectrum magnitude similarly follows $\langle |\hat{B}^{\rm Tree}_{m}| \rangle$, before nonlinear evolution produces significant departures from these perturbative predictions.

The individual components likewise trace the same underlying density field on large scales, differing by approximately constant relative amplitudes. For a component whose density contrast is linearly biased relative to that of the total matter, $\delta_i\simeq b_i\delta_m$, the power spectrum and bispectrum have the leading dependences $P_i\propto b_i^2$ and $B_i\propto b_i^3$, respectively. The lower panels in Figure~\ref{fig:power} remove this leading bias dependence to highlight departures from this simple relation, showing $P_i/(b_i^2P_m^{\rm Hydro})-1$ and $(|B_i|/b_i^3)/|B_m^{\rm Hydro}|-1$. 

We measure $b_i=\langle[P_i(k)/P_m^{\rm Hydro}(k)]^{1/2}\rangle_k$ over $0.008\leq k\leq0.04\,h\,{\rm Mpc}^{-1}$, obtaining $b_{\rm gas}=0.986$, $b_\star=1.282$, $b_{\rm AGN}=1.155$, and a dark matter bias very close to unity. For the gravity-only field, we set $b_i=1$. The same power-spectrum-derived biases are applied to the bispectrum rather than fitting a separate normalization, allowing the expected $b_i^3$ behavior to be tested directly.

The ordering of these biases follows naturally from the distribution of the different components. Stars and AGN particles preferentially occupy collapsed, overdense regions and therefore have $b_i>1$, while gas is more extended and is depleted from dense regions by star formation and feedback, giving $b_{\rm gas}<1$. Radiative cooling and star formation concentrate baryons within collapsed structures, while stellar and AGN feedback heat and redistribute gas. 

By $z=0$, the resulting differences are substantially larger in the nonlinear regime. Gas clustering is strongly suppressed relative to the total matter field, whereas the stellar and AGN components are heavily enhanced. The AGN power spectrum flattens toward high $k$, consistent with the expected Poisson shot-noise level. Dark matter remains much closer to the total matter distribution, but develops a modest excess as the redistributed gas lowers the clustering amplitude of the total matter field relative to the collisionless component. For the remaining components, the equilateral bispectrum shows the same qualitative ordering but a larger separation, particularly for the gas and dark matter. The $b_i^3$ normalization also broadly captures the large-scale bispectrum behavior, although the AGN measurement is noticeably noisier. This consistency indicates that the relative clustering of the components on large scales is largely described by the same linear bias in both the two- and three-point statistics, with additional differences emerging in the nonlinear regime.

Figure~\ref{fig:ratio} shows the fractional baryonic response of the total matter power spectrum and equilateral bispectrum, measured relative to the gravity-only simulation from $z=2$ to $z=0$. Both statistics remain unchanged on large scales, with departures becoming apparent at wavenumbers $k\sim1\,h\,{\rm Mpc}^{-1}$. At low redshift, \FRONTIERE produces a broad suppression over intermediate scales, reaching roughly $18\%$ in the power spectrum at $z=0$, followed by an upturn at higher $k$. As illustrated by the comparison in Figure~\ref{fig:powerresponse}, the amplitude and characteristic scales of this suppression depend on the adopted baryonic model, with stellar and particularly AGN feedback influencing the efficiency of matter redistribution from dense structures. The recovery of power toward smaller scales is consistent with baryonic condensation through radiative cooling and star formation, although the response in this regime is sensitive to numerical resolution \citep{vandaalen2011,vandaalen2020}. With increasing redshift, the suppression weakens and the small-scale enhancement extends to progressively lower $k$, becoming the dominant response by $z=2$. This evolution follows the expected shift in the balance between baryonic condensation and feedback, with the latter becoming increasingly important toward lower redshift. In Appendix~\ref{app:lensing_validation}, we examine how these modifications to matter clustering propagate into the gravitational lensing convergence power spectrum.

The equilateral bispectrum follows a similar evolution but responds more strongly to these changes in the matter distribution. At $z=0$, its suppression reaches approximately $23\%$ before turning upward at the highest $k$. More notably, the bispectrum develops an enhancement near $k\sim2\,h\,{\rm Mpc}^{-1}$ before entering the suppression regime, with no comparably strong counterpart in the power spectrum. A similar low-redshift feature has been measured in \IllustrisTNG near $k\sim3\,h\,{\rm Mpc}^{-1}$, where it has been interpreted as a consequence of the late-time reaccretion of previously expelled gas onto massive halos and the resulting gravitational backreaction on the dark matter distribution. The enhancement is more apparent in the bispectrum owing to its greater sensitivity to massive halos \citep{foreman2020}. These differences between the power spectrum and bispectrum highlight the additional sensitivity of the three-point statistic to baryonic processes in the nonlinear regime.

We extend the bispectrum analysis by considering different triangle configurations. Figure~\ref{fig:bispec} shows the $z=0$ bispectrum for isosceles triangles of the form $(k/\alpha,k,k)$, with $\alpha=1,2,4,$ and $8$. In the upper panel, the absolute bispectrum increases as the triangles become more squeezed. Higher values of $\alpha$ shift the $k/\alpha$ leg to lower wavenumber, where the matter power is larger, producing a similar increase in both simulations. The baryonic response in the lower panel depends only modestly on triangle shape, with all four configurations showing the same broad behavior as the equilateral case, including the enhancement near $k\sim2\,h\,{\rm Mpc}^{-1}$, the subsequent suppression, and the upturn at the highest $k$.

As the triangles become increasingly squeezed, the enhancement weakens and the suppression becomes shallower. The $z=0$ power spectrum response, shown for comparison, highlights this trend, with the bispectrum curves more closely following its broad scale dependence as $\alpha$ increases, while retaining differences in the locations and amplitudes of individual features.
This behavior is consistent with the increasing similarity between the bispectrum and power spectrum responses found by \citet{foreman2020} for squeezed configurations.

\subsection {Halo Statistics and Structure}\label{subsec:halo_stats}

\begin{figure*}[htp]
    \centering
    \includegraphics[width=0.96\textwidth]{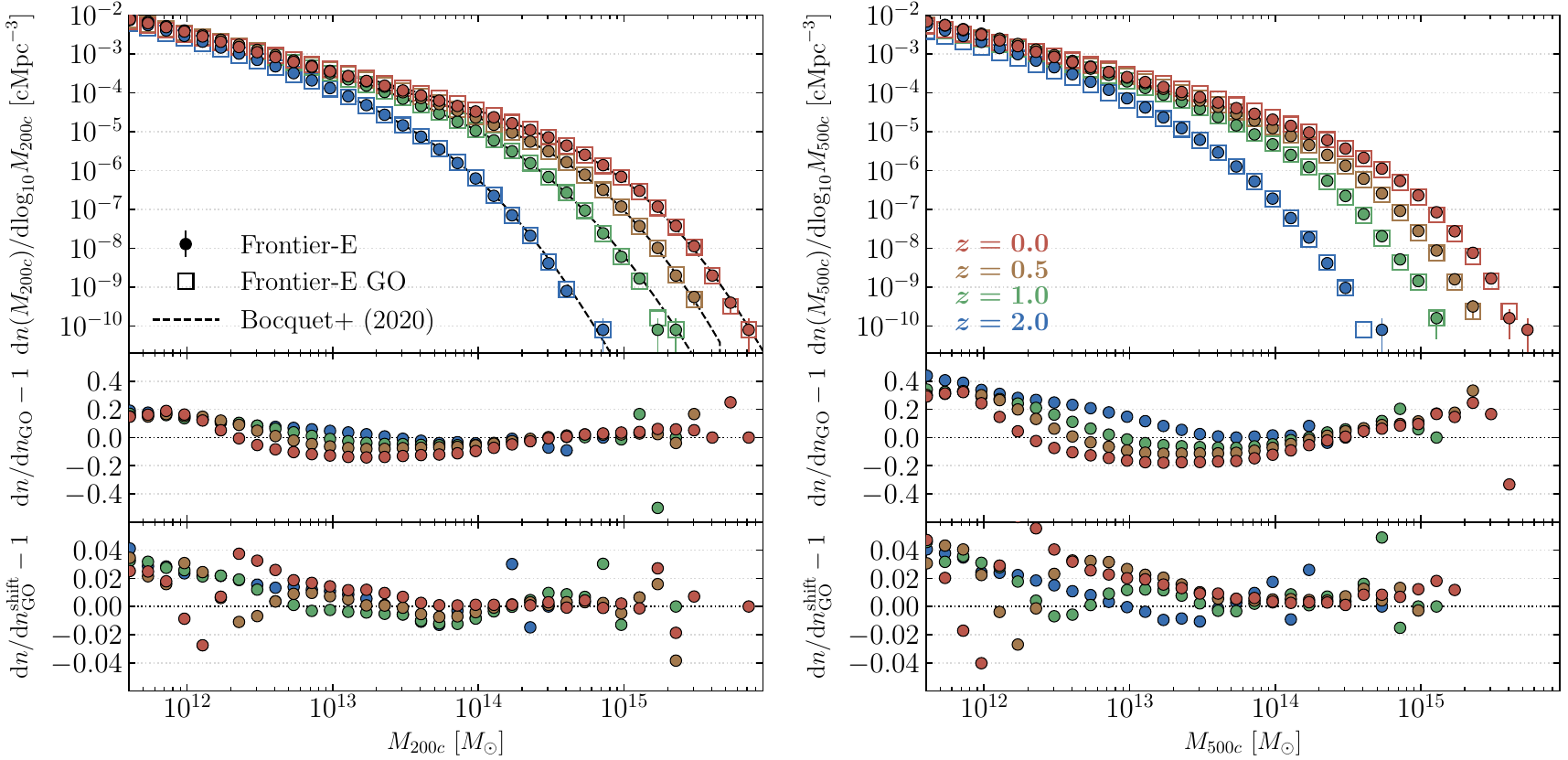}
    \caption{Halo mass functions (HMFs) in the hydrodynamic (filled circles) and gravity-only (open squares) \FRONTIERE\ simulations at $z = 0$, $0.5$, $1$, and $2$, as indicated by color, for $M_{200c}$ (left) and $M_{500c}$ (right). The upper panels show the differential HMFs with Poisson error bars, alongside the Mira-Titan emulator of \citet{bocquet2020} as a reference for $M_{200c}$. The middle panels plot the fractional hydrodynamic change relative to the gravity-only simulation, revealing a low-redshift suppression at intermediate masses and enhancements toward either end of the range, with larger deviations for $M_{500c}$. The bottom panels give the residual after shifting individual gravity-only halo masses according to the median matched halo mass response measured in Figure~\ref{fig:massratio} and recomputing the HMF. The simple mass remapping accounts for most of the HMF differences.}
    \label{fig:hmf}
\end{figure*}

Having examined the baryonic response of the matter field, we next turn to the halo population. Baryonic processes can alter both the enclosed mass and internal matter distribution of evolving halos. We compare the hydrodynamic and gravity-only \FRONTIERE\ simulations to quantify changes in halo abundance and the masses of matched objects, assess how these mass shifts affect large-scale bias, and examine changes in internal structure through the concentration--mass relation.

Figure~\ref{fig:hmf} shows the halo mass function (HMF) from $z=2$ to $z=0$, for both $M_{200c}$ and $M_{500c}$. For comparison, we include the Mira-Titan emulator of \citet{bocquet2020}, which agrees with the gravity-only $M_{200c}$ measurement. The overall HMF evolution is similar in both simulations, while the ratios in the middle panels reveal a clear mass- and redshift-dependent baryonic response. At low redshift, the abundance is enhanced for the smallest resolved objects ($M\lesssim10^{12}\;\mass$), becomes suppressed over intermediate masses, and recovers toward cluster scales, exceeding the gravity-only result by approximately 5\% for $M_{200c}$ and 15\% for $M_{500c}$ at the high-mass end. The larger departures at higher overdensity reflect the greater sensitivity of the halo interior to baryonic redistribution. The low-redshift suppression is qualitatively consistent with previous hydrodynamic simulations \citep[e.g.,][]{velliscig2014,bocquet2016,beltzmohrmann2021,hernandezaguayo2023,schaye2023flamingo}, although its amplitude and detailed mass dependence are sensitive to the adopted subgrid physics. In \FRONTIERE, the intermediate-mass suppression weakens at higher redshifts, while the positive response extends to progressively larger halo masses.

To examine the halo mass changes underlying the HMF response, we identify corresponding halos in the paired simulations. We construct a matched catalog using the 50 dark matter particles defining each halo core (Appendix~\ref{app:object_identification}). A candidate pair is accepted when more than half of these particles are found in a single halo in the counterpart simulation and the same association is recovered in the reverse direction. Similar particle-based bijective matching procedures have been used in other hydrodynamic simulation studies \citep[see, e.g.,][]{schaller2015,bose2019,wang2026}. For the mass ranges presented here, this procedure successfully identifies counterparts for more than 98\% of halos.

\begin{figure}[t]
    \centering
    \includegraphics[width=\linewidth]{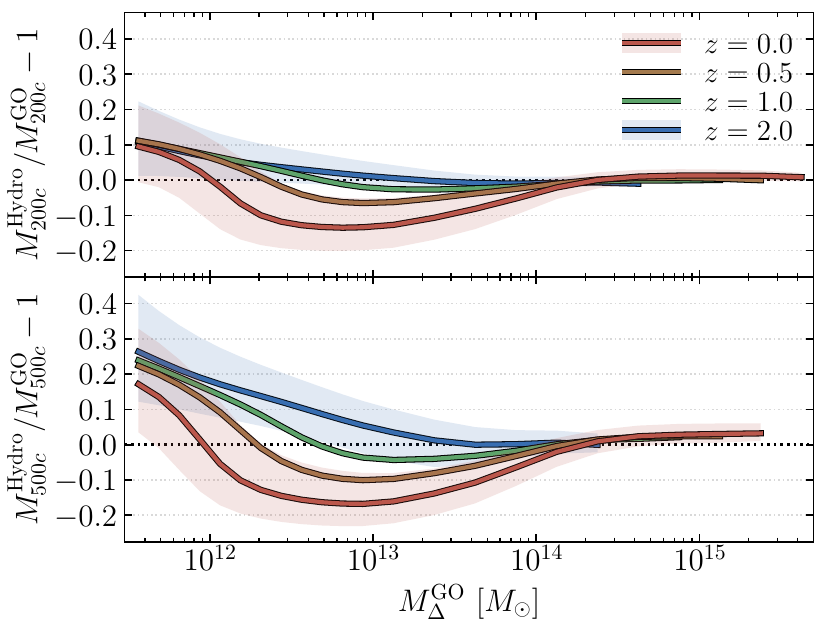}
    \caption{Baryonic mass response of matched halos in the hydrodynamic and gravity-only \FRONTIERE\ simulations at \mbox{$z=0$, $0.5$, $1$, and $2$}, shown for $M_{200c}$ (upper) and $M_{500c}$ (lower) as a function of the corresponding gravity-only halo mass. Bijective matching is performed using dark matter core particles. Solid curves trace the median fractional mass response at each redshift, with shading indicating the 16th--84th percentile range at $z=0$ and $2$. These mass shifts link the abundance differences in Figure~\ref{fig:hmf} to baryon-driven changes in enclosed halo mass. The response is positive at low halo masses, predominantly negative at group scales, and returns to positive values for massive clusters, particularly for $M_{500c}$. Mass reductions generally weaken toward higher redshift. The larger offsets at higher overdensity reflect the sensitivity of the inner halo to baryonic redistribution.}
    \label{fig:massratio}
\end{figure}

Figure~\ref{fig:massratio} shows the resulting matched halo mass ratios in \FRONTIERE. At $z=0$, the median mass reduction reaches roughly $10$--$15\%$ for $M_{200c}$ and approaches $20\%$ for $M_{500c}$ at intermediate halo masses. Toward the most massive clusters, the sign reverses, with enhancements of approximately 2\% and 4\%, respectively, similar to those found in previous hydrodynamic simulations \citep{cui2012,cui2018}. At higher redshift, these reductions weaken and the positive response extends over a broader range of halo masses. This behavior is consistent with the competition between cooling and feedback discussed for the matter clustering statistics in Section~\ref{subsec:matter_stats}. Cooling and condensation can increase the mass retained within halos, while stellar and AGN feedback can redistribute material toward larger radii, reducing the enclosed mass. The deeper gravitational potentials of massive clusters limit the effectiveness of this redistribution, allowing a net increase in the matter enclosed at higher overdensity.

The matched halo mass ratios provide a simple way to approximate the baryonic HMF response using the gravity-only halo catalog. Following similar approaches in previous studies \citep{velliscig2014,castro2021}, we rescale each gravity-only halo mass according to the median relation in Figure~\ref{fig:massratio} and recompute the HMF. The resulting fractional differences between the hydrodynamic and remapped gravity-only HMFs are shown in the bottom panels of Figure~\ref{fig:hmf}. This mass remapping accounts for most of the abundance differences for both $M_{200c}$ and $M_{500c}$, indicating that the median mass correction captures the bulk of the baryonic response.

\begin{figure}[t]
\centering
\includegraphics[width=\linewidth]{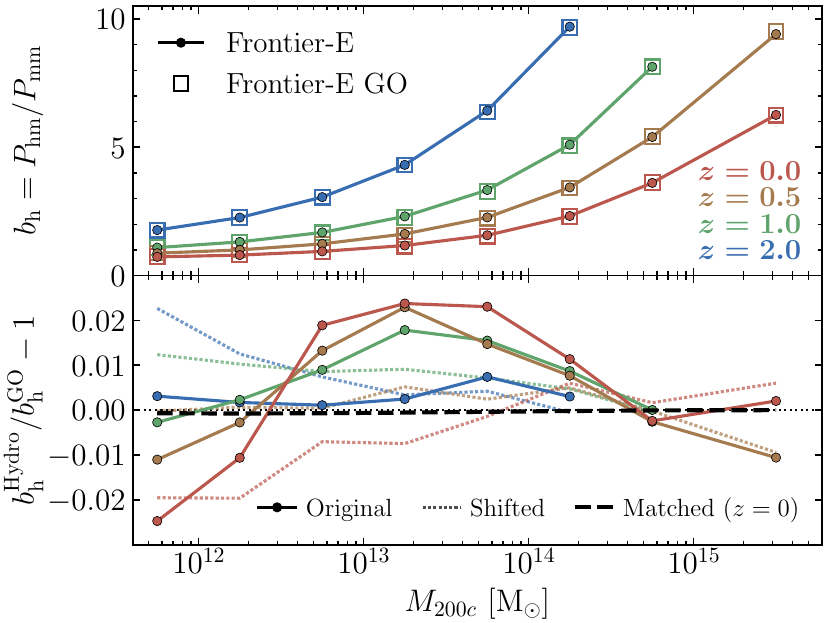}
    \caption{Halo bias as a function of $M_{200c}$ in the hydrodynamic and gravity-only (GO) \FRONTIERE\ simulations at \mbox{$z=0$, $0.5$, $1$, and $2$}, as indicated by color. The upper panel shows the large-scale bias, $b_h=P_{hm}/P_{mm}$, for the hydrodynamic (filled circles) and gravity-only (open squares) simulations, while the lower panel gives the fractional hydrodynamic response relative to gravity-only. Dotted curves trace the response after shifting the GO bias relation in mass according to Figure~\ref{fig:massratio}. The black dashed line compares bijectively matched halos at $z=0$, binned by their hydrodynamic masses. Mass remapping reduces the bias response over much of the mass range, but not uniformly. The vanishing response for matched halos indicates that the bias differences arise primarily from mass-based sample selection rather than changes in the clustering of corresponding halos.}
    \label{fig:halobias}
\end{figure}

Beyond their impact on halo abundance, baryon-induced mass shifts can also influence the large-scale bias of mass-selected samples. Figure~\ref{fig:halobias} shows the halo bias as a function of $M_{200c}$ from $z=2$ to $z=0$. We measure the bias as the ratio of the halo--matter cross-power spectrum to the matter auto-power spectrum, $b_h=P_{hm}/P_{mm}$, where $P_{mm}\equiv P_m$. We average this ratio over $0.008\leq k\leq0.04\,h\,{\rm Mpc}^{-1}$, the same large-scale range used for the relative bias measurements in \Cref{fig:power}. Halos are divided into $0.5$ dex mass bins using the $M_{200c}$ measured for each simulation, except for the highest bin, which spans $10^{15}$--$10^{16}\,M_\odot$.

As expected, the bias increases strongly with halo mass and redshift, reflecting the greater sensitivity of rare density peaks to large-scale overdensities \citep[e.g.,][]{mowhite1996}. Although the two measurements remain closely aligned in absolute amplitude, their ratio reveals a mass-dependent baryonic response of a few percent at low redshift. The effect transitions from suppression at low masses to enhancement at intermediate masses before diminishing toward cluster scales. The fractional bias response decreases in amplitude toward higher redshift and is reduced to the sub-percent level by $z=2$.

The measured bias differences may arise from shifts in sample selection, rather than changes in the large-scale clustering of corresponding objects. To assess the role of mass selection, we shift the mass coordinates of the gravity-only bias relation using the same median mass correction as for the HMF and interpolate the resulting relation back onto the original bin centers (dotted curves in Figure~\ref{fig:halobias}). This correction reduces the bias response over much of the mass range, but does not uniformly improve the agreement, particularly toward lower masses at $z=0$. Similar statistical mass-remapping approaches have been shown to account for much of the baryonic modification to halo clustering in other hydrodynamic simulations \citep{castro2021,beltzmohrmann2021}.

As a stronger control, at $z=0$ we restrict both simulations to the same bijectively matched halo pairs and construct the mass bins using the hydrodynamic $M_{200c}$ of each pair. We then measure the halo bias independently in the two simulations for these objects (labeled ``Matched'' in Figure~\ref{fig:halobias}). The resulting bias response remains close to zero across the mass range shown, indicating little detectable change in the large-scale clustering of corresponding halos. The fiducial bias differences therefore arise predominantly from baryonic shifts in halo mass and the resulting changes in sample selection, albeit not fully captured by a simple median mass correction.

To complete our analysis of halo statistics and structure, we examine how baryonic processes modify the matter distribution within halos, beyond the enclosed-mass shifts discussed above. 
We characterize these changes through the concentration--mass (CM) relation, using the Navarro--Frenk--White (NFW) profile to define halo concentration \citep{NFW1997}.
Although baryonic physics can produce departures from this profile, particularly in halo interiors \citep{duffy2010,rasia2013,schaller2015}, an effective NFW concentration remains a useful diagnostic of the resulting structural changes.

For each halo, we measure the concentration, $c_{200c}\equiv R_{200c}/r_s$, where $r_s$ is the NFW scale radius, by fitting the spherically averaged differential total-mass profile following \citet{child2018},
\begin{equation}
\frac{{\rm d}M}{{\rm d}r} =
\frac{M_{200c}}{A(c_{200c})R_{200c}}
\frac{r/R_{200c}}{\left(c_{200c}^{-1}+r/R_{200c}\right)^2},
\end{equation}
where $A(c)\equiv \ln(1+c)-c/(1+c)$. The profile is measured in 50 logarithmically spaced spherical shells. The $M_{200c}$ and $R_{200c}$ values are held fixed, leaving the concentration as the only free parameter. The fit is weighted by the Poisson uncertainty in each radial shell and includes only shells within $R_{200c}$ whose outer radius encloses at least 100 particles. Concentration fits are performed only for halos containing at least 500 particles. We include all halos satisfying these profile-fitting requirements and do not apply a dynamical relaxation cut. A more detailed analysis of halo profiles and concentrations in the \CRKHACC simulations is presented in Hicks et al. (2026, in preparation).

\begin{figure}[t]
    \centering
    \includegraphics[width=\linewidth]{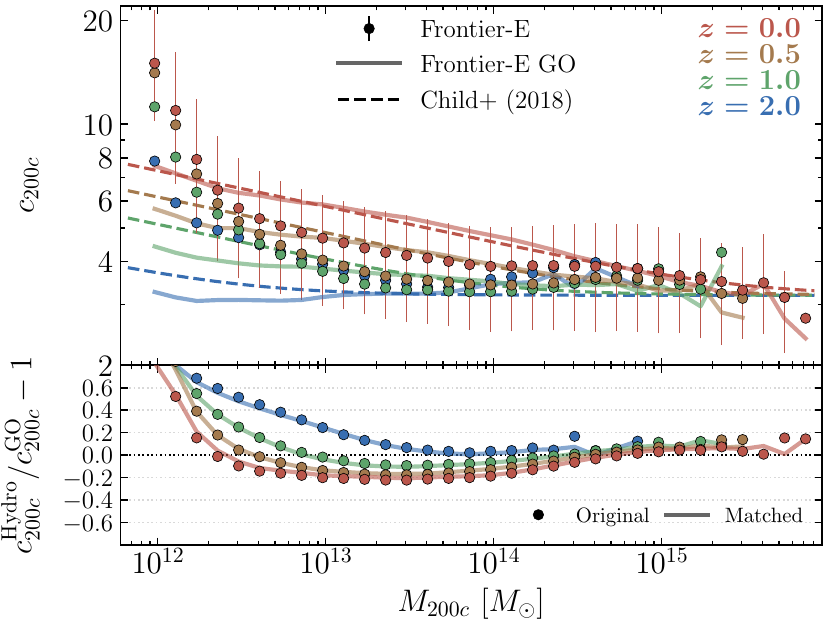}
    \caption{Concentration--mass relation for halos in the hydrodynamic (filled circles) and gravity-only (solid curves) \FRONTIERE\ simulations at $z=0$, $0.5$, $1$, and $2$, as indicated by color. The upper panel shows the median $c_{200c}$ as a function of $M_{200c}$, using the halo mass measured in each simulation, with the all-halo fitting function of \citet{child2018} included for comparison (dashed curves). Error bars on the $z=0$ points indicate the 16th--84th percentile range of halo concentrations in each mass bin. At $z=0$, concentrations are enhanced at low and high masses, with an intervening suppression at group scales that disappears by $z=2$. The lower panel compares the fractional hydrodynamic response of the overall halo populations (circles) with the nearly overlapping median response of bijectively matched halos binned by their gravity-only mass (semi-transparent lines).  The close agreement between the two indicates that the population-level concentration differences are driven primarily by structural changes in corresponding halos, rather than by selection effects induced by baryonic shifts in halo mass.}
    \label{fig:cmr}
\end{figure}

Figure~\ref{fig:cmr} shows the resulting CM relations for both simulations. The gravity-only concentrations broadly follow the fitting function of \citet{child2018}, with some variation expected from differences in the adopted cosmologies. The effect of baryonic physics is strongly mass dependent. At $z=0$, concentrations are enhanced near $M_{200c}\sim10^{12}\;\mass$, suppressed by up to approximately 20\% over $M_{200c}\sim10^{13}-10^{14}\;\mass$, and recover to a few percent above the gravity-only result at cluster scales. The suppression weakens toward higher redshift and disappears by $z=2$. The lower panel compares the fractional concentration response of the overall halo populations with that measured for bijectively matched halo pairs. The two agree closely, indicating that shifts of halos between mass bins contribute little to the population-level CM differences.

\begin{figure*}[htp]
    \centering
    \includegraphics[width=0.95\textwidth]{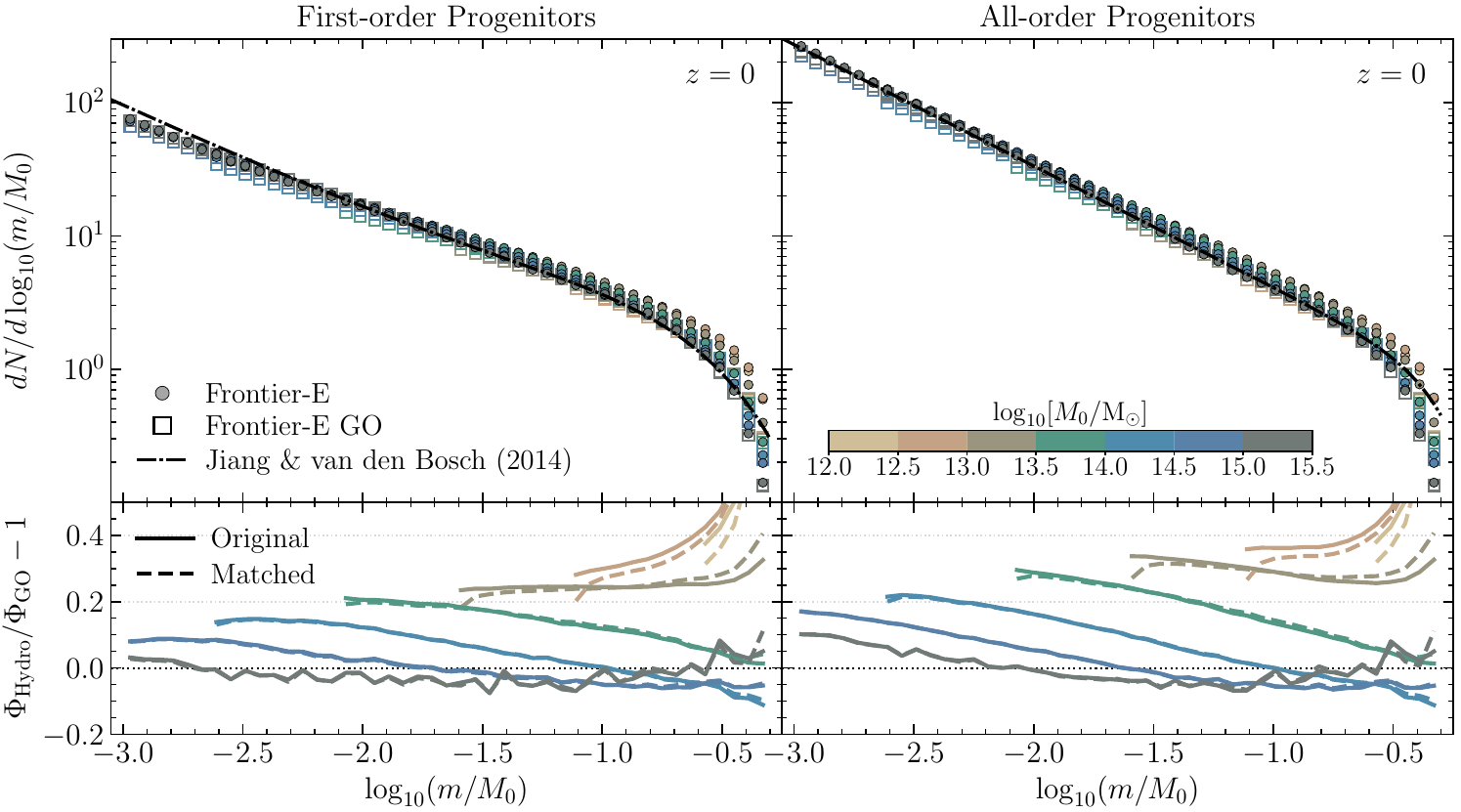}
    \caption{Infall halo mass functions for first-order (left) and all-order (right) progenitors of $z=0$ host halos. We evaluate $\Phi\equiv dN/d\log_{10}(m/M_0)$ in seven 0.5 dex bins of final host mass spanning $10^{12}$--$10^{15.5}\,M_\odot$, as indicated by color, where $m$ is the progenitor $M_{200c}$ at infall, $M_0$ is the $M_{200c}$ of the final host, and $N$ is the mean progenitor count per host. In the upper panels, open squares and filled circles denote measurements from the gravity-only and hydrodynamic \FRONTIERE\ simulations, respectively, while black dash-dotted curves represent the fitting function of \citet{jiang2014}. The lower panels show the fractional hydrodynamic response, $\Phi_{\rm Hydro}/\Phi_{\rm GO}-1$. Solid curves use the host mass measured independently in each simulation, while the nearly overlapping dashed curves assign hydrodynamic hosts to the $M_0$ bin of their matched gravity-only counterparts. The baryonic response is qualitatively consistent with the characteristic absolute-mass dependence seen for matched halos (Figure~\ref{fig:massratio}), and its persistence after matched-host rebinning indicates that this imprint extends to halo assembly histories rather than arising primarily from changes in final-host mass selection.}
    \label{fig:infall_hmf}
\end{figure*}

At fixed halo mass, concentrations generally decrease with increasing redshift in both simulations. In the \citet{child2018} model, much of the redshift dependence of the gravity-only relation can be absorbed by scaling halo mass by the nonlinear mass, $M_{\rm nl}(z)$. In the hydrodynamic simulation, substantial concentration enhancements persist near $10^{12}\;\mass$ across the redshift range shown, although they extend to progressively higher halo masses at earlier epochs. This behavior reflects the additional influence of baryonic physics on the evolution of halo structure.

The mass dependence of these structural changes is consistent with the competition between cooling and feedback seen in the matched halo mass shifts. Near the Milky Way mass scale, cooling and condensation increase the central matter density, while at group scales stellar and AGN feedback can redistribute material toward larger radii and lower the effective concentration. The effect becomes small toward the most massive clusters, whose deeper gravitational potentials are less sensitive to this redistribution; the slight increase in concentration parallels the mass enhancements in Figure~\ref{fig:massratio}. Similar trends have been found in previous hydrodynamic simulations, although their amplitude depends on the adopted feedback model and on how concentration is measured \citep{duffy2010,rasia2013,cui2016,peirani2017,anbajagane2022,shao2023,sorini2025,gebhardt2026}.

To summarize, the differences in the HMF and bias largely arise from baryonic shifts in halo mass and the resulting changes in mass-based selection. The concentration response, by contrast, primarily reflects modifications to the internal structure of corresponding halos. This distinction has implications for incorporating baryonic physics into gravity-only predictions. Relatively simple halo-mass corrections can account for much of the baryonic effect on mass-selected statistics, an important consideration for galaxy-assignment prescriptions such as halo occupation distribution (HOD) models \citep{beltzmohrmann2020}. Predictions that depend on the internal density profiles of halos, such as small-scale gravitational lensing, require more comprehensive modeling of baryonic matter redistribution, as in baryonification schemes \citep[e.g.,][]{schneider2015,arico2020}.

\subsection{Hierarchical Assembly}\label{subsec:trees}

We next examine how baryonic physics affects the hierarchical assembly of halos using the \FRONTIERE\ merger trees described in Appendix~\ref{app:trees}. The infall halo mass function, $\Phi=dN/d\log_{10}(m/M_{0})$, quantifies this assembly by counting accreted progenitors according to their infall mass, $m$, relative to the mass of the final $z=0$ host halo, $M_{0}$, with $N$ denoting the mean progenitor count per host. Although the trees are constructed using FOF halos, we evaluate the infall mass functions using the associated spherical overdensity masses, $M_{200c}$. The main branch (or ``trunk'') of a tree follows the most massive progenitor backward in time. Following the terminology of \citet{jiang2014}, first-order progenitors are halos accreted directly onto the main branch, while the all-order population includes halos accreted anywhere within the tree. Halos on the main branch itself (zeroth-order progenitors) are excluded from both measurements. We restrict the analysis to resolved progenitors with $m>2.36\times10^{11}\,\mass$ and $m/M_0\leq0.5$.

Figure~\ref{fig:infall_hmf} shows the first-order and all-order infall halo mass functions for the gravity-only and hydrodynamic simulations across seven 0.5 dex bins in final host mass spanning $10^{12}$--$10^{15.5}\,M_\odot$. The gravity-only first-order mass functions depend only weakly on $M_0$ over the resolved range, consistent with previous studies \citep[e.g.,][]{giocoli2008,li2009,jiang2014}. The fitting function of \citet{jiang2014} is included for comparison. Toward smaller $m/M_0$, the all-order mass function increasingly exceeds the first-order result, reflecting the greater contribution of halos accreted through secondary branches of the merger tree. These gravity-only relations provide a baseline for assessing how baryonic physics modifies the distribution of accreted progenitors.

The hydrodynamic infall halo mass functions broadly retain the shape and progenitor-order dependence of the gravity-only results, but exhibit systematic differences. The lower panels of Figure~\ref{fig:infall_hmf} show fractional deviations reaching tens of percent for $M_0\geq10^{13}\,\mass$ and larger enhancements at lower host masses. For hosts with $M_0\geq10^{14}\,\mass$, the transition from enhancement to suppression shifts toward smaller $m/M_0$ with increasing host mass, qualitatively consistent with the matched $M_{200c}$ response in Figure~\ref{fig:massratio}, which changes sign over a characteristic range of absolute halo mass and weakens toward the highest masses. Since the infall statistic is expressed relative to $M_0$, a given absolute progenitor mass corresponds to progressively smaller $m/M_0$ in more massive hosts. Consequently, the highest-$M_0$ bins predominantly sample massive progenitors over the range shown, where baryonic mass shifts are comparatively weak, while more strongly affected lower-mass progenitors lie at smaller $m/M_0$. This interpretation remains approximate because the progenitors span a range of infall redshifts and the matched mass response evolves with redshift.

To isolate the effect of final-host mass selection, we repeat the comparison by assigning each hydrodynamic host to the $M_0$ bin of its matched gravity-only counterpart. This ensures that the two simulations contribute merger trees rooted in the same $z=0$ halo pairs. The resulting ratios change only slightly, indicating that host-mass binning contributes little to the measured baryonic response. The remaining differences therefore reflect the progenitor populations of corresponding hosts rather than simply the migration of hosts between mass bins.

\begin{figure}[t]
\centering
\includegraphics[width=\linewidth]{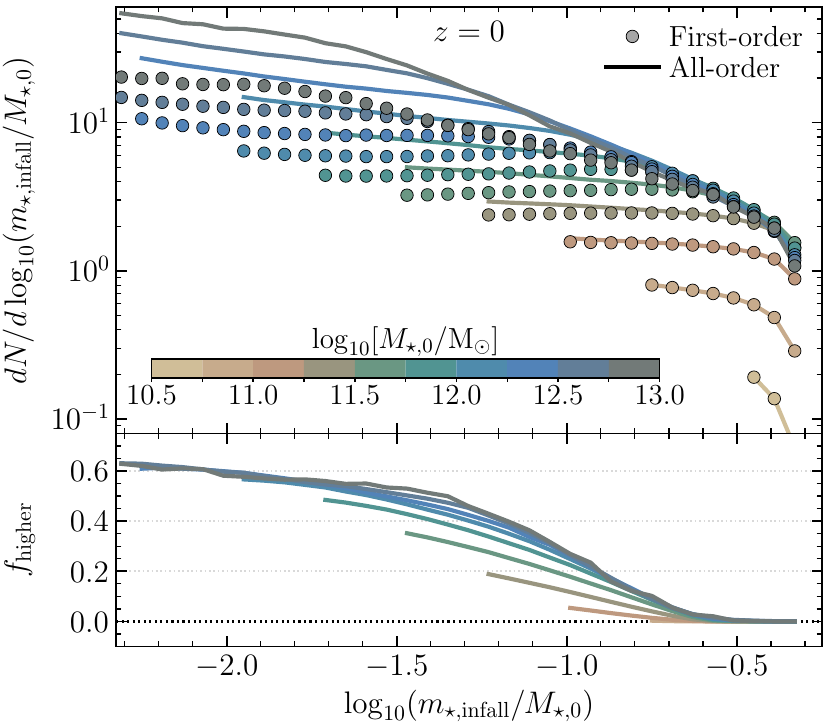}
    \caption{Galaxy infall mass functions for $z=0$ descendant galaxies. Stellar masses are those associated with the DBSCAN objects used to construct the galaxy merger trees. We evaluate $\Phi^\star\equiv dN/d\log_{10}(m_{\star,\mathrm{infall}}/M_{\star,0})$ in ten 0.25 dex bins of final stellar mass spanning $10^{10.5}$--$10^{13}\,M_\odot$, as indicated by color, where $m_{\star,\mathrm{infall}}$ is the stellar mass of a progenitor at infall, $M_{\star,0}$ is the stellar mass of its final $z=0$ descendant, and $N$ is the mean progenitor count per descendant. In the upper panel, filled circles and solid curves denote first-order and all-order progenitors, respectively. The lower panel shows the fraction of the \mbox{all-order} population contributed by higher-order progenitors, $f_{\rm higher}=1-\Phi^\star_{\rm first}/\Phi^\star_{\rm all}$. As $f_{\rm higher}$ is a fractional contribution, its systematic increase with $M_{\star,0}$ shows that the relative importance of nested branches grows toward more massive descendants rather than merely reflecting their larger absolute progenitor counts.}
    \label{fig:infall_gmf}
\end{figure}

We next examine how this hierarchy is reflected in the galaxy population using the \FRONTIERE\ galaxy merger trees. These trees are constructed from stellar objects identified with DBSCAN (Appendix~\ref{app:trees}), whose associated stellar masses are used for the infall statistics rather than the fiducial 50 pkpc aperture masses adopted elsewhere in this work. This choice ties the mass directly to the objects tracked by the trees and avoids imposing a fixed physical aperture on progenitors and descendants with widely differing stellar extents. Analogous to the halo statistic, we define the galaxy infall mass function, $\Phi^\star\equiv dN/d\log_{10}(m_{\star,\mathrm{infall}}/M_{\star,0})$, where $m_{\star,\mathrm{infall}}$ is the stellar mass of a progenitor at infall and $M_{\star,0}$ is the stellar mass of its final $z=0$ descendant. We distinguish first-order and all-order progenitors using the hierarchy defined above, restricting the analysis to resolved systems with $m_{\star,\mathrm{infall}}>10^{10}\,M_\odot$. Figure~\ref{fig:infall_gmf} shows these measurements across bins in final stellar mass, together with the fraction of the all-order population arising from higher-order progenitors, $f_{\rm higher}=1-\Phi^\star_{\rm first}/\Phi^\star_{\rm all}$.

At large $m_{\star,\mathrm{infall}}/M_{\star,0}$, the first-order and all-order galaxy infall mass functions are similar, but the contribution from higher-order progenitors grows toward smaller ratios, as quantified by $f_{\rm higher}$. Over the range where the descendant-mass bins overlap, $f_{\rm higher}$ also increases systematically with $M_{\star,0}$. Since this is a fractional contribution rather than an absolute count, the trend indicates that more massive descendants receive a greater proportion of their progenitors through nested branches, not merely more progenitors overall. This dependence on descendant mass is notably stronger than the weak host-mass dependence of the halo infall mass functions. The contrast suggests that the stellar hierarchy is not simply a rescaled version of the halo hierarchy, consistent with stellar mass evolving through both hierarchical accretion and in situ star formation. The large volume of \FRONTIERE\ allows this behavior to be traced from $M_{\star,0}\sim10^{10.5}\,M_\odot$ to rare systems approaching $10^{13}\,M_\odot$. We emphasize that $f_{\rm higher}$ characterizes the number and hierarchy of accreted progenitors and should not be interpreted as an ex situ stellar mass fraction or an instantaneous galaxy merger rate.

Overall, the linked halo and galaxy merger trees of \FRONTIERE\ allow us to trace the buildup of both populations over cosmic time and assess the impact of baryonic processes. While the hydrodynamic and gravity-only halo infall mass functions have similar forms, the galaxy infall mass functions exhibit a considerably stronger dependence on descendant mass, particularly in the relative contribution of higher-order progenitors. These measurements probe aspects of hierarchical assembly that are not captured by population statistics at individual epochs and can serve as additional constraints on models that assign galaxies and other baryonic properties to gravity-only merger trees \citep[e.g.,][]{moster2018,chuang2024,chittenden2025}. The extensive sampling across halo and galaxy masses afforded by the large simulation volume makes \FRONTIERE\ particularly well suited for calibrating and testing such models.

\section{Lightcone Observables}\label{sec:lightcone}

\begin{figure}[t]
\centering
\includegraphics[width=\linewidth]{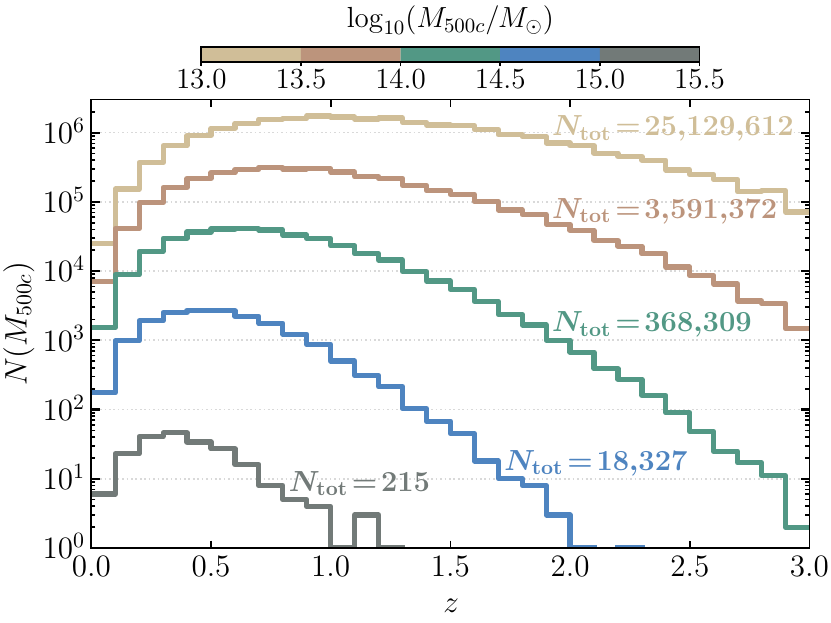}
    \caption{Redshift distribution of groups and clusters identified directly from the \FRONTIERE\ particle lightcone. Colored histograms show the number of halos per redshift bin for five 0.5 dex intervals in $M_{500c}$ spanning $10^{13}$--$10^{15.5}\,M_\odot$. The total number of halos (including periodic images) in each mass interval, integrated over $0<z<3$, is annotated alongside the corresponding histogram. The distributions peak at progressively lower redshifts with increasing halo mass, reflecting the more rapid decline in the abundance of massive systems toward earlier epochs. The large sample enables statistical studies of cluster observables and projection effects across redshift, directly connecting individual halos to their multi-wavelength signatures on the simulated sky.}
    \label{fig:LC_cluster_counts}
\end{figure}

Thus far, we have examined the properties, distribution, and assembly of cosmic structure in \FRONTIERE\ using the simulation snapshots and their associated analysis products. We now turn to the simulated past lightcone, which provides a continuous view of the evolving universe from the perspective of an observer. Rather than interpolating between snapshot catalogs, we identify halos and galaxies directly from the particle distribution visualized in \Cref{fig:sim}, ensuring consistency with the synthetic sky maps constructed from these same particles (see Appendix~\ref{app:analysis}). As in astronomical observations, each lightcone entry captures a system at a particular stage of its evolution, although periodic replication can result in multiple appearances of the same structure at different epochs. The association with the snapshot merger trees (Section~\ref{sec:analysis_framework}) allows us to go beyond this representation and investigate the connection between observable properties and formation histories.

Figure~\ref{fig:LC_cluster_counts} illustrates the mass and redshift coverage of halos with $M_{500c}>10^{13}\,M_\odot$ on the lightcone. Over the catalog redshift range $0<z<3$, the histograms include systems ranging from galaxy groups to rare massive clusters, with nearly 400,000 halos having $M_{500c}>10^{14}\,M_\odot$. The full-sky catalog encompasses roughly $1160\,{\rm Gpc}^3$ in comoving volume, yet this corresponds to only $\sim11.5$ times the simulation volume (see Appendix~\ref{app:particle_lightcone}). The peaks in the redshift distributions reflect the competition between the increasing comoving volume element and the declining halo abundance toward earlier epochs. This decline is more rapid for higher-mass halos, shifting the peaks to progressively lower redshifts. The integrated counts for each mass bin provide a lightcone counterpart to the fixed-redshift cluster census in Table~\ref{tab:cluster_counts} and establish the sample available for the map-based analyses that follow.

The combination of halo and galaxy catalogs with synthetic sky maps enables investigations of cluster selection and survey completeness as a function of halo mass, redshift, and survey depth. The high-redshift reach of the catalogs is particularly relevant for studies of early cluster assembly, from protoclusters identified through Ly$\alpha$-emitting galaxies \citep{lee2024} to massive SZ-selected systems such as the recently discovered SPT-CL J0111.8$-$5637.6 at $z=2.92$ \citep{bleem2026}.

In the remainder of this section, we focus on the projected signals from X-ray emission, the thermal and kinetic Sunyaev--Zel'dovich effects, and gravitational lensing. We first describe the construction of the corresponding sky maps. We then examine their angular auto- and cross-power spectra to investigate how the different observables probe the mass and redshift distributions of the underlying structures (Figure~\ref{fig:angular_spectra}). Finally, we perform aperture measurements centered on individual halos to assess how well the intrinsic halo scaling relations are recovered and how complex line-of-sight configurations affect individual measurements (Figures~\ref{fig:aperture_total}--\ref{fig:outliers}).

\subsection{Multi-Wavelength Sky Maps}\label{subsec:lightcone_maps}

We construct high-resolution, full-sky maps from the \FRONTIERE\ particle lightcone. Unlike the halo and galaxy catalogs, which are restricted to $z<3$ where full particle sampling is maintained, the maps extend to $z=5$. The 50.2 trillion particle records are organized into 524 radial output shells uniformly spaced in scale factor. Retaining this fine radial sampling in the maps allows us to distinguish foreground and background contributions to individual systems and to isolate or mask the signals from selected halo populations.

The lightcone particles are projected onto a HEALPix\footnote{\url{https://healpix.sourceforge.io/}} \citep{gorski2005} grid with $N_{\rm side}=16384$, corresponding to approximately 3.2 billion pixels across the full sky and an angular pixel scale of $13''$. Within each radial shell, particle contributions are distributed among four neighboring pixels using bilinear interpolation weights. The resulting shell-resolved maps of projected matter and gas properties provide the basis for the calculations described below. Further details of the particle assignment and map construction are given in Appendix~\ref{app:sky_map_construction}.

The tSZ and kSZ signals \citep{sunyaev1972,sunyaev1980} are computed directly from the thermodynamic and kinematic properties of the simulated gas (see \citealt{mroczkowski2019} for a review). The corresponding Compton-$y$ and Doppler-$b$ parameters are given by
\begin{align}
y(\hat{\boldsymbol{n}}) &= \frac{\sigma_T}{m_ec^2}\int P_e\,dl,\\
b(\hat{\boldsymbol{n}}) &= -\frac{\sigma_T}{c}\int n_e v_{\parallel}\,dl,
\end{align}
where $P_e$ is the electron pressure, $n_e$ is the free-electron number density, $v_\parallel$ is the peculiar velocity of the gas along the line of sight $\hat{\boldsymbol{n}}$, and $dl$ is the proper distance element. The discretized forms of these integrals are used to construct the individual radial-shell maps (see \cref{eq:lc_tsz,eq:lc_ksz}). These fields trace the line-of-sight integrals of electron pressure and electron momentum density, respectively, including contributions from both collapsed structures and diffuse gas throughout the lightcone.

X-ray maps are constructed from the simulated gas using the same \CLOUDY-based emissivity tables employed for the intrinsic luminosity measurements in Section~\ref{subsec:scaling}. The band-dependent luminosity of each gas particle is converted to observed flux using the luminosity distance, with contributions summed per unit solid angle to obtain the X-ray surface brightness, $S_X(\hat{\boldsymbol{n}})$, in units of ${\rm erg\,s^{-1}\,cm^{-2}\,sr^{-1}}$ (\cref{eq:lc_xray_luminosity,eq:lc_xray_brightness}). We generate maps in several energy bands, with the observer-frame $0.5$--$2.0\,{\rm keV}$ soft band used for the analyses presented here. Because X-ray emissivity scales approximately with the square of gas density at fixed temperature and composition, these maps preferentially highlight the dense, hot gas associated with groups and clusters.

Gravitational lensing arises from the deflection of light by intervening matter and therefore probes the total matter distribution, including both dark matter and baryons. To construct the lensing maps, we combine the finely sampled density maps into 54 radial shells of approximately $100\,h^{-1}{\rm Mpc}$ in comoving thickness, which serve as gravitational lens planes. We employ multiple-plane ray tracing following \citet{hilbert2009}, propagating rays through successive planes while accounting for cumulative deflections and lens--lens coupling. The resulting maps describe the isotropic focusing (convergence, $\kappa$), shear, and rotation of lensed images at selected source redshifts. Details of the numerical implementation are provided in Appendix~\ref{app:multi_plane_ray_tracing}.

The ray-tracing calculation also provides the deflected angular positions used to construct gravitationally lensed tSZ, kSZ, and X-ray maps. By interpolating the ray directions to the original lightcone shells, we retain the finer radial sampling of these observables. We store both the lensed and unlensed maps. Numerical tests of the ray-tracing accuracy, together with an examination of the baryonic response of the convergence power spectrum, are presented in Appendix~\ref{app:lensing_validation}.

Figure~\ref{fig:combined_maps} presents the map-based counterpart to the particle lightcone slice shown in Figure~\ref{fig:sim}, comparing the full extent to $z=5$ with an enlarged view of the nearby volume at $z\leq0.25$. Both panels are centered on the observer, with comoving distance increasing radially outward, and the four sectors display the kSZ, tSZ, X-ray, and matter density distributions. The enlarged view resolves the filamentary cosmic web and individual collapsed structures, while the full lightcone illustrates how the distribution and relative prominence of these signals change across cosmic time. The five consecutive shells shown in the kSZ inset highlight the fine radial sampling that allows contributions from narrow redshift intervals to be examined separately.

\begin{figure*}
    \makebox[\textwidth][c]{%
    \includegraphics[width=1.0\textwidth]{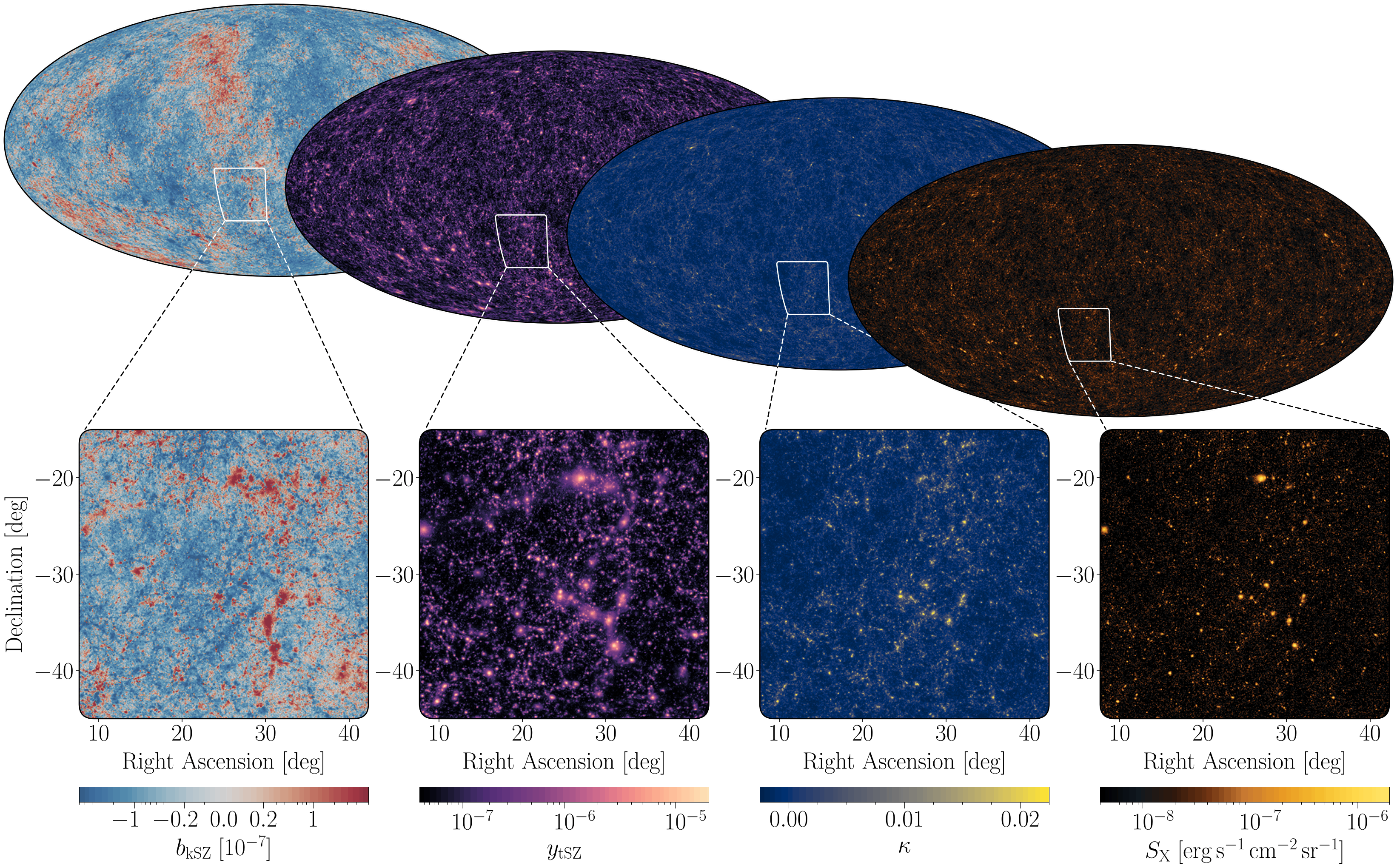}}
    \caption{Full-sky multi-wavelength maps of the nearby \FRONTIERE\ lightcone ($N_{\rm side}=16384$). The overlapping Mollweide projections show, from left to right, the kSZ Doppler-$b$ parameter, the tSZ Compton-$y$ parameter, the gravitational lensing convergence $\kappa$, and the X-ray surface brightness $S_X$ in the observer-frame $0.5$--$2.0\,{\rm keV}$ band. The gas signals are integrated over $0<z<0.25$, while the convergence map corresponds to a source redshift of $z_s=0.25$. Below each projection, a high-resolution cutout shows a Cartesian projection of the same angular region outlined in white, with right ascension and declination indicated on the axes. The cutouts reveal the distinct spatial distributions of the observables. The kSZ signal exhibits positive and negative fluctuations associated with line-of-sight gas motions, while lensing traces extended matter structures. The tSZ signal is more concentrated around groups and clusters, with X-ray emission preferentially highlighting their densest regions.}
    \label{fig:big_maps}
\end{figure*}

Figure~\ref{fig:big_maps} presents full-sky Mollweide projections of the kSZ, tSZ, and X-ray signals integrated over the radial shells spanning $0<z<0.25$ (the redshift range of the upper panel in Figure~\ref{fig:combined_maps}), together with the gravitational lensing convergence for a source redshift of $z_s=0.25$. The kSZ signal exhibits both positive and negative fluctuations associated with line-of-sight gas motions, while the convergence traces the extended, interconnected distribution of matter. In contrast, the tSZ signal is more concentrated around groups and clusters containing hot gas, with the X-ray emission preferentially highlighting their densest regions. The high-resolution cutouts shown below the projections illustrate the spatial correspondence between the four signals as well as their distinct morphologies. These multi-wavelength observables provide the basis for the angular statistics and projected cluster measurements examined in the following subsections.

\begin{figure}
    \includegraphics[width=\linewidth]{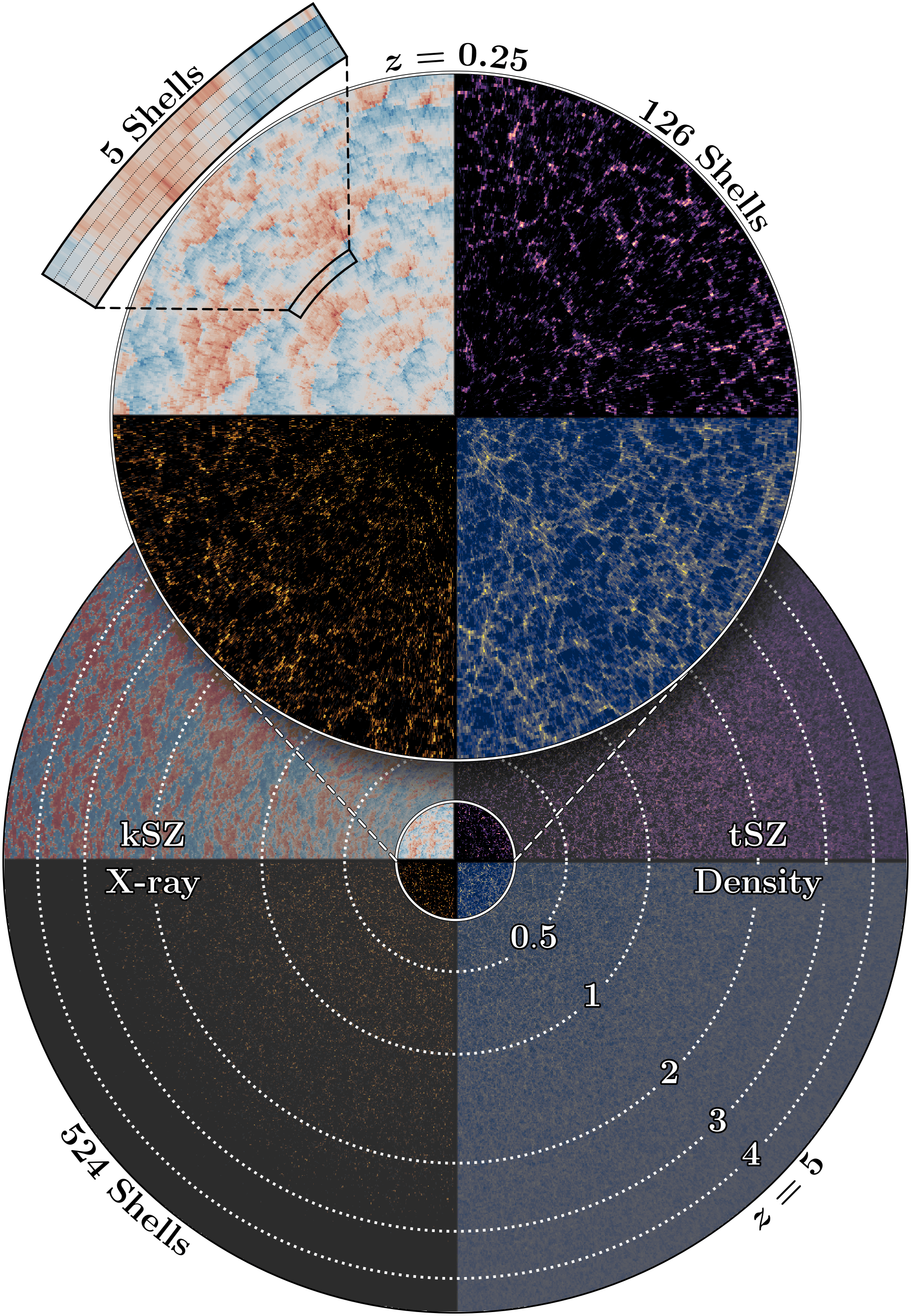}
    \caption{Observer-centered radial visualization of the HEALPix maps constructed from the \FRONTIERE\ particle lightcone, sampled along a $20\,{\rm Mpc}$-thick comoving slice. The upper panel shows the nearby volume at $z\leq0.25$, while the lower panel extends to $z=5$. The maps ($N_{\rm side}=16384$) span 524 radial shells uniformly spaced in scale factor, including 126 within $z\leq0.25$. The magnified inset shows five consecutive shells in the kSZ sector, with boundaries marked by dotted lines. The four sectors display the kSZ Doppler-$b$ parameter (upper left), tSZ Compton-$y$ parameter (upper right), X-ray surface brightness $S_X$ in the observer-frame $0.5$--$2.0\,{\rm keV}$ band (lower left), and matter density (lower right).  Concentric white dotted circles in the lower panel mark selected redshifts, with comoving distance increasing radially outward. A subtle tint beyond $z=0.25$ distinguishes the enlarged volume from the remainder of the lightcone. The high angular resolution and fine radial sampling of these maps enable detailed characterization of individual cosmic structures and their projected observables.}
    \label{fig:combined_maps}
\end{figure}

\subsection{Angular Power Spectra}\label{subsec:angular_spectra}

\begin{figure*}
    \centering
    \includegraphics[width=0.85\textwidth]{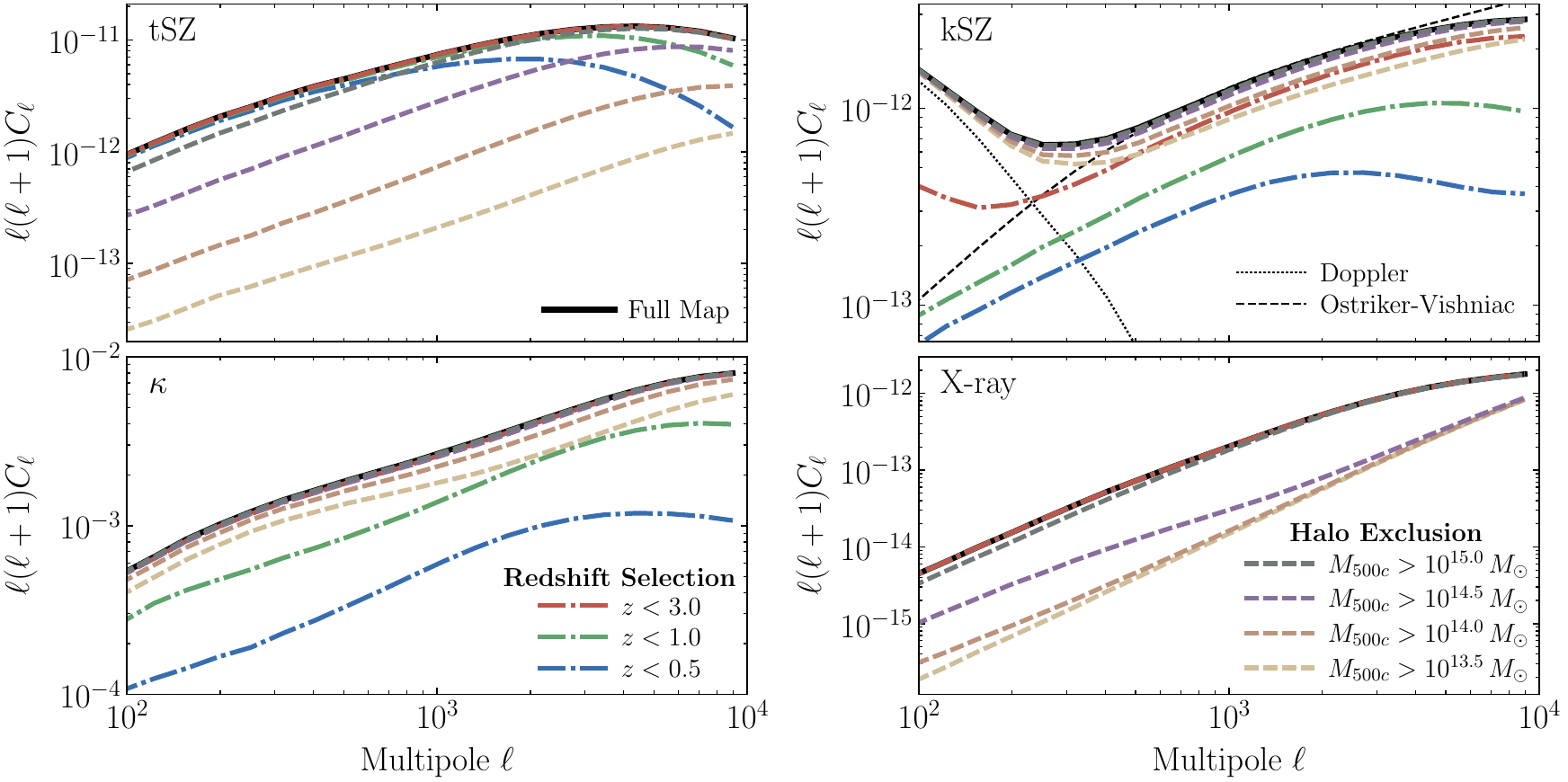}\\[0.3em]
    {\small\textbf{(a) Angular auto-power spectra}}\\[1.0em]
    \includegraphics[width=0.85\textwidth]{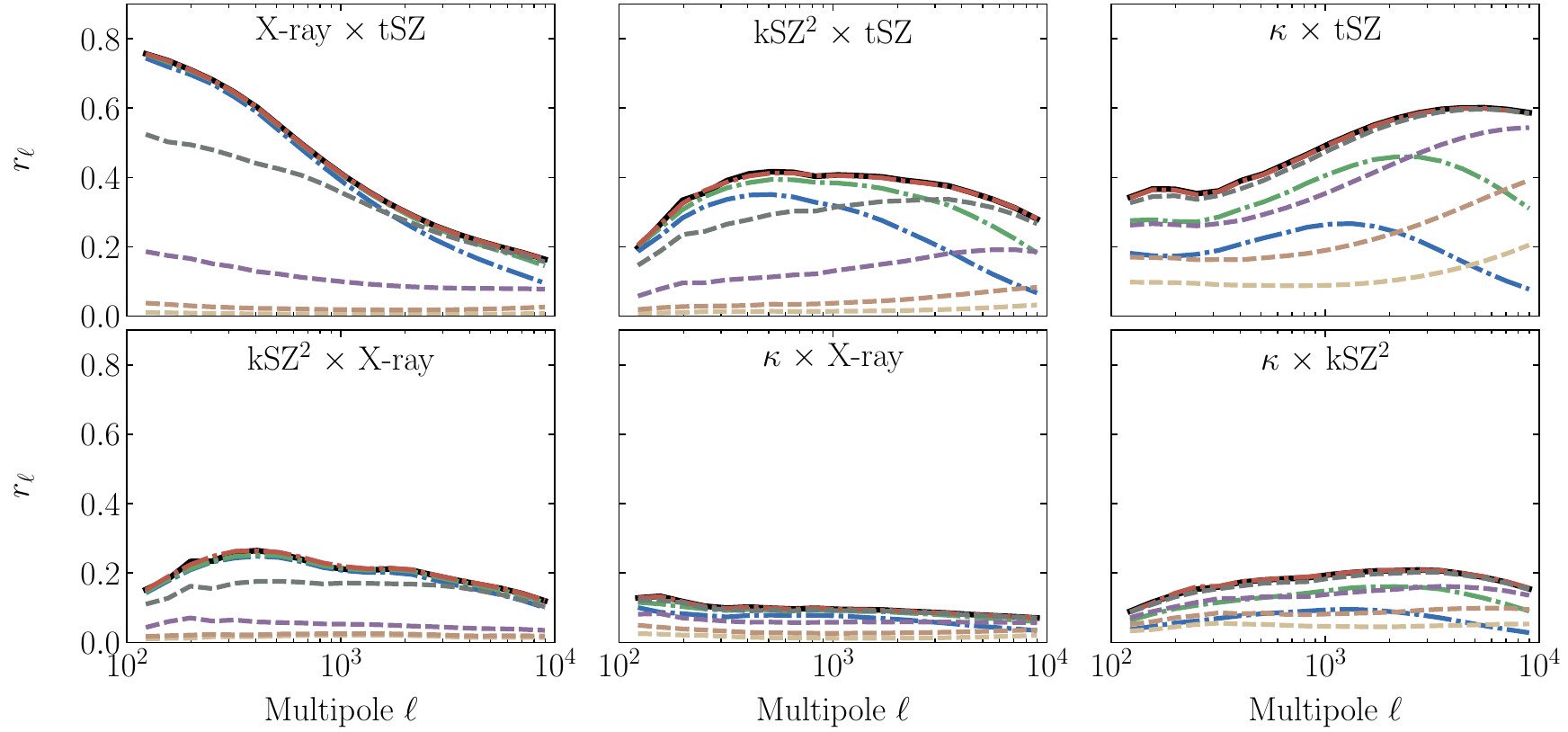}\\[0.3em]
    {\small\textbf{(b) Normalized angular cross-power spectra}}
    \\[0.5em]
    \caption{Angular auto- and cross-power spectra of the multi-wavelength maps constructed from the \FRONTIERE\ lightcone. (a) Auto-power spectra of the tSZ Compton-$y$ parameter, kSZ Doppler-$b$ parameter, gravitational lensing convergence $\kappa$, and soft-band X-ray surface brightness $S_X$, shown as $\ell(\ell+1)C_\ell$. (b) Normalized cross-power spectra, $r_\ell$, for the six observable pairs, with the squared Doppler-$b$ field, $b^2$, used for measurements involving the kSZ signal. In both sets of panels, the solid black curves correspond to the unrestricted maps spanning $0<z<5$. The colored curves show measurements obtained by limiting the integration depth to $z=0.5$, $1$, and $3$, or by excluding regions surrounding halos above mass thresholds of $M_{500c}/M_\odot=10^{13.5}$, $10^{14}$, $10^{14.5}$, and $10^{15}$. All convergence measurements adopt a fixed source redshift of $z_s=5$. Halo exclusion is applied within a projected radius of $2R_{500c}$ to all radial shells intersecting a line-of-sight extent of $\pm 2R_{500c}$ about each selected halo, prior to lensing remapping and integration along the line of sight. The dotted and dashed black curves in the kSZ panel show predictions for the linear Doppler and nonlinear Ostriker--Vishniac contributions, respectively, integrated over the full lightcone. All cross-power spectra are normalized using the unrestricted auto-power spectra of the respective fields, such that $r_\ell$ reduces to the conventional cross-correlation coefficient for the black curves. The measurements are averaged within logarithmically spaced multipole bins with weights of $2\ell+1$. The contrasting responses to these selections highlight the different redshift ranges and halo populations that must be captured to model the auto- and cross-power spectra, illustrating the value of both the extended redshift coverage and the statistical sampling of rare massive halos afforded by \FRONTIERE.}
    \label{fig:angular_spectra}
\end{figure*}

As with the three-dimensional power spectra examined in Section~\ref{subsec:matter_stats}, the angular auto- and cross-power spectra of the full-sky maps encode information about the distribution of matter and the thermodynamic and kinematic properties of cosmic gas. Joint measurements of these observables offer a means of constraining the effects of baryonic physics on large-scale structure \citep[e.g.,][]{mccarthy2023,ferreira2024,laposta2025}. Interpretation of the angular statistics requires understanding which structures contribute to the signals, as the sensitivity of each probe to halo mass and redshift varies with angular scale \citep[e.g.,][]{roncarelli2007,battaglia2012,mccarthy2014}. The fine radial sampling of the \FRONTIERE\ maps, together with the associated lightcone halo catalogs, allows us to investigate these dependencies directly by restricting the redshift range of the projections and selectively excluding regions surrounding groups and clusters.

For the observables considered here, we compute the angular power spectrum between two projected fields $f$ and $g$ as
\begin{equation}
    C_\ell^{fg} = \frac{1}{2\ell+1}\sum_{m=-\ell}^{\ell}a_{\ell m}^{f}a_{\ell m}^{g*},
\end{equation}
where $a_{\ell m}^{f}=\int d\Omega\,f(\hat{\boldsymbol{n}})Y_{\ell m}^*(\hat{\boldsymbol{n}})$ are the spherical harmonic coefficients of $f$, with the auto-power spectrum corresponding to $f=g$. We obtain these coefficients using the \texttt{pseudo\_analysis} routine of the DUCC library \citep{reinecke_ducc0}, which enables spherical harmonic transforms at the native map resolution of $N_{\rm side}=16384$. For cross-power measurements involving the kSZ signal, we use the squared Doppler-$b$ field, $b^2$, to avoid the leading-order cancellation arising from the symmetry of the line-of-sight velocity distribution, as motivated by the projected-field kSZ approach \citep{cooray2001,dore2004,hill2016}. For gravitational lensing, we adopt a fixed source redshift of $z_s=5$, corresponding to the full extent of the lightcone.

To facilitate comparisons among observable pairs, we normalize all cross-power spectra using the auto-power spectra of the unrestricted maps spanning the full lightcone ($0<z<5$),
\begin{equation}
    r_\ell^{fg} = \frac{C_\ell^{fg}}{\sqrt{C_{\ell,\rm full}^{ff}C_{\ell,\rm full}^{gg}}}.
\end{equation}
This definition reduces to the conventional correlation coefficient when no selections are applied. Retaining the same normalization allows us to quantify the changes in cross-power induced by different redshift and halo mass selections, rather than the degree of correlation between the remaining signals.

Figure~\ref{fig:angular_spectra} shows the angular auto-power spectra of the four observables (a) and the normalized cross-power spectra for all six pairs (b). In addition to the unrestricted measurements, we consider maps constructed by limiting the line-of-sight integration to $z=0.5$, $1$, and $3$. To examine the sensitivity of the spectra to groups and clusters, we separately construct maps spanning the full lightcone but excluding regions surrounding halos above mass thresholds of $10^{13.5}$, $10^{14}$, $10^{14.5}$, and $10^{15}\,M_\odot$. For each halo, we mask a circular region of projected radius $2R_{500c}$ in all radial shells intersecting a line-of-sight extent of $\pm 2R_{500c}$ about the halo center. This allows us to remove contributions from the vicinity of these systems while retaining the signal from foreground and background structures along the same lines of sight. Halo exclusion is limited to systems identified in the lightcone halo catalogs, which extend to $z=3$. As very few halos with $M_{500c}>10^{14}\,M_\odot$ are present near this redshift (Figure~\ref{fig:LC_cluster_counts}), the catalog coverage is nearly complete for the mass thresholds considered, with only a small fraction of halos expected to remain unmasked at $z>3$ for the lowest group-scale threshold.

To measure contributions to the convergence field at $z_s=5$, we integrate the matter overdensity weighted by the lensing kernel along the deflected ray trajectories described in Section~\ref{subsec:lightcone_maps}. This allows us to apply the same shell-level halo exclusion procedure to all four observables without recomputing the lensing Jacobian for each mass selection, while retaining a common deflection field across observables. Although this approach accounts for lensing as it applies to additive scalar observables, it neglects lens--lens coupling terms in the convergence field arising from products of the distortion matrices of successive lens planes. In practice, such beyond-Born terms have been found to have a negligible impact on the convergence power spectrum \citep[see, e.g.,][]{ferlito2024}.

The redshift and mass selections reveal the contrasting physical origins of the four auto-power spectra (Figure~\ref{fig:angular_spectra}a). On large angular scales, the tSZ power is dominated by nearby massive clusters, reflecting the strong mass dependence of the volume-integrated electron pressure. Excluding halos with $M_{500c}>10^{15}\,M_\odot$ alone reduces the power by as much as $30\%$, underscoring the importance of the large \FRONTIERE\ volume in sampling the rare high-mass end of the halo population. Contributions from more distant and lower-mass systems become increasingly important toward higher multipoles, in line with the smaller characteristic angular scales of their pressure distributions \citep{battaglia2012,mccarthy2014}. Nevertheless, nearly all of the full-lightcone tSZ power is recovered by integrating to $z=3$ across the multipole range shown.

In contrast, restricting the kSZ projection to $z<3$ recovers less than one-third of the full-lightcone power at the lowest multipoles, highlighting the value of the extended redshift coverage. The kSZ power is also considerably less affected by the exclusion of massive halos; as the signal traces the line-of-sight electron momentum rather than the thermal pressure, it is more sensitive to ionized gas in lower-mass systems and diffuse environments \citep{roncarelli2007,shaw2012}. The upturn toward low multipoles arises primarily from the linear Doppler effect, sourced by the peculiar velocity field weighted by the mean electron density. For reference, we show a prediction for this contribution using the linear matter power spectrum and the redshift-dependent free-electron fraction from \citet{takahashi2021}. We also include an approximate prediction based on a nonlinear extension of the Ostriker--Vishniac effect \citep{ostriker1986,vishniac1987,shaw2012}, incorporating the evolving baryon density power spectrum measured from \FRONTIERE. The two contributions have distinct scale dependences, with the Ostriker--Vishniac term becoming dominant toward higher multipoles.

The soft-band X-ray power exhibits the strongest sensitivity to nearby structures, with nearly all of the signal power recovered by integrating to $z=0.5$. Excluding halos with $M_{500c}>10^{14.5}\,M_\odot$ reduces the power by roughly a factor of two or more across the multipole range shown, with the weakest suppression at the highest multipoles. These trends reflect both the cosmological dimming of X-ray surface brightness, which is absent for SZ-induced distortions of the CMB, and the approximately quadratic density dependence of the emissivity, which preferentially weights the dense gas in collapsed systems \citep{roncarelli2006}. 

For the adopted lensing source plane at $z_s=5$, integrating to $z=1$ recovers roughly half of the full-lightcone convergence power, compared with nearly all by $z=3$. As with the kSZ spectrum, excluding the most massive halos has relatively little effect; this reflects both the sensitivity of convergence to matter fluctuations across a wide range of environments and, given our choice of source plane, the appreciable lensing weight at higher redshifts where massive halos are less abundant. Comparisons of the full multiple-plane convergence power spectra with theoretical predictions based on the evolving matter power spectrum are presented in Appendix~\ref{app:lensing_validation}.

The correlation coefficients of the unrestricted maps (Figure~\ref{fig:angular_spectra}b) vary considerably with angular scale, particularly for the three pairs involving the tSZ signal (upper row). The tSZ--X-ray correlation is strongest at low multipoles, given the common sensitivity of the two observables to the hot gas in groups and clusters. It decreases substantially toward smaller angular scales, plausibly reflecting differences in their redshift and halo mass weightings, as well as the greater spatial concentration of X-ray emissivity relative to electron pressure within halos \citep{cheng2004,roncarelli2007,hurier2014}. The tSZ--convergence correlation follows the opposite trend, becoming the strongest of the six at high multipoles. The growing contribution of lower-mass and more distant systems to the pressure signal may account in part for its closer correspondence with the matter distribution probed by lensing. In comparison, the correlation between the tSZ signal and the squared kSZ field reaches a broad maximum at intermediate multipoles. The remaining pairs not involving the tSZ signal (lower row) are generally less correlated, with X-ray and convergence exhibiting the weakest correlation over most of the multipole range. This can be understood in part from the markedly different redshift and halo mass sensitivities inferred from their respective auto-power spectra.

The redshift and mass selections further distinguish the populations contributing to the cross-power spectra. For the pairs involving the tSZ signal, the sensitivity to massive halos varies considerably with the correlated observable. Excluding halos with $M_{500c}>10^{14.5}\,M_\odot$ markedly reduces both the tSZ--X-ray and $b^2$--tSZ cross-power spectra, as seen for the tSZ auto-power spectrum, whereas most of the tSZ--convergence cross-power is retained. Previous studies have likewise identified appreciable contributions from lower-mass halos and gas at large cluster-centric radii \citep{battaglia2015,hojjati2015}. The redshift selections also reveal distinct weightings among the three pairs: integrating to $z=1$ recovers nearly all of the tSZ--X-ray cross-power, while the other two spectra require greater integration depth, particularly on small angular scales. All three spectra, however, are nearly fully recovered by $z=3$, again consistent with the tSZ auto-power spectrum.

Among the remaining three pairs, the $b^2$--X-ray spectrum exhibits a strong sensitivity to nearby massive halos, consistent with the X-ray auto-power spectrum. Most of the cross-power is recovered by integrating to $z=0.5$, while less than half is retained after excluding halos with $M_{500c}>10^{14.5}\,M_\odot$. In contrast, the two pairs involving convergence are less affected by halo exclusion and require greater integration depth, similar to the trends identified for the tSZ--convergence spectrum.

All six cross-power spectra are nearly fully recovered by integrating to $z=3$, in contrast to the kSZ auto-power spectrum, which remains sensitive to greater integration depth. Conversely, although the kSZ auto-power is relatively insensitive to the exclusion of massive halos, the cross-power of the squared kSZ field with the tSZ and X-ray signals exhibits a much stronger dependence on this population. These results illustrate how combining observables with distinct physical weightings can help distinguish the contributions of different cosmic environments and inform the redshift coverage and halo populations that simulations must capture.

\subsection{Halo Aperture Measurements}\label{subsec:projected_halo_observables}

The scaling relations presented in Section~\ref{subsec:scaling} characterize the gas properties of galaxy groups and clusters within three-dimensional spherical apertures. The interpretation of the analogous observer-frame scaling relations is complicated by contributions from material beyond the halo boundaries, both from the surrounding environment and from unrelated structures along the line of sight. The relative importance of these contributions varies across cosmological probes, reflecting their different sensitivities to the underlying matter and gas distributions. Using the halo catalogs and multi-wavelength sky maps constructed from the same \FRONTIERE\ particle lightcone, we compare halo and map measurements to examine how projection and background subtraction modify the mass scaling relations, the scatter about them, and the correlations among observables. We use halo properties measured directly from the simulation to determine the aperture geometry and the conversions from map signals to physical quantities, without adopting the measurement procedure of a particular survey. This allows us to examine the effects of projection and background subtraction separately from uncertainties associated with observational estimates of halo properties, instrumental noise, and beam smoothing.

For the statistical analysis, we select halos from the lightcone catalog with $5\times10^{13}\leq M_{500c}/M_\odot<10^{15}$ over the redshift interval $0.2\leq z<0.5$, chosen to provide both appreciable angular extents and favorable lensing efficiencies for a convergence map with a source redshift of $z_s=1$. We perform aperture measurements on the gravitationally lensed tSZ, kSZ, and X-ray maps integrated over the entire lightcone ($z<5$), together with the convergence map. For all four observables, we center circular apertures on the deflected positions of the cataloged halos and adopt a radius of $R_{500c}$, consistent with the radial definition of the intrinsic cluster scaling relations presented in Section~\ref{subsec:scaling}. This common geometry facilitates comparisons among the observables on the same spatial scales relative to the halo extent.

We consider both uncompensated aperture measurements and compensated measurements in which the background signal is estimated from a surrounding annulus. Similar approaches are employed in X-ray aperture photometry \citep[e.g.,][]{anderson2015} and weak-lensing aperture mass densitometry \citep[e.g.,][]{clowe1998,herbonnet2020}. For a pixelized field $f$, the integrated background-subtracted aperture signal is given by
\begin{equation}\label{eq:aperture_signal}
    f_{\rm ap} = \Delta\Omega \left[
    \sum_{i\in P} f_i -
    \frac{N_P}{N_A}\sum_{j\in A} f_j
    \right],
\end{equation}
where $\Delta\Omega$ is the solid angle of a HEALPix pixel, $P$ and $A$ denote the sets of pixels whose centers lie within the central aperture and background annulus, respectively, and $N_P$ and $N_A$ are their corresponding pixel counts. Prior to performing the aperture measurements, we upsample the full-sky maps from $N_{\rm side}=16384$ to $32768$ to sample the aperture and annulus boundaries more finely.

We adopt two background annuli, each with the same area as the central aperture in the small-angle limit, spanning $R_{500c}<r<\sqrt{2}R_{500c}$ (near) and $4R_{500c}<r<\sqrt{17}R_{500c}$ (far), where $r$ is the projected distance from the halo center. The near annulus adopts the geometry of the compensated aperture photometry (CAP) statistic commonly employed in SZ observations \citep[e.g.,][]{schaan2021} and applied to simulated tSZ maps using $R_{500c}$ apertures \citep{yang2022}. The far annulus is motivated by the approach of \citet{hadzhiyska2023}, in which the background is estimated at larger separations from the halo. We denote the near- and far-annulus measurements by $f_{\rm ap}^{\rm near}$ and $f_{\rm ap}^{\rm far}$, respectively. The uncompensated measurement, $f_{\rm ap}^{\rm unc}$, is obtained by omitting the second term in \cref{eq:aperture_signal}.

\begin{figure}[t]
    \includegraphics[width=\linewidth]{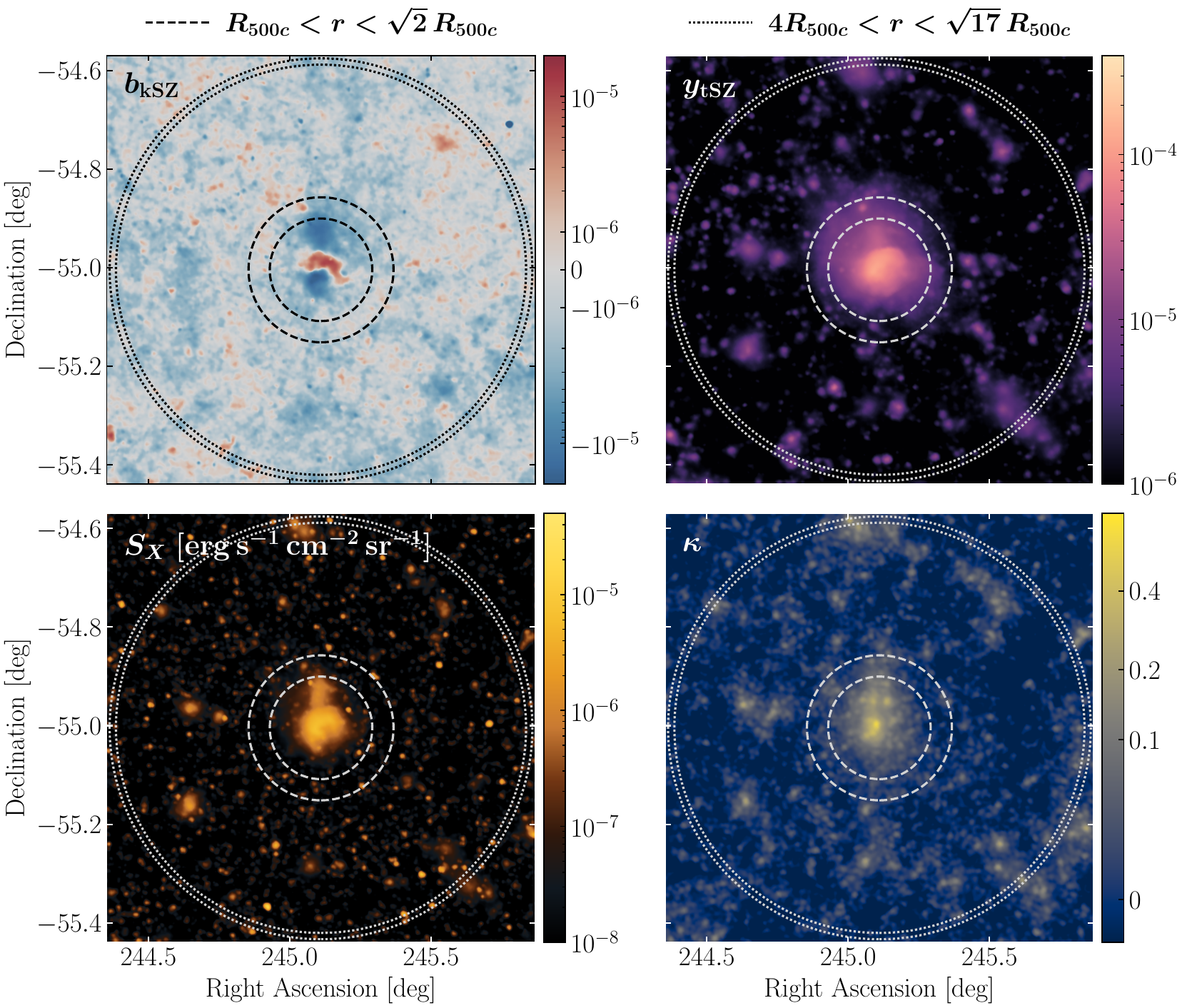}
    \caption{Aperture measurement geometry for an example halo at $z=0.23$ identified in the \FRONTIERE\ lightcone. The four panels show cutouts of the same angular region centered on the halo in the kSZ Doppler-$b$ (upper left), tSZ Compton-$y$ (upper right), soft-band X-ray surface brightness (lower left), and gravitational lensing convergence (lower right) maps. The dashed circles delineate the near annulus ($R_{500c}<r<\sqrt{2}R_{500c}$), with the innermost circle marking the central measurement aperture, while the dotted circles delineate the far annulus ($4R_{500c}<r<\sqrt{17}R_{500c}$). The different spatial extents and morphologies of the four signals illustrate how a common background subtraction procedure can affect the measured halo observables differently.}
    \label{fig:aperture_example}
\end{figure}

Figure~\ref{fig:aperture_example} illustrates the aperture measurement geometry for an example halo at $z=0.23$, showing cutouts of the same angular region in each of the four maps. The X-ray emission is centrally concentrated, whereas the tSZ and convergence signals trace more extended distributions. The morphology of the kSZ signal additionally reflects variations in the line-of-sight gas velocity. These distinct spatial characteristics illustrate why the impact of a common background subtraction procedure depends on the observable.

The two annulus choices differ primarily in their treatment of the extended signal associated with the halo. The far annulus is intended to estimate the background with minimal contribution from the halo itself, whereas the near annulus also subtracts signal from the halo outskirts. To assess the effects of these choices, we compare the map measurements with spherical and cylindrical halo quantities computed directly from the lightcone particles, denoted generically by $f^{\rm sph}$ and $f^{\rm cyl}$, respectively. For the spherical measurements, we select particles within $R_{500c}$. For the cylindrical counterparts, we project extended halo particle sets (out to approximately $2R_{200c}$) along the line of sight to each halo and select those within a projected radius $R_{500c}$. The cylindrical quantities thus include contributions from the local halo environment but exclude more distant structures along the line of sight, providing a natural reference for the far-annulus measurements. In contrast, background subtraction using the near annulus can partly compensate for contributions from material outside the spherical boundary projected into the central aperture and has been used to approximate the intrinsic halo signal in tSZ studies \citep{yang2022}. We therefore compare the near-annulus measurements with the spherical quantities, with the degree of agreement expected to depend on the spatial distribution of each observable.

\begin{figure*}
    \centering
    \includegraphics[width=0.85\textwidth]{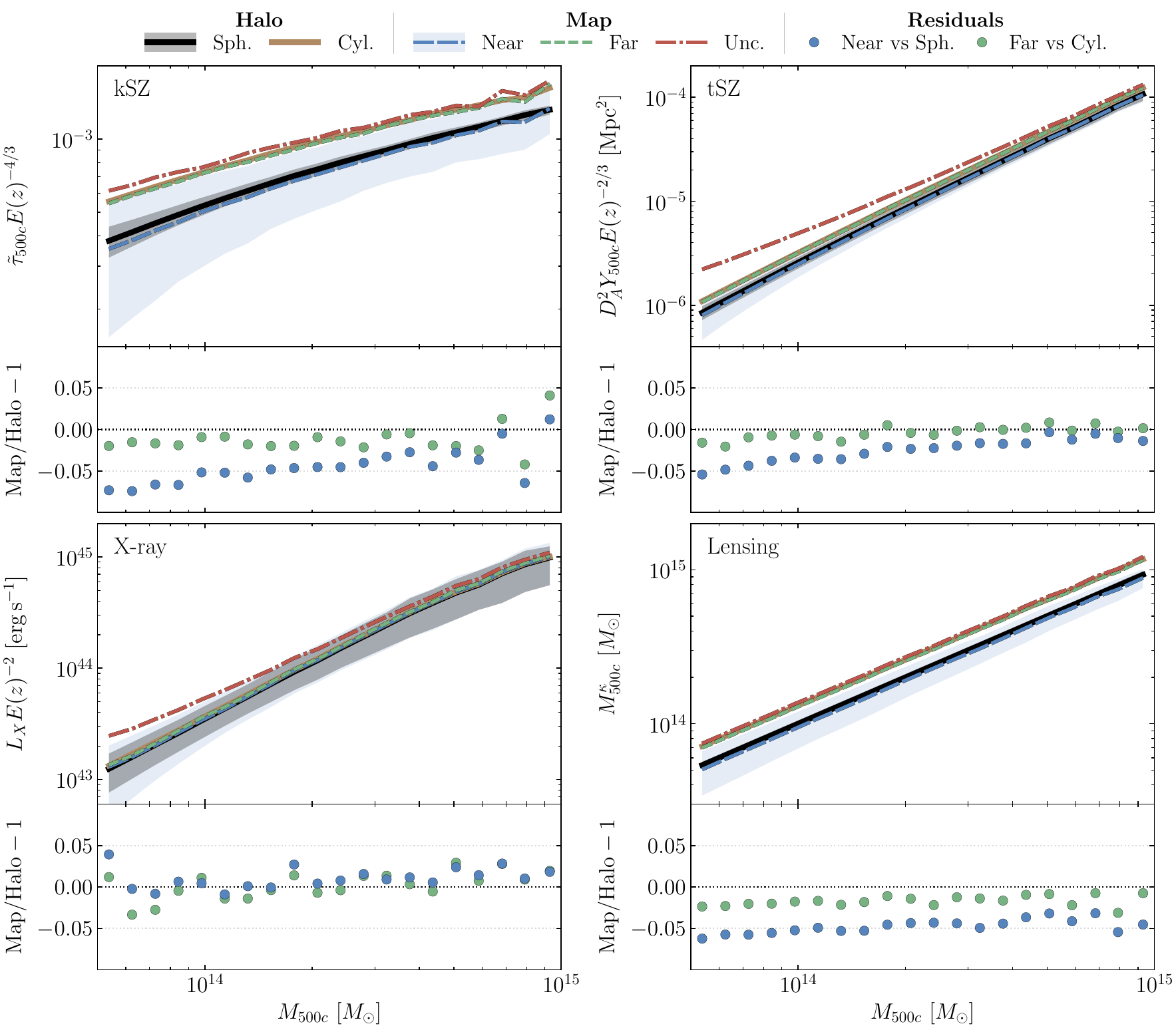}
    \caption{Comparison of halo and map scaling relations from the \FRONTIERE\ lightcone for the kSZ effective optical depth (upper left), integrated tSZ signal (upper right), soft-band X-ray luminosity (lower left), and gravitational lensing mass (lower right). All measurements adopt $R_{500c}$ apertures for halos at $0.2\leq z<0.5$. Solid black and brown curves show the spherical (Sph.) and cylindrical (Cyl.) halo relations. The map relations are shown using blue dashed curves for the near annulus, green dashed curves for the far annulus, and red dash-dotted curves for the uncompensated (Unc.) measurements. Shaded regions indicate the 16th--84th percentile ranges of the spherical and near-annulus measurements, with velocity-squared weighting used for the kSZ percentiles. The lower panels show the fractional differences between the near-annulus and spherical relations (blue points) and between the far-annulus and cylindrical relations (green points). The compensated map relations lie close to their respective halo reference relations over most of the mass range, but exhibit systematic offsets that depend on the observable and choice of background annulus. For the gas observables, the additional scatter in the near-annulus measurements is most evident for kSZ, and the lensing aperture masses are widely dispersed about the one-to-one spherical mass relation.}
    \label{fig:aperture_total}
\end{figure*}

Figure~\ref{fig:aperture_total} shows the resulting scaling relations as functions of $M_{500c}$ for the effective optical depth $\tilde{\tau}$ inferred from the kSZ signal, the integrated tSZ signal $D_A^2Y_{\rm SZ}$, the soft-band X-ray luminosity $L_X$, and the gravitational lensing mass $M^\kappa$. Applying \cref{eq:aperture_signal} to the fields $y$ and $S_X$ yields the angularly integrated Compton-$y$ signal $Y_{\rm SZ}$ and the X-ray flux $F_X$, respectively, with the latter measured in the observer-frame $0.5$--$2.0\,{\rm keV}$ band. We convert these aperture measurements to physical quantities, $D_A^2Y_{\rm SZ}$ and $L_X=4\pi D_L^2F_X$, evaluating both distances at the redshift of the target halo. As in Section~\ref{subsec:scaling}, we account for the nominal self-similar evolution of the gas observables using the redshift-dependent scaling factors indicated in the figure.

Since the kSZ signal depends on both the free-electron content and the motion of the gas, we characterize its mass dependence using a velocity-weighted estimate of the effective optical depth, following the approach of stacked kSZ analyses \citep{schaan2021}. Within each halo mass bin, we calculate
\begin{align}
    \bar{b}_i &=
    \frac{D_A^2(z_i)b_{{\rm ap},i}}
    {\pi R_{500c,i}^2},\label{eq:ksz_aperture}\\
    E^{-4/3}\tilde{\tau}
    &= -c
    \frac{\sum_i E(z_i)^{-4/3}\bar{b}_i v_{\parallel,i}}
    {\sum_i v_{\parallel,i}^2},
    \label{eq:ksz_optical_depth}
\end{align}
where $i$ indexes halos within the mass bin and $\bar{b}_i$ is the area-averaged Doppler-$b$ signal obtained from the aperture measurement $b_{{\rm ap},i}$. We obtain the line-of-sight velocity $v_{\parallel,i}$ by projecting the cataloged bulk gas velocity within $R_{500c}$, which is weighted by the number of free electrons. Equation~\eqref{eq:ksz_optical_depth} avoids division by individual halo velocities, which can be arbitrarily small.

For gravitational lensing, we convert the integrated convergence $\kappa_{\rm ap}$ obtained from \cref{eq:aperture_signal} to an aperture mass using the standard thin-lens relation between convergence and projected surface mass density \citep{bartelmann2001},
\begin{align}
    M^\kappa &= D_A^2(z)\Sigma_{\rm crit}(z,z_s)\kappa_{\rm ap},\\
    \Sigma_{\rm crit}(z,z_s) &=
    \frac{c^2}{4\pi G}
    \frac{D_A(z_s)}{D_A(z)D_A(z,z_s)},
\end{align}
where $\Sigma_{\rm crit}$ is the critical surface mass density and $D_A(z,z_s)$ is the angular diameter distance between the lens and source. This conversion attributes the integrated convergence to the redshift of the target halo.

To construct the corresponding spherical and cylindrical quantities from the lightcone particles, we follow the tSZ prescription described in Section~\ref{subsec:scaling}, integrating the electron pressure over the respective particle selections. The X-ray luminosities are obtained by summing the individual gas particle luminosities given by \cref{eq:lc_xray_luminosity}, retaining the temperature threshold of $T>10^5\,{\rm K}$ but adopting the observer-frame rather than the rest-frame $0.5$--$2.0\,{\rm keV}$ band. For gravitational lensing, we use the cataloged spherical overdensity mass $M_{500c}$ and the total mass of particles within the cylinder.

For the halo kSZ measurements, we replace the expression for $\bar{b}_i$ in \cref{eq:ksz_aperture} with
\begin{equation}
    \bar{b}_i^{\rm sph,cyl} =
    -\frac{\sigma_T}{c\pi R_{500c,i}^2}
    \sum_{j\in V_i^{\rm sph,cyl}}
    N_{e,j}\boldsymbol{v}_j\cdot\hat{\boldsymbol{n}}_i,
\end{equation}
where $N_{e,j}$ and $\boldsymbol{v}_j$ are the free-electron number and peculiar velocity of gas particle $j$, respectively, and $\hat{\boldsymbol{n}}_i$ is the unit vector pointing from the observer toward the center of halo $i$. The sum extends over the spherical ($V_i^{\rm sph}$) or cylindrical ($V_i^{\rm cyl}$) volume. We then apply the effective optical depth estimator (\cref{eq:ksz_optical_depth}), using the same cataloged halo velocities as for the map measurements. For the spherical quantities, the estimator exactly recovers the mean of the redshift-scaled electron optical depths weighted by $v_{\parallel,i}^2$. Although the cylindrical and map-derived signals include contributions from gas motions outside the spherical boundary, we retain the same halo velocity definition to isolate the effects of projection and background subtraction.

The scaling relations in Figure~\ref{fig:aperture_total} are constructed using 20 logarithmically spaced bins in $M_{500c}$ for all four observables. Within each bin, we compute arithmetic means for the tSZ, X-ray, and lensing quantities and obtain the effective optical depth using \cref{eq:ksz_optical_depth}. The shaded bands indicate the 16th--84th percentile ranges of the spherical and near-annulus measurements, with weights of $v_{\parallel,i}^2$ used for the kSZ percentiles. The lower panels show the fractional differences of the near- and far-annulus relations relative to their spherical and cylindrical counterparts, respectively.

Before examining the map measurements, we consider the differences between the two halo relations (solid curves in Figure~\ref{fig:aperture_total}), which characterize the contribution of material in the local environment. As expected, the cylindrical quantities (brown) exceed their spherical counterparts (black) for all four observables owing to contributions from material projected within the aperture but lying outside the spherical boundary. The magnitude of this enhancement, however, depends strongly on the observable. The separation between the relations is particularly pronounced for kSZ on group scales, substantial for tSZ and gravitational lensing, and smallest for X-ray emission. The large kSZ enhancement reflects the contribution of electrons beyond $R_{500c}$ whose motions remain correlated with the bulk velocity of the halo, whereas the additional temperature weighting of the tSZ signal reduces the relative importance of cooler gas in the outskirts. Gravitational lensing is similarly sensitive to the extended matter distribution, while the approximate density-squared dependence of the X-ray emissivity strongly favors the denser gas within the halo. For both SZ observables, the enhancement becomes more pronounced toward lower halo masses, indicating a greater relative contribution from the surrounding gas on group scales.

The uncompensated map measurements (red dash-dotted curves) reveal a different pattern of sensitivity to projection beyond the local halo environment. For tSZ and X-ray emission, the scaling relations lie well above their cylindrical counterparts, particularly toward lower halo masses, where contributions from other structures along the line of sight constitute a larger fraction of the measured signal \citep[see also][]{yang2022,zhang2025}. Thus, despite the relatively small contribution from the halo outskirts to the X-ray luminosity, other systems and background emission along the line of sight can have a significant impact.

In contrast, the uncompensated kSZ and lensing relations remain relatively close to their cylindrical counterparts, albeit for different physical reasons. For kSZ, contributions from gas whose line-of-sight momentum is uncorrelated with the velocity of the target halo tend to cancel in the velocity-weighted mean \citep{hadzhiyska2023}. For gravitational lensing, convergence traces the matter density contrast rather than the absolute density, so contributions from distant structures uncorrelated with the target halo tend to average out. The small systematic offsets for these two observables therefore do not necessarily imply that individual measurements are insensitive to projection.

Background subtraction using the far annulus (green curves and residual markers) brings all four map relations into agreement with their cylindrical counterparts to within a few percent across the mass range considered. This is particularly noteworthy for tSZ and X-ray emission given the significant enhancement of their uncompensated signals on group scales. For tSZ, this behavior is consistent with previous demonstrations of the effectiveness of compensated aperture photometry in mitigating projected contributions \citep{hadzhiyska2023}.

The near-annulus measurements (blue curves and residual markers) generally lie below their spherical counterparts for both SZ observables and gravitational lensing. This indicates that the signal removed by background subtraction exceeds the contribution from material outside the spherical boundary that projects into the central aperture. For kSZ and tSZ, the negative offsets reach approximately 7\% and 5\%, respectively, on group scales and generally diminish with increasing halo mass, whereas the lensing aperture masses remain approximately 3--6\% below the spherical relation throughout the mass range considered. In contrast, the X-ray luminosities agree with their respective halo relations to within a few percent for both annulus choices, without exhibiting a comparable systematic deficit; this weak dependence on annulus location is consistent with the relatively small contribution of emission from the halo outskirts.

The close correspondence between the compensated map relations and their respective halo counterparts does not necessarily extend to individual measurements. This is evident in the additional scatter of the near-annulus results (shaded bands in Figure~\ref{fig:aperture_total}), particularly for kSZ, for which gas motions along the line of sight can introduce substantial fluctuations even when their contributions largely cancel in the velocity-weighted mean. For gravitational lensing, the spherical mass relation has no intrinsic scatter at fixed $M_{500c}$, whereas the dispersion in the aperture masses reflects variations in the projected matter distribution \citep[e.g.,][]{debackere2022}. This broadening is most pronounced toward lower halo masses, where contributions from surrounding and intervening material become increasingly important relative to the target halo signal. Thus, small systematic offsets in the scaling relations can coexist with large deviations for individual systems.

\begin{figure*}
    \centering
    \begin{minipage}[t]{0.48\textwidth}
        \centering
        \includegraphics[width=\textwidth]{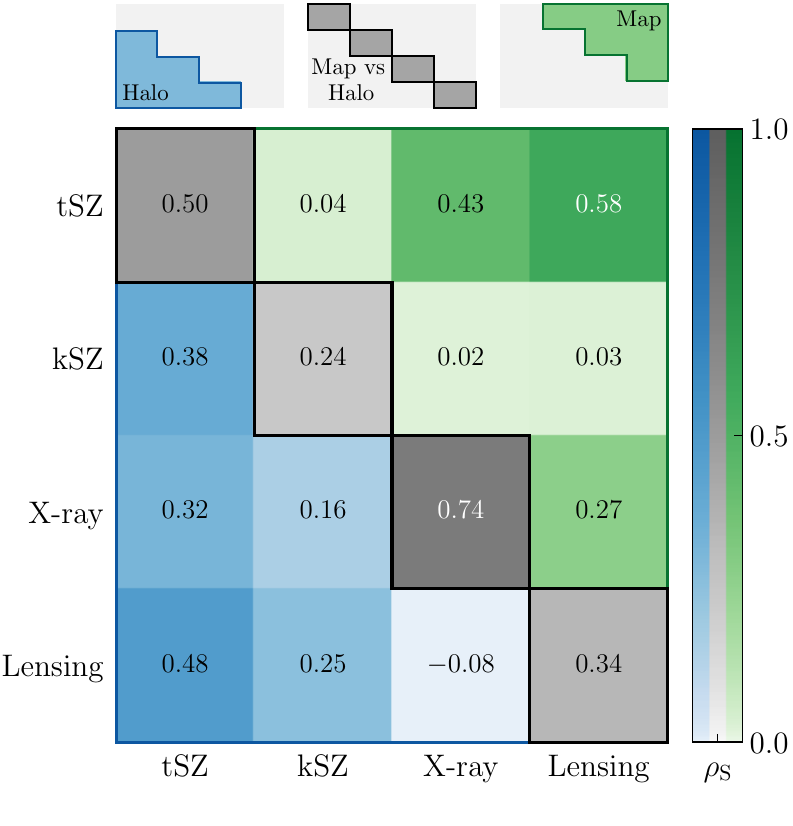}\\[0.3em]
        {\small\textbf{(a) Correlations among observables}}
    \end{minipage}
    \hfill
    \begin{minipage}[t]{0.48\textwidth}
        \centering
        \includegraphics[width=\textwidth]{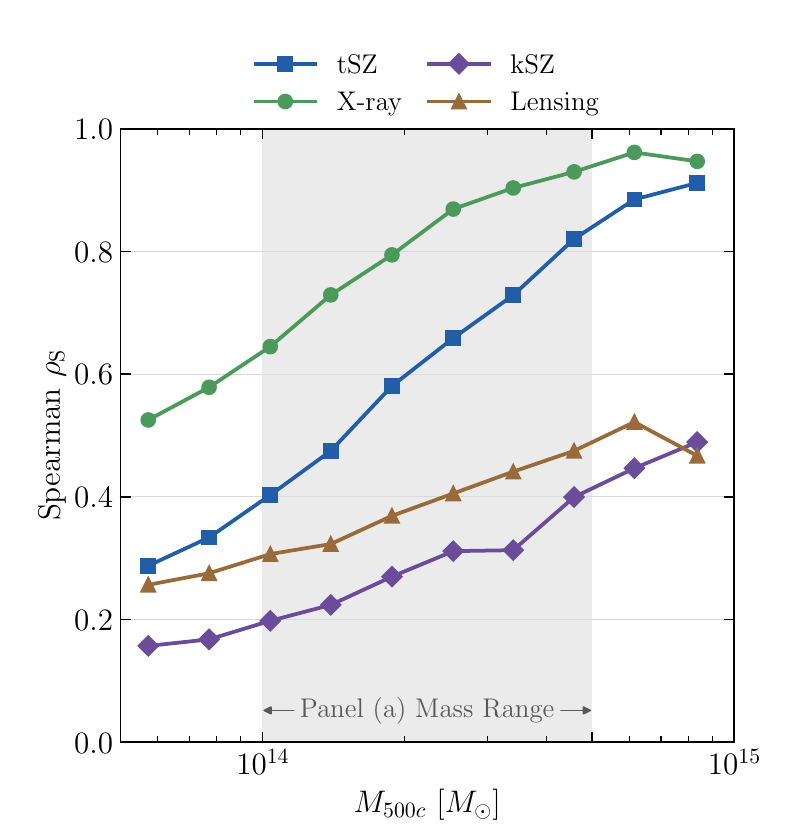}\\[0.3em]
        {\small\textbf{(b) Halo--map residual correlations}}
    \end{minipage}
    \vspace{0.8em}

    \caption{Spearman rank correlations among the scaling-relation residuals of tSZ, kSZ, X-ray, and gravitational lensing measurements in the \FRONTIERE\ lightcone. Residuals are defined relative to the halo and map scaling relations in Figure~\ref{fig:aperture_total}. Panel (a) shows the correlation matrix for halos with $10^{14}<M_{500c}/M_\odot<5\times10^{14}$. The lower (blue) triangle contains the correlations among cylindrical halo residuals, while the upper (green) triangle contains those among far-annulus map residuals. The diagonal (gray) entries show the correlations between halo and map residuals for each observable. Colors saturate at $\rho_{\rm S}=0$ for negative correlations. Panel (b) presents the mass dependence of the diagonal correlations in ten logarithmic mass bins, with markers at the median halo mass of each bin. The shaded region indicates the mass range considered in panel (a). Projection beyond the local halo environment strengthens the correlations among tSZ, X-ray, and gravitational lensing residuals while reducing those involving kSZ to nearly zero. The correlations between halo and map residuals generally increase with mass, approaching unity for X-ray and tSZ at the high-mass end but remaining considerably weaker for gravitational lensing and kSZ.}
    \label{fig:residual_correlations}
\end{figure*}

\begin{figure*}
    \centering
    \includegraphics[width=\textwidth]{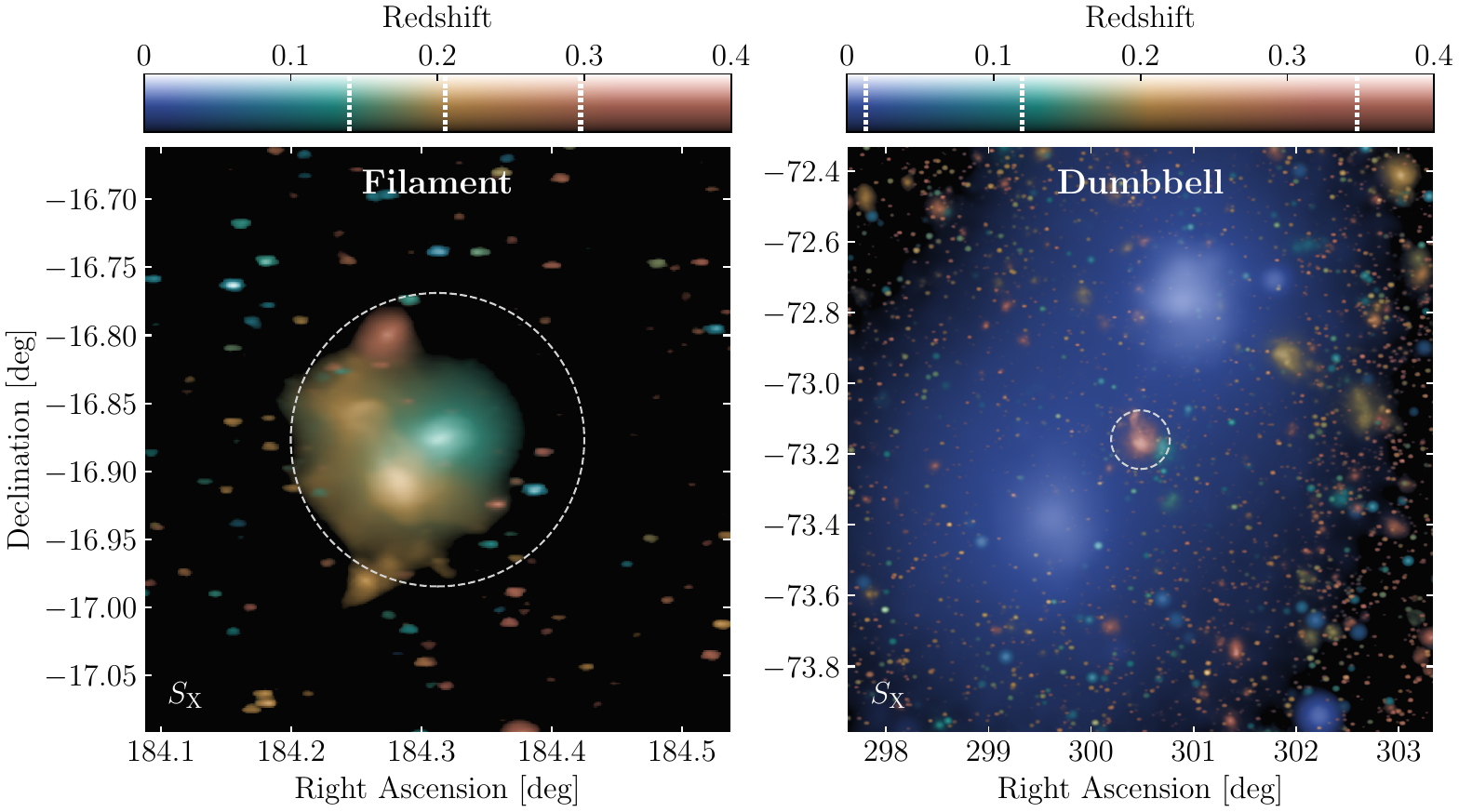}
    \caption{Two examples of complex line-of-sight configurations identified in the \FRONTIERE lightcone, illustrating the superposition of X-ray emission from structures at different redshifts: an apparent filament (left) and a dumbbell configuration (right). The radial-shell contributions are color-coded by redshift and weighted by their X-ray surface brightness. In the two-dimensional colorbars, redshift varies horizontally and logarithmically scaled surface brightness increases vertically, with the brightest emission approaching white. The images show the integrated emission over $z\lesssim0.38$, with surface brightness normalized separately for each panel. The vertical dashed lines in the colorbars indicate the approximate redshifts of the principal structures at $z=0.140$, $0.207$, and $0.298$ (left) and $z=0.013$, $0.120$, and $0.349$ (right). The dashed circles denote the projected $R_{500c}$ apertures of the target halos at $z=0.140$ and $0.349$, with $M_{500c}\simeq3.0\times10^{14}$ and $1.4\times10^{15}\,M_\odot$, respectively. The spatially varying contributions from structures at different redshifts illustrate the difficulty of isolating the X-ray emission associated with individual halos using aperture photometry alone.}
    \label{fig:outliers}
\end{figure*}

To further characterize this scatter, we examine how additional line-of-sight contributions modify correlations across observables at fixed halo mass. We define the fractional residual $\delta_{Q,i}=Q_i/\widehat{Q}(M_{500c,i})-1$, where $Q_i$ denotes the quantity for halo $i$, including the redshift scaling where applicable, and $\widehat{Q}$ is obtained by interpolating the corresponding scaling relation in Figure~\ref{fig:aperture_total}. For kSZ, we calculate the effective optical depths of individual halos as $\tilde{\tau}_i=-\bar{b}_i c/v_{\parallel,i}$ and evaluate their redshift-scaled residuals relative to the corresponding velocity-weighted relations. To limit the sensitivity of these optical depth estimates to small line-of-sight velocities, we restrict the correlation analysis to halos matched across all four observables with $|v_{\parallel,i}|>100\,{\rm km\,s^{-1}}$.

Figure~\ref{fig:residual_correlations}a shows the matrix of Spearman rank correlation coefficients, $\rho_{\rm S}(\delta_Q,\delta_{Q'})$, between the residuals of observables $Q$ and $Q'$ for halos in the mass range \mbox{$10^{14}<M_{500c}/M_\odot<5\times10^{14}$}. The lower triangle contains the correlations among the cylindrical halo quantities, $\rho_{\rm S}(\delta_Q^{\rm cyl},\delta_{Q'}^{\rm cyl})$, while the upper triangle contains those among the far-annulus map measurements, $\rho_{\rm S}(\delta_Q^{\rm far},\delta_{Q'}^{\rm far})$. The diagonal entries, $\rho_{\rm S}(\delta_Q^{\rm cyl},\delta_Q^{\rm far})$, quantify the extent to which the rank ordering of individual halo residuals is preserved between the two measurements. We focus on this pairing because both measurements retain contributions from the extended halo environment within the projected aperture, allowing us to examine how foreground and background material modifies correlations established locally. Figure~\ref{fig:residual_correlations}b presents the mass dependence of the diagonal correlations across ten logarithmically spaced mass intervals.

The off-diagonal entries of the matrix illustrate how material beyond the local halo environment can both strengthen and weaken correlations among observables. The tSZ, X-ray, and lensing residuals are more strongly correlated in the map measurements, with the most pronounced enhancement occurring between X-ray and lensing, for which $\rho_{\rm S}$ increases from $-0.08$ to $0.27$. Such enhancements can arise when common structures along the line of sight introduce correlated fluctuations in the projected signals \citep[e.g.,][]{euclid2025covariance}. In contrast, all three correlations involving kSZ become nearly zero in the map measurements, with the tSZ--kSZ coefficient decreasing from $0.38$ to $0.04$. This suppression is consistent with the additional dependence of kSZ on gas velocities, which can introduce fluctuations in the projected signal that are not shared by the other observables.

The correlations between halo and map residuals generally increase with halo mass for all four observables, as shown in Figure~\ref{fig:residual_correlations}b. Across the mass range considered, the rank ordering of the X-ray residuals is best preserved, followed by that of tSZ, while the correlations for kSZ are generally weaker than those for gravitational lensing. For the most massive systems, the X-ray and tSZ correlation coefficients approach unity, reaching approximately $0.96$ and $0.91$, respectively, whereas those for gravitational lensing and kSZ remain around or below $0.5$. This hierarchy is consistent with the different spatial distributions of the underlying signals and, for kSZ, the additional dependence on gas velocities. Thus, close agreement between the cylindrical and far-annulus scaling relations can coexist with marked differences in the statistical properties of their residuals.

While the scaling relations and residual correlations characterize the effects of projection statistically, the fine radial sampling of the lightcone maps allows us to investigate its impact on individual systems. The integrated sky maps alone cannot readily distinguish emission associated with the target halo from contributions at other redshifts, but the individual radial-shell maps retain this information. Figure~\ref{fig:outliers} illustrates two complex line-of-sight configurations in the X-ray maps, selected from the wider lightcone. The images are constructed by color-coding the radial-shell contributions according to redshift and weighting them by their X-ray surface brightness. As indicated by the two-dimensional colorbars, the hue encodes redshift, while the brightness reflects the logarithmically scaled surface brightness integrated over $z\lesssim0.38$. The normalization is set separately for each panel, with the strongest emission approaching white.

In the filament example (left panel), the target halo at $z=0.140$, with $M_{500c}\simeq3.0\times10^{14}\,M_\odot$, is seen in projection against two background clusters at $z=0.207$ and $0.298$, with masses of approximately $7.7\times10^{14}$ and $1.6\times10^{14}\,M_\odot$, respectively. The superposition of their emission within and around the measurement aperture gives rise to an apparent filamentary morphology. In the dumbbell example (right panel), the target halo at $z=0.349$ is considerably more massive ($M_{500c}\simeq1.4\times10^{15}\,M_\odot$) but is projected against an extended foreground system at $z=0.013$ and a group at $z=0.120$, with masses of approximately $1.2\times10^{14}$ and $7.2\times10^{13}\,M_\odot$, respectively. Despite its lower mass, the nearest foreground system subtends a much larger angular extent than the target cluster, which is coincidentally projected between its two prominent emission peaks.

These configurations illustrate the limitations of estimating foreground and background contributions using measurements in a surrounding annulus. Emission from unrelated structures superimposed on the target halo can remain after background subtraction, while spatial variations in extended foreground emission can lead to either over- or undersubtraction of the signal. Such effects can be substantial even for massive clusters, despite the close agreement between the halo and map scaling relations. The availability of radially resolved maps for multiple observables in \FRONTIERE\ allows the contributions from structures at different redshifts to be examined separately and their impact on different cosmological probes to be investigated jointly.

\section{Conclusions}\label{sec:conclude}

We have presented the first scientific results from \FRONTIERE, an exascale cosmological hydrodynamic simulation performed using the \CRKHACC\ framework. The simulation evolved four trillion dark matter and baryonic particles to $z=0$ in a $\unit{4.656}{\Gpc}$ box. The combination of volume, mass resolution, and baryonic physics enables the construction of realistic synthetic skies for wide-field cosmological surveys and extends the characterization of galaxy and cluster populations well into the high-mass regime poorly sampled by smaller simulations. With the corresponding analysis products from the matched gravity-only realization, we exploit this statistical reach to quantify baryonic effects on cosmic structure and inform the development of models that account for them in gravity-only predictions.

The adopted astrophysical subgrid model broadly reproduces the observed properties and demographics of galaxies with $M_\star\gtrsim10^{10}\,M_\odot$, as well as the cosmic evolution of star formation and stellar mass assembly out to $z\sim3$. The simulation is particularly well suited to population-level studies of galaxies and their connection to the underlying matter distribution. On group and cluster scales, the predicted baryonic content, intracluster gas profiles, and multi-wavelength scaling relations are generally consistent with low-redshift observations across more than two decades in halo mass. This level of physical realism, combined with a simulation volume encompassing over half a million clusters, makes \FRONTIERE\ an ideal framework for mock survey analyses, including the quantification of observational selection biases and sample-to-sample variance.

We have characterized the baryonic response of matter clustering through measurements of the power spectrum and bispectrum, and examined changes in halo abundance, large-scale bias, and internal structure using both population statistics and comparisons of matched halos in the hydrodynamic and gravity-only simulations. The merger tree analyses extend these investigations to the hierarchical assembly of halos and galaxies. These measurements are relevant for cosmological inference and provide constraints for modeling approaches such as baryonification schemes, halo occupation models, and empirical models of galaxy assembly across a broad range of spatial scales, halo masses, and redshifts. The underlying datasets can also be used to assess whether such models capture variations in baryonic properties among halos of similar mass but differing in internal structure and assembly history.

Central to the survey predictions of \FRONTIERE\ is the full-sky particle lightcone, comprising 50.2 trillion particle records extending to $z=5$. From this common particle distribution, we construct halo and galaxy catalogs and high-resolution maps of X-ray emission, the thermal and kinetic Sunyaev--Zel'dovich effects, and gravitational lensing. The fine radial sampling of the maps, together with the associated halo catalogs, allows us to examine how structures of different masses and redshifts contribute to the angular power spectra, as well as how projection affects cluster scaling relations and correlations among observables. By linking objects identified on the lightcone to their counterparts in the snapshot catalogs and merger trees, we can interpret the projected multi-wavelength observables of individual systems in the context of their intrinsic properties and formation histories.

The analyses presented here represent an initial exploration of the scientific datasets produced by \FRONTIERE. We are currently extending our cluster analysis through a detailed census of internal properties, examining how their distributions and correlations vary with halo mass and redshift. The size of the sample is particularly valuable for probing the tails of these distributions, allowing us to identify simulated analogs to rare observed systems and place their occurrence in a statistical context. The combined galaxy, halo, and core histories offer a means of investigating the physical origins of cluster diversity as well as the role of halo assembly and environment in galaxy evolution. On larger scales, mock galaxy redshift catalogs would allow us to examine how galaxy bias and observational selection affect clustering measurements, including the recovery of the BAO scale.

The synthetic skies and associated lightcone catalogs provide the physical inputs for survey-specific forward modeling. By incorporating the characteristics of individual surveys into the mock observations, we can examine how accurately intrinsic halo properties are recovered and test inference methods against the input cosmology. Of particular interest is the role of correlated scatter among observables in sample selection and mass calibration, and the extent to which the resulting biases contribute to differences in cosmological constraints across observational probes \citep[e.g.,][]{wu2022,zhang2022selection}. More broadly, joint comparisons of the multi-wavelength predictions with survey data can help clarify the nature of existing tensions and assess how well a common physical model accounts for both the observed distribution of baryons and the clustering of matter \citep[e.g.,][]{mccarthy2025}.

While \FRONTIERE\ provides a detailed realization of cosmic structure for a single cosmology and astrophysical model, interpreting observations requires an understanding of how these predictions respond to changes in both. The advent of exascale computing enables simulation-based emulation campaigns to be carried out in substantially larger volumes. Building on our calibration framework \citep{ramachandra2026}, we are developing emulators based on suites of hydrodynamic simulations in $\unit{400}{\Mpch}$ boxes that jointly vary cosmological and subgrid model parameters. With improved sampling of groups and clusters, these simulations will allow us to investigate the coupled effects of cosmology and astrophysics on a range of observables and assess how different measurements can jointly constrain the model parameters. The combination of survey-scale hydrodynamic realizations and systematic exploration of parameter space helps meet the statistical demands of modern cosmological surveys while accounting for uncertainties in the underlying physical model.

\begin{acknowledgments}

We sincerely thank Ming Sun and Lorenzo Lovisari for providing observational datasets for cluster scaling and thermodynamic profile comparisons.  We recognize the efforts of past and current \HACC team members David Daniel, Patricia Fasel, Hal Finkel, Will Hicks, Vitali Morozov, Adrian Pope, Esteban Rangel, Tom Uram, and Patrick Wells. We thank Damien~Lebrun-Grandi\'{e}, Andrey~Prokopenko, and the ArborX team for their critical contributions to the analysis framework, and Antigoni Georgiadou for her support during the \FRONTIERE simulation campaign. We gratefully acknowledge helpful discussions with Steve Allen, Ann Almgren, Lindsey Bleem, Stefano Borgani, Mike Gladders, Zarija Luki\'c, Mike Owen, Cody Raskin, and Alexey Vikhlinin. NF, SH, and KH are also grateful for the insightful discussions and guidance provided during the 2023 summer program ``Groups and Clusters of Galaxies at the Crossroad between Astrophysics and Cosmology'' at the Aspen Center for Physics.

This work was supported by the Exascale Computing Project (17-SC-20-SC), a collaborative effort of the U.S. DOE Office of Science and NNSA, and by the U.S. Department of Energy, Office of Science, Office of Advanced Scientific Computing Research and Office of High Energy Physics, Scientific Discovery through Advanced Computing (SciDAC) program. Work at Argonne National Laboratory was supported under the U.S. Department of Energy contract DE-AC02-06CH11357. An award of computer time was provided by the INCITE program. This research used resources of the Oak Ridge Leadership Computing Facility, which is a DOE Office of Science User Facility supported under Contract~DE-AC05-00OR22725. This work also used resources of the National Energy Research Scientific Computing Center, a DOE Office of Science User Facility supported by the Office of Science of the U.S. Department of Energy under Contract~DE-AC02-05CH11231. This research further benefited from resources of the Argonne Leadership Computing Facility, which is a DOE Office of Science User Facility supported under Contract~DE-AC02-06CH11357.  We appreciate the use of the Improv cluster in the Laboratory Computing Resource Center at Argonne National Laboratory. CAFG was supported by NSF through grants AST-2108230, AST-2307327 and AST-2606015; by NASA through grants 80NSSC22K0809, 80NSSC22K1124 and 80NSSC24K1224; by STScI through grant JWST-AR-03252.001-A; and by BSF through grant \#2024262. Lastly, NF is especially grateful to his mother for her continued editorial assistance, without which the scientific content of this manuscript would be considerably more difficult to locate.

\end{acknowledgments}

\appendix
\counterwithin*{equation}{section}
\renewcommand{\theHequation}{\thesection.\arabic{equation}}
\section {Analysis methods}\label{app:analysis} 

This appendix provides additional details of the analysis methods used to construct the linked data products introduced in Section~\ref{sec:analysis_framework}. We describe the identification of halos, galaxies, and cores, the construction of merger trees and core histories, and the generation of the particle lightcone and associated catalogs. We then describe the projection of particle properties into sky maps and the multiple-plane ray-tracing calculation used to account for gravitational lensing.

\subsection{Halo, Galaxy, and Core Identification}\label{app:object_identification}

At each analysis snapshot, halos are identified using an FOF algorithm applied to the dark matter particles, with a linking length of $b=0.168$ times the mean interparticle separation and a minimum halo size of 20 particles. Associated SO halos are constructed for FOF systems containing more than 100 dark matter particles, centered on the halo potential minimum, with radii and enclosed masses measured for the $200c$, $500c$, $2500c$, $200m$, and virial overdensity definitions. The $R_{200c}$ boundary is adopted as the fiducial SO aperture for most halo property measurements, with $M_{200c}$ providing the corresponding default halo mass. Radial profiles of the matter and baryonic components are measured for the SO systems out to $2R_{200c}$ in 50 logarithmically spaced radial bins. Dark matter particle membership is retained for the FOF systems and provides the basis for the halo merger trees described in Appendix~\ref{app:trees}.

Galaxies are identified independently from the stellar particle distribution using DBSCAN, which generalizes the FOF procedure by requiring a minimum number of neighboring particles within the linking length. We adopt a fixed proper linking length of 50~pkpc and a minimum neighbor count of $\mathrm{minPts}=10$. Each galaxy is centered on its most-bound stellar particle, with integrated properties measured within a spherical aperture of radius 50~pkpc that includes all particle species. This aperture defines the fiducial galaxy properties adopted throughout this work unless otherwise noted. Galaxies are associated with FOF halos using the dark matter particle nearest to the galaxy center. Within each halo, the galaxy with the largest stellar mass is designated as the central, with the remaining members classified as satellites. Stellar particle membership in each DBSCAN-identified system is also stored without an aperture cut for constructing the galaxy merger trees described in Appendix~\ref{app:trees}.

For each FOF halo containing more than 80 dark matter particles, a halo core is defined from the 50 dark matter particles closest to its potential minimum. Core positions, velocities, and spatial extents are measured at subsequent analysis epochs, allowing halo substructure to be tracked after accretion into larger systems, even when the original halo is no longer independently identified as an FOF system. This approach follows the core-tracking methodology developed for \HACC and applied to the \LJ\ simulation \citep{heitmann2021,sultan2021}.

\subsection{Merger Trees and Core Histories}\label{app:trees}

Halo merger trees are constructed backward from $z=0$ by identifying shared dark matter particle IDs among FOF halos in successive snapshots. Temporary FOF overlinking can cause a single identified halo to separate into multiple systems at a later snapshot; these cases are treated using the fragmentation procedure developed for the \HACC\ merger-tree framework, in which the earlier combined halo is partitioned according to the subsequent particle memberships \citep{rangel2017}. The resulting trees assign each halo a unique descendant and trace its hierarchical assembly history. 

Galaxy merger trees are constructed analogously from the stored stellar particle memberships of DBSCAN-identified galaxies, with shared particle IDs establishing progenitor--descendant connections between successive snapshots. Unless otherwise noted, integrated properties associated with each tree node are measured within the fiducial 50~pkpc aperture, whereas the infall statistics in Section~\ref{subsec:trees} use stellar masses associated directly with the DBSCAN objects.

Core histories are constructed forward in time by combining the core particle sets with the halo merger trees \citep{rangel2017,heitmann2021}. At each analysis snapshot, the particle membership of central cores is refreshed. When halos merge, the descendant inherits the central core of its most massive progenitor, while the central cores of the other progenitors become satellites and any existing satellite cores are carried forward into the descendant. Unlike central cores, satellite cores retain their particle membership from infall, with their positions, velocities, and spatial extents measured from these particles at subsequent snapshots. The resulting core trees also record infall times and the corresponding host-halo properties.

\subsection{Particle Lightcone}\label{app:particle_lightcone}

The comoving radius of the past-lightcone surface is determined from the cosmological expansion history for an observer placed at the simulation origin $(0,0,0)$, a corner of the periodic simulation volume. At each simulation timestep, particle crossing times are estimated, and particles are recorded if their crossings fall within the timestep interval. Owing to the large simulation volume, periodic copies in the eight octants around the observer require only a single additional layer of replication to provide full-sky coverage out to $z=5$. The lightcone intersects 32 and 56 box tiles out to $z=3$ and $z=5$, respectively, including partial intersections, with enclosed comoving volumes equivalent to approximately 11.5 and 20.9 times the simulation volume. For comparison, even a $1\,{\rm Gpc}$ box would require $\approx2700$ tiles to provide the same coverage out to $z=5$ with the same observer geometry.

For our unrotated periodic tiling, there is no geometric self-overlap of the lightcone volume below $z\simeq0.62$, where the comoving radius reaches half the box side length. Even at $z=5$, the radius remains smaller than twice the box side length, limiting the number of appearances of any fixed comoving location along an individual line of sight to at most two.

The full particle population is stored from $z=3$ to the present, while a 10\% subsample is saved from $z=5$ to $z=3$, with stellar and black-hole particles retained in full. This yields approximately $46.4$ trillion particle records over $0\leq z\leq 3$ and $3.8$ trillion over $3<z\leq 5$, for a total of $50.2$ trillion in the completed lightcone.

The lightcone crossing of each particle is estimated independently from both ends of every simulation timestep, once by propagating forward from the particle state at the beginning of the step and once backward from its state at the end. Let $e\in\{i,f\}$ denote the initial or final timestep boundary, and let $\Delta t_e$ denote the non-negative time interval measured from that boundary into the timestep. We define $s_i=+1$ and $s_f=-1$, so that the corresponding physical time is $t=t_e+s_e\Delta t_e$. A crossing within the timestep therefore has $0\leq\Delta t_e\leq\tau$, where $\tau=t_f-t_i$. 

The comoving radius of the past lightcone is
\begin{equation}
\chi(a)=\int_a^1\frac{c\,da'}{a'^2H(a')},
\end{equation}
and the crossing estimate from either boundary therefore satisfies
\begin{equation}
\left|\boldsymbol{x}_e+s_e\boldsymbol{v}_e\Delta t_e\right|
=
\chi\!\left[a(t_e+s_e\Delta t_e)\right],
\end{equation}
where $\boldsymbol{x}_e$ and $\boldsymbol{v}_e=\dot{\boldsymbol{x}}_e$ are the comoving position and velocity at the timestep boundary.
Expanding both sides through second order in $\Delta t_e$,
while neglecting particle acceleration over the step, gives
\begin{equation}
\alpha_e\Delta t_e^2+\beta_e\Delta t_e+\gamma_e=0,
\end{equation}
with coefficients
\begin{equation}
\begin{aligned}
\alpha_e &= \frac{c\dot a_e}{2a_e^2}-Q_e,\\
\beta_e &= -s_e\left(\frac{c}{a_e}+R_e\right),\\
\gamma_e &= \chi(a_e)-r_e,
\end{aligned}
\end{equation}
where $r_e=|\boldsymbol{x}_e|$ and
\begin{equation}
\begin{aligned}
R_e &= \frac{\boldsymbol{x}_e\cdot\boldsymbol{v}_e}{r_e},\\
Q_e &= \frac{1}{2}\left[
\frac{v_e^2}{r_e}
-\frac{(\boldsymbol{x}_e\cdot\boldsymbol{v}_e)^2}{r_e^3}
\right].
\end{aligned}
\end{equation}
The corresponding value of $\Delta t_e$ is approximated by
\begin{equation}
\Delta t_e \simeq
-\frac{\gamma_e}{\beta_e}
-\frac{\alpha_e\gamma_e^2}{\beta_e^3}.
\end{equation}

Each crossing estimate must fall within the timestep interval, with boundary cases handled to avoid duplicate records. The forward and backward estimates are matched using the unique particle ID and box-replication index, and a particle is recorded only if both yield a valid crossing. Let $\delta_{\rm F}=\Delta t_i$ and $\delta_{\rm B}=\tau-\Delta t_f$ denote the forward and backward crossing-time estimates, respectively, both measured from the beginning of the timestep. The final crossing time is obtained from their weighted combination,
\begin{equation}
\delta_\times=
\frac{
\delta_{\rm F}\left(1-\delta_{\rm F}/\tau\right)
+\delta_{\rm B}\left(\delta_{\rm B}/\tau\right)
}{
\left(1-\delta_{\rm F}/\tau\right)
+\delta_{\rm B}/\tau
}.
\end{equation}
The particle properties $P$ (e.g., position, velocity, and internal energy) at the crossing are then interpolated from the forward and backward estimates using
\begin{equation}
P_\times=
\left(1-\frac{\delta_\times}{\tau}\right)P_{\rm F}
+\frac{\delta_\times}{\tau}P_{\rm B}.
\end{equation}
For particles that change species during the timestep, the properties are instead taken from the timestep boundary nearest the inferred crossing, since interpolation between the two states is not meaningful.

This approach offers several computational and practical advantages. (i) Estimating crossings at the simulation cadence provides sufficiently short time intervals to neglect particle acceleration, avoiding the need for more elaborate trajectory models that may be required when interpolating between widely spaced snapshots. (ii) The forward and backward crossing calculations are performed independently and in parallel on the GPUs at the respective timestep boundaries, retaining only the candidate lightcone records for subsequent reconciliation. (iii) Matching these candidates provides a consistency check and allows the crossing times and particle properties to be estimated using information from both endpoints. Collectively, these features enable efficient in-situ lightcone construction at the scale of \FRONTIERE.

\subsection{Lightcone Catalogs}

Lightcone halo and galaxy catalogs are constructed directly from the particle distribution, without interpolation between snapshot catalogs. As such, they are restricted to $z<3$, where the full particle population was retained. Particles are redistributed using an approximately equal-area spherical domain decomposition, with neighboring domains overlapped sufficiently to identify halos crossing angular or radial boundaries without truncation. FOF halo finding is then applied to the redistributed particle set, with each identified halo assigned uniquely to a single domain to prevent duplicate catalog entries in the overlap regions.

Associated SO halos are constructed around the lightcone FOF centers. For each halo, the scale factor of its central particle is used to evaluate the redshift-dependent reference densities entering the SO calculation. The corresponding SO masses, radii, integrated properties, and radial profiles are then measured as for the snapshot halo catalogs. 

Galaxies are likewise identified directly from the stellar particles on the lightcone using the DBSCAN procedure described in Appendix~\ref{app:object_identification}. For each galaxy, the scale factor of its central stellar particle defines the lightcone epoch and is used to convert the fiducial 50~pkpc aperture to comoving coordinates for measuring integrated properties.

Unlike halos and galaxies, halo cores are not independently identified on the lightcone. Instead, the dark matter particle IDs associated with the cores tracked in the snapshots are matched to their counterparts in the particle lightcone, allowing the cores to be located and linked to the merger and core histories described in Appendix~\ref{app:trees}.

\subsection{Sky Maps}\label{app:sky_map_construction}

The particle lightcone is used to construct angular maps independently for each of the 524 radial output shells uniformly spaced in scale factor, with particle properties evaluated at their lightcone crossings as described above. Each particle contributes to four neighboring sky pixels through HEALPix bilinear interpolation weights $w_{ip}$, where $i$ indexes particles and $p$ indexes pixels, with $\sum_p w_{ip}=1$. For the 10\% subsampled lightcone at $z>3$, gas and dark matter particles receive an additional weight of 10 in the sums below. We construct maps of several quantities, including the projected matter distribution, the tSZ Compton-$y$ and kSZ Doppler-$b$ parameters, and the X-ray surface brightness.

The projected mass per unit solid angle for each pixel in a given shell $s$ is calculated as
\begin{equation}\label{eq:lc_projected_mass}
\mathcal{M}_{p,s}=\frac{1}{\Delta\Omega}\sum_{i\in s}w_{ip}m_i,
\end{equation}
where $\Delta\Omega=4\pi/(12N_{\rm side}^2)$ is the solid angle of a HEALPix pixel in steradians. The projected mass includes all particle species and provides the density field used for gravitational lensing.

The tSZ and kSZ maps are constructed from the free-electron content and thermodynamic and kinematic properties of the simulated gas. Defining $N_{e,i}=n_{e,i}V_i$ as the number of free electrons associated with gas particle $i$, the contributions to each pixel and radial shell are calculated as
\begin{align}
y_{p,s} &= \frac{\sigma_T k_{\rm B}}{m_ec^2\Delta\Omega}\sum_{i\in s,\,{\rm gas}}w_{ip}\frac{N_{e,i}T_i}{D_A^2(z_i)},\label{eq:lc_tsz}\\
b_{p,s} &= -\frac{\sigma_T}{c\Delta\Omega}\sum_{i\in s,\,{\rm gas}}w_{ip}\frac{N_{e,i}v_{\parallel,i}}{D_A^2(z_i)},\label{eq:lc_ksz}
\end{align}
where $V_i$ is the physical volume associated with each gas particle and $D_A(z_i)$ is its angular diameter distance. The factors $D_A^{-2}$ and $\Delta\Omega^{-1}$ convert the particle contributions into pixel-averaged angular signals.

For the X-ray maps, we use the same \CLOUDY-based emissivity treatment employed for the intrinsic luminosity measurements in Section~\ref{subsec:scaling}. For each contributing gas particle, the luminosity in energy band $B$ and the resulting observed surface brightness are calculated as
\begin{align}
L_{X,i}^{(B)} &= V_i n_{{\rm H},i}^2\Lambda_B(T_i,n_{{\rm H},i},Z_i,Y_i,a_i), \label{eq:lc_xray_luminosity}\\
S_{X,p,s}^{(B)} &= \frac{1}{\Delta\Omega}\sum_{i\in s,\,{\rm gas}}w_{ip}\frac{L_{X,i}^{(B)}}{4\pi D_L^2(z_i)}, \label{eq:lc_xray_brightness}
\end{align}
where $\Lambda_B$ is the tabulated emissivity coefficient (Appendix D of \citetalias{frontiere2025mod}), evaluated using the gas temperature, hydrogen number density, metallicity, helium abundance, and scale factor, and $D_L(z_i)=(1+z_i)^2D_A(z_i)$ is the luminosity distance. The resulting maps have units of ${\rm erg\,s^{-1}\,cm^{-2}\,sr^{-1}}$. We construct four X-ray channels in the observer frame, covering the $0.5$--$2.0\,{\rm keV}$ soft band used in our analyses, along with $0.2$--$2.3$, $2.3$--$8.0$, and $0.5$--$10.0\,{\rm keV}$ bands.

In addition to the primary observables, we retain an X-ray emission-weighted gas temperature using the broad $0.5$--$10.0\,{\rm keV}$ band, as well as mass-weighted maps of the particle gravitational potential and line-of-sight velocity. Denoting either of the latter two properties by $q_i\in\{\phi_i,v_{\parallel,i}\}$, these quantities are calculated as
\begin{align}
T_{X,p,s} &= \frac{\displaystyle\sum_{i\in s,\,{\rm gas}}w_{ip}L_{X,i}^{({\rm broad})}T_i/D_L^2(z_i)}{\displaystyle\sum_{i\in s,\,{\rm gas}}w_{ip}L_{X,i}^{({\rm broad})}/D_L^2(z_i)},\\
\langle q\rangle_{p,s} &= \frac{\displaystyle\sum_{i\in s}w_{ip}m_iq_i}{\displaystyle\sum_{i\in s}w_{ip}m_i}.
\end{align}

\subsection{Multiple-Plane Ray Tracing}\label{app:multi_plane_ray_tracing}

We employ multiple-plane ray tracing on the sphere, as in previous weak-lensing simulations \citep[e.g.,][]{becker2013,takahashi2017,broxterman2024,ferlito2024}. The projected mass maps defined in \cref{eq:lc_projected_mass} are combined into thicker radial shells with comoving widths of approximately $100\,h^{-1}{\rm Mpc}$ (see \citealt{hilbert2020} for a discussion of radial discretization errors). The \FRONTIERE\ configuration contains 54 such lens planes extending to $z\simeq5$. For each plane $i$, we construct the projected mass field $\mathcal{M}_i(\hat{\boldsymbol{n}})$ by summing the contributing shell maps and define its overdensity as $\delta_i(\hat{\boldsymbol{n}})=\mathcal{M}_i(\hat{\boldsymbol{n}})/\overline{\mathcal{M}}_i-1$, where $\overline{\mathcal{M}}_i$ is the mean projected mass per unit solid angle. The spherical harmonic coefficients of the corresponding source-independent lensing convergence contribution are
\begin{equation}
\kappa_{\ell m}^{(i)}=\frac{4\pi G}{c^2}\frac{1+z_i}{\chi_i}\overline{\mathcal{M}}_i\,\delta_{\ell m}^{(i)},
\end{equation}
where $\chi_i$ and $z_i$ are the comoving distance and redshift associated with the center of the lens plane, respectively.

To suppress particle shot noise, we apply a Wiener filter \citep{zaroubi1995} to the spherical harmonic coefficients of each lens-plane overdensity field, together with a correction for pixelization effects. The resulting filtered convergence coefficients are $\widetilde{\kappa}_{\ell m}^{(i)}=F_\ell^{(i)}\kappa_{\ell m}^{(i)}$, with the harmonic-space filter defined as
\begin{equation}\label{eq:WF}
F_\ell^{(i)}=
\begin{cases}
\displaystyle \frac{C_{\ell,{\rm sig}}^{(i)}}{C_{\ell,{\rm sig}}^{(i)}+N_i}\frac{1}{W_\ell^{2.22}}, & \ell\leq\ell_{\rm cut},\\
0, & \ell>\ell_{\rm cut},
\end{cases}
\end{equation}
where $C_{\ell,{\rm sig}}^{(i)}$ is the estimated angular power spectrum of the underlying matter fluctuations, $N_i=1/\bar{n}_{{\rm eff},i}$ is the particle shot-noise power, with $\bar{n}_{{\rm eff},i}$ denoting the effective particle number per steradian accounting for unequal particle masses, and $W_\ell$ is the HEALPix pixel-window function. The first factor is the Wiener weight, representing the estimated ratio of signal power to total power, while $W_\ell^{-2.22}$ compensates for the smoothing introduced by the finite pixel size and the bilinear interpolation weights. For comparison, the cloud-in-cell interpolation treatment of \citet{jeong2014} gives a corresponding harmonic-space correction of $W_\ell^{-2}$ in our notation. We calibrate our exponent numerically by measuring the suppression of shot noise over independent realizations of uniformly distributed particles. We restrict the calculation to $\ell\leq\ell_{\rm cut}=2N_{\rm side}$ to limit numerical aliasing \citep{hall2025}.

The lensing potential of each plane is then obtained from the filtered convergence coefficients through the spherical Poisson equation,
\begin{equation}
\varphi_{\ell m}^{(i)}=-\frac{2\widetilde{\kappa}_{\ell m}^{(i)}}{\ell(\ell+1)},\qquad \ell\geq1.
\end{equation}
The angular derivatives of the lensing potential yield the deflection field and lensing Hessian,
\begin{equation}
\boldsymbol{\alpha}_i=\boldsymbol{\nabla}\varphi_i,\qquad \boldsymbol{U}_i=\boldsymbol{\nabla}\boldsymbol{\nabla}\varphi_i,
\end{equation}
where $\boldsymbol{\nabla}$ denotes angular differentiation on the sphere. These fields determine the changes in ray positions and the lensing distortion at each plane.

We propagate light rays through the sequence of lens planes using the multiple-plane formalism of \citet{hilbert2009}. Denoting the angular position of a ray at plane $i$ by $\boldsymbol{\beta}_i$ and its lensing Jacobian by $\boldsymbol{A}_i=\partial\boldsymbol{\beta}_i/\partial\boldsymbol{\theta}$, where $\boldsymbol{\theta}$ is the initial angular direction, the propagation relations in local angular coordinates are
\begin{align}
\boldsymbol{\beta}_i &= (1-\eta_i)\boldsymbol{\beta}_{i-2}
+\eta_i\boldsymbol{\beta}_{i-1}\notag\\
&\quad-\frac{\chi_i-\chi_{i-1}}{\chi_i}
\boldsymbol{\alpha}_{i-1}(\boldsymbol{\beta}_{i-1}),\\
\boldsymbol{A}_i &= (1-\eta_i)\boldsymbol{A}_{i-2}
+\eta_i\boldsymbol{A}_{i-1}\notag\\
&\quad-\frac{\chi_i-\chi_{i-1}}{\chi_i}
\boldsymbol{U}_{i-1}(\boldsymbol{\beta}_{i-1})
\boldsymbol{A}_{i-1},
\end{align}
where
\begin{equation}
\eta_i=\frac{\chi_{i-1}}{\chi_i}
\frac{\chi_i-\chi_{i-2}}{\chi_{i-1}-\chi_{i-2}}.
\end{equation}
The rays are initialized at the HEALPix pixel centers on the observer's sky, with the Jacobian initially set to the identity matrix. We use the \texttt{ducc} package \citep{reinecke_ducc0,reinecke2023} to compute the spherical harmonic coefficients of the lens planes at full $N_{\rm side}=16384$ resolution and employ its general spherical harmonic synthesis routines to evaluate the deflection field and lensing Hessian at arbitrary deflected positions \citep[see also][]{belkner2024}.

As the rays propagate across the sphere, the local angular basis changes along each trajectory \citep[see, e.g.,][]{challinor2002,becker2013}. We therefore perform parallel transport along the great circles connecting successive ray positions, tracking the accumulated basis rotation so that the lensing Jacobian can be expressed in the observer's angular basis. At a given source redshift $z_s$, the convergence ($\kappa$), shear components ($\gamma_1$, $\gamma_2$), and image rotation ($\omega$) are then obtained from the Jacobian components as
\begin{align}
\kappa &= 1-\frac{A_{11}+A_{22}}{2},\\
\gamma_1 &= \frac{A_{22}-A_{11}}{2},\qquad
\gamma_2=\frac{A_{12}+A_{21}}{2},\\
\omega &= \frac{A_{12}-A_{21}}{2}.
\end{align}
These quantities characterize the isotropic focusing, anisotropic distortion, and rotation of lensed images, respectively. 

The ray positions calculated at successive distances also provide the information needed to evaluate the tSZ, kSZ, and X-ray signals along deflected lines of sight. We interpolate the Cartesian components of the ray directions in inverse comoving distance to the midpoints of the original lightcone shells. For each observed pixel, the signal in each shell is evaluated at the corresponding deflected angular position using HEALPix bilinear interpolation among four neighboring pixels. Shells with midpoints interior to the first lens plane are left undeflected. The resulting signals are summed along the line of sight, retaining the fine radial sampling of the original particle lightcone. The numerical accuracy of the lensing calculation is assessed in Appendix~\ref{app:lensing_validation} through comparisons with theoretical power spectra and internal consistency tests of the lensing fields.

\section{Lensing Power Spectra}\label{app:lensing_validation}

\begin{figure*}
\centering
\includegraphics[width=\linewidth]{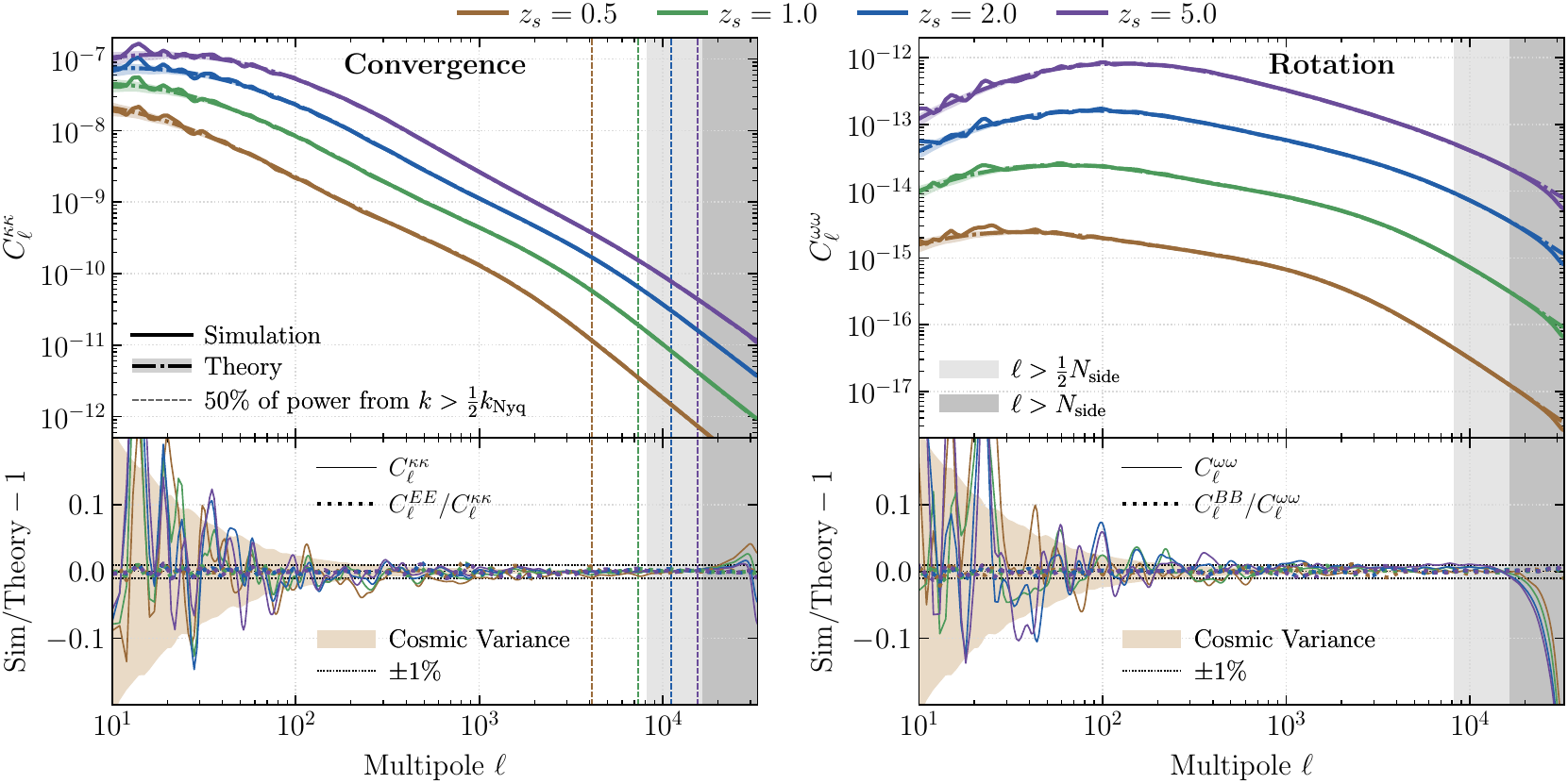} 
\caption{Validation of the \FRONTIERE gravitational lensing maps for four source redshifts, indicated by color. The upper left and right panels show the convergence and image rotation power spectra, respectively. Solid curves denote measurements from the ray-traced maps, while dash-dotted curves denote theoretical predictions constructed from the snapshot matter power spectra, accounting for Wiener filtering. The lower panels show the fractional differences between measurements and theory (solid curves) and the fractional deviations of the $C_\ell^{EE}/C_\ell^{\kappa\kappa}$ and $C_\ell^{BB}/C_\ell^{\omega\omega}$ ratios from their expected full-sky geometric relations (dotted curves). Shaded bands indicate the Gaussian $1\sigma$ uncertainties from cosmic variance after smoothing, expressed in absolute terms in the upper panels and fractional terms in the lower panels. Horizontal dotted lines in the lower panels mark deviations of $\pm1\%$. Vertical colored dashed lines in the convergence panels mark the multipoles at which half of the predicted convergence power is contributed by lens planes with midpoint wavenumbers above $k_{\rm Nyq}/2$. Light and dark gray shading indicate multipoles above $N_{\rm side}/2$ and $N_{\rm side}$, respectively. The convergence and rotation power spectra agree with theoretical predictions at approximately the percent level down to sub-arcminute scales ($\ell\sim1.6\times10^4$), and the geometric relations are satisfied to comparable precision across the full multipole range.}
\label{fig:lensing_validation}
\end{figure*}

We assess the numerical accuracy of the gravitational lensing maps constructed using the multiple-plane ray-tracing procedure described in Appendix~\ref{app:multi_plane_ray_tracing}. The angular power spectra of the lensing fields can be predicted from the evolving three-dimensional matter power spectrum, providing a means of validating the ray-tracing calculation independently of the lightcone measurements. Figure~\ref{fig:lensing_validation} presents these comparisons for four source redshifts, $z_s\simeq0.5$, 1.0, 2.0, and 5.0. For the hydrodynamic simulation, we compare the measured convergence and rotation power spectra to their theoretical predictions and test their internal consistency with the E- and B-mode components of the shear field. Using the matched gravity-only lightcone, we also examine how the baryonic modifications to matter clustering discussed in Section~\ref{subsec:matter_stats} propagate into the convergence power spectrum.

To obtain the theoretical lensing predictions, we require a continuous representation of the total matter power spectrum, $P_m(k,z)$, over a sufficiently broad range of wavenumbers and redshifts. We construct this from the snapshot matter power spectra computed at each step (Section~\ref{subsec:matter_stats}), after subtracting an approximate Poisson shot-noise contribution based on the effective comoving particle number density. We extend the wavenumber coverage using polynomial fits to the more sparsely sampled folded measurements.

For the theoretical lensing power spectra, we adopt the same radial discretization as in the ray-tracing calculation described in Appendix~\ref{app:multi_plane_ray_tracing}. Let $\chi_i$ denote the comoving distance to the center of lens plane $i$, with radial boundaries $\chi_i^-$ and $\chi_i^+$ and scale factor $a_i$. We define $Q_\ell^{(i)}$ as the angular power spectrum of the gravitational potential integrated through lens plane $i$, prior to applying the source-dependent geometric weighting. Using the Poisson equation and the Limber approximation \citep{loverde2008}, this quantity is given by
\begin{equation}
Q_\ell^{(i)}=\frac{A_0^2}{a_i^2(\ell+1/2)^4}
\int_{\chi_i^-}^{\chi_i^+}d\chi\,\chi^2
P_m\!\left(\frac{\ell+1/2}{\chi},z(\chi)\right),
\label{eq:lensing_plane_power}
\end{equation}
where $A_0=3\Omega_m H_0^2/(2c^2)$. We evaluate these projections using the Core Cosmology Library \citep{chisari2019ccl}. At leading order, corresponding to the Born approximation, the convergence power spectrum for sources at comoving distance $\chi_s$ is
\begin{equation}
C_\ell^{\kappa\kappa,\rm th}(\chi_s)=[\ell(\ell+1)]^2
\sum_{i\in\mathcal{I}_s}\left(\frac{\chi_s-\chi_i}{\chi_i\chi_s}\right)^2 Q_\ell^{(i)},
\label{eq:lensing_validation_kappa}
\end{equation}
where $\mathcal{I}_s$ denotes the set of lens planes in front of the source. Relative to continuous radial integration, the discretization in \cref{eq:lensing_validation_kappa} produces a roughly scale-independent enhancement of the convergence power by approximately $2.7\%$ at $z_s\simeq0.5$ and less than $1\%$ at $z_s\gtrsim1$.

We additionally account for the Wiener filtering applied to each lens plane (Appendix~\ref{app:multi_plane_ray_tracing}) by replacing $Q_\ell^{(i)}$ in \cref{eq:lensing_validation_kappa} with the filtered lens-plane power spectrum, including the contribution from residual particle shot noise,
\begin{equation}\label{eq:lensing_filtered_plane_power}
\widetilde{Q}_\ell^{(i)}=Q_\ell^{(i)}
\frac{C_{\ell,{\rm sig}}^{(i)}}{C_{\ell,{\rm sig}}^{(i)}+N_i},
\end{equation}
where $C_{\ell,{\rm sig}}^{(i)}$ is estimated by projecting $P_m(k,z)$ through each radial shell, and $N_i$ is the estimated angular particle shot-noise power, derived from the particle number density and, for the hydrodynamic simulation, the cosmic baryon fraction. Wiener filtering minimizes the mean-squared error in the reconstructed density field at the cost of suppressing power on scales where shot noise is significant. Given the high resolution of \FRONTIERE, this suppression remains below $1\%$ at $\ell\lesssim10^4$ for all but the first four lens planes.

Unlike convergence, image rotation vanishes at leading order for scalar gravitational perturbations and arises through the coupling of successive lens planes. We adapt the leading-order post-Born calculation of \citet{pratten2016}, as implemented in \texttt{CAMB} \citep{lewis2000}, to account for the radial discretization and Wiener filtering of our lens planes. This yields the discrete mode-coupling function,
\begin{align}
\mathcal{K}(L,L';\chi_s)={}&S_L S_{L'}
\sum_{i\in\mathcal{I}_s}\left(\frac{\chi_s-\chi_i}{\chi_i\chi_s}\right)^2 \widetilde{Q}_L^{(i)}\notag\\
&\times\left[\sum_{j<i}\left(\frac{\chi_i-\chi_j}{\chi_j\chi_i}\right)^2 \widetilde{Q}_{L'}^{(j)}\right],
\label{eq:lensing_rotation_coupling}
\end{align}
where $L$ and $L'$ are the magnitudes of the coupled angular Fourier modes, $S_L=(L+2)(L+1)L(L-1)$ accounts for the angular spin-2 derivatives, and the lens planes are ordered by increasing comoving distance. The theoretical rotation power spectrum at multipole $\ell$ is then obtained in the flat-sky approximation as
\begin{align}
C_\ell^{\omega\omega,\rm th}(\chi_s)={}&4\int\frac{d^2\boldsymbol{L}}{(2\pi)^2}
\frac{[\boldsymbol{L}\times\boldsymbol{L}']^2
[\boldsymbol{L}\cdot\boldsymbol{L}']^2}{L^4 L'^4}\notag\\
&\times\mathcal{K}(L',L;\chi_s),
\label{eq:lensing_rotation_theory}
\end{align}
where the integration is carried out over angular Fourier modes satisfying $\boldsymbol{L}+\boldsymbol{L}'=\boldsymbol{\ell}$. The rotation power spectrum depends quadratically on the geometrically weighted $\widetilde{Q}$ terms and receives additional contributions from low-redshift lens planes through lens--lens coupling, making it more sensitive to both radial discretization and Wiener filtering than the convergence power spectrum. We find that the suppression due to Wiener filtering is approximately twice that for convergence, while the fractional enhancement due to radial discretization is approximately four times as large, amounting to $3.8\%$ at $\ell=10^3$ for $z_s\simeq1$, where the corresponding correction to the convergence power spectrum falls below $1\%$.

The upper left and right panels of Figure~\ref{fig:lensing_validation} compare the measured convergence and rotation power spectra with the corresponding theoretical predictions, with their fractional differences shown in the lower panels. For visualization purposes, we apply Gaussian smoothing to the logarithm of both the measured and theoretical power spectra. The shaded bands indicate the expected $1\sigma$ Gaussian cosmic variance, taking into account the smoothing procedure.

Two numerical resolution scales are relevant to these comparisons: the angular resolution of the HEALPix maps ($N_{\rm side}=16384$) and the spatial resolution of the underlying matter distribution. The former is indicated by the shaded regions at $\ell>N_{\rm side}/2$ and $\ell>N_{\rm side}$. To characterize the latter, we identify, for each source redshift, the multipole at which half of the predicted convergence power in the hydrodynamic simulation is contributed by lens planes with midpoint wavenumbers $k_i=(\ell+1/2)/\chi_i>k_{\rm Nyq}/2$, using the Limber approximation, where $k_{\rm Nyq}=\pi/\Delta x=12.57\,h\,{\rm Mpc}^{-1}$ and $\Delta x$ is the initial mean interparticle spacing. These multipoles are indicated by the vertical lines and shift to higher values with increasing source redshift.

The measured convergence power spectra closely follow the theoretical predictions for all four source redshifts. The residuals at low multipoles are consistent in magnitude with the expected Gaussian cosmic variance. Over $10^3\lesssim\ell\lesssim2\times10^4$, where the associated fractional uncertainty falls below 1\%, we find agreement at approximately the percent level with little evidence of systematic offsets. Larger deviations become apparent at the highest multipoles approaching the harmonic cutoff. Comparable agreement over this multipole range has been demonstrated for gravity-only simulations when accounting for numerical effects in the theoretical predictions \citep{hilbert2020}. This level of accuracy in \FRONTIERE extends beyond the multipoles associated with the particle Nyquist criterion for all four source redshifts, demonstrating that the ray-tracing calculation accurately reproduces the lensing signal of the simulated matter distribution even on scales sensitive to its spatial resolution.

The rotation power spectra show similarly close agreement with the post-Born predictions. The residuals are again comparable in magnitude to the expected cosmic variance on large scales and remain at approximately the percent level over $10^3\lesssim\ell\lesssim N_{\rm side}$. Since rotation vanishes in the Born approximation and its power spectrum is several orders of magnitude smaller than that of convergence, its recovery provides a particularly stringent test of the ray-tracing calculation and its treatment of lens--lens coupling. For CMB lensing, \citet{fabbian2018} also found percent-level agreement with post-Born theory near the peak of the rotation spectrum. Beyond $\ell\sim N_{\rm side}$, the measured power becomes increasingly suppressed relative to theory, primarily due to the anti-aliasing cutoff at $2N_{\rm side}$ in the ray-tracing calculation. We retain contributions from coupled modes above this cutoff in the theoretical prediction to illustrate this numerical effect, while imposing a corresponding restriction reduces the discrepancies to approximately the $2\%$ level.

To further assess the numerical accuracy of the ray tracing, we decompose the shear field into its gradient (E-mode) and curl (B-mode) components using a spin-2 spherical harmonic transform. We then compare the corresponding power spectra with those of convergence and image rotation, respectively. In the weak-deflection limit, these quantities satisfy the full-sky geometric relations (e.g., \citealt{becker2013})
\begin{equation}
C_\ell^{EE}\simeq f_\ell C_\ell^{\kappa\kappa}, \qquad
C_\ell^{BB}\simeq f_\ell C_\ell^{\omega\omega},
\label{eq:lensing_geometric_consistency}
\end{equation}
where
\begin{equation}
f_\ell=\frac{(\ell+2)(\ell-1)}{\ell(\ell+1)}.
\end{equation}
Since all four power spectra are measured directly from the ray-traced lensing fields, these relations provide an internal consistency test independent of the theoretical predictions constructed above.

The lower panels of Figure~\ref{fig:lensing_validation} show the fractional deviations of the measured $C_\ell^{EE}/C_\ell^{\kappa\kappa}$ and $C_\ell^{BB}/C_\ell^{\omega\omega}$ ratios from their geometric expectation $f_\ell$, accounting for the smoothing of the power spectra. Both relations are satisfied at approximately the percent level across the full multipole range. The B-mode comparison is especially sensitive to numerical artifacts, as even a small leakage of E-mode power can contaminate the much weaker curl component of the shear field \citep{becker2013,takahashi2017}. We find little evidence of spurious B-mode power, and the geometric consistency between B-mode shear and rotation is maintained up to the harmonic cutoff.

\begin{figure}[t]
    \centering
    \includegraphics[width=\linewidth]{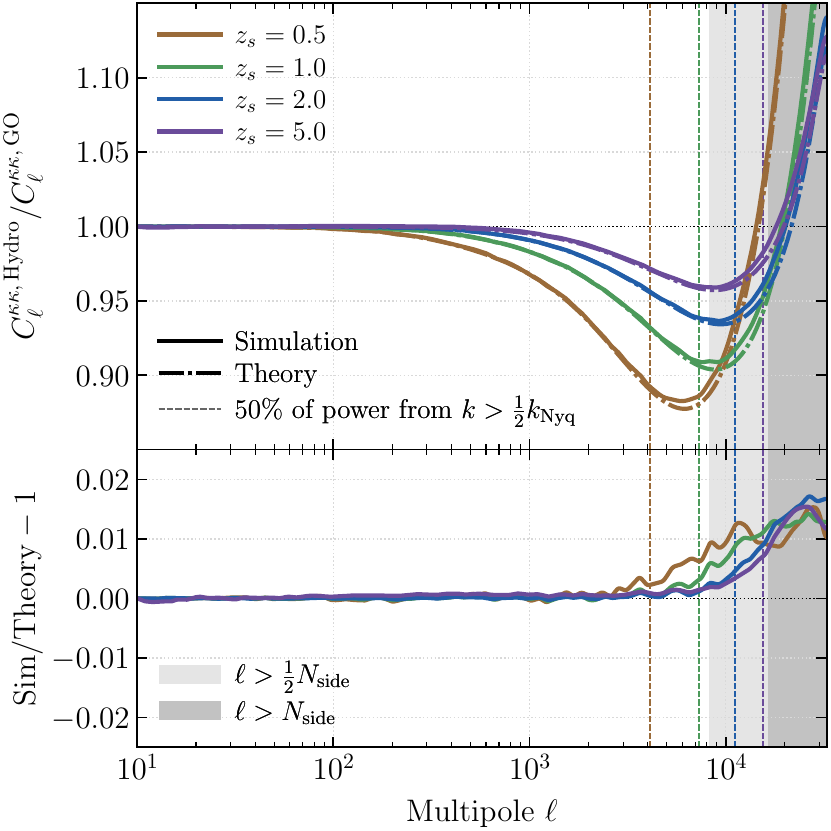}
    \caption{Baryonic response of the convergence power spectrum for the same four source redshifts as in Figure~\ref{fig:lensing_validation}, indicated by color. The upper panel shows the ratio of the hydrodynamic to gravity-only convergence power spectra measured from the ray-traced maps (solid curves) and the corresponding theoretical predictions constructed from the snapshot matter power spectra using \cref{eq:lensing_validation_kappa,eq:lensing_filtered_plane_power} (dash-dotted curves). The lower panel shows the fractional differences between measurements and theory. Vertical colored dashed lines and gray shaded regions indicate the same numerical resolution scales as in Figure~\ref{fig:lensing_validation}. The maximum baryonic suppression decreases from approximately $12\%$ at $z_s=0.5$ to $4\%$ at $z_s=5.0$. The theoretical predictions reproduce the measured response to sub-percent accuracy up to the respective particle-resolution indicators, with absolute fractional differences remaining below $2\%$ across the full multipole range shown.}
    
    \label{fig:lensing_response} 
\end{figure}

We now examine how the baryonic modifications to the total matter power spectrum discussed in Section~\ref{subsec:matter_stats} propagate into the gravitational lensing signal. For the same four source redshifts, Figure~\ref{fig:lensing_response} shows the baryonic response of the convergence power spectrum, defined as
\begin{equation}
R_\ell=\frac{C_\ell^{\kappa\kappa,{\rm Hydro}}}{C_\ell^{\kappa\kappa,{\rm GO}}}.
\label{eq:lensing_baryonic_response}
\end{equation}
The upper panel compares the response measured directly from the ray-traced maps with the corresponding theoretical prediction obtained by projecting the matter power spectra of the two simulations separately, accounting for their respective Wiener-filter responses. The lower panel shows the fractional difference between the measured and theoretically predicted baryonic response.

Baryonic effects on the convergence power are negligible on large angular scales for all four source redshifts, with a broad suppression at intermediate multipoles followed by an enhancement at higher $\ell$. This behavior mirrors the scale dependence of the three-dimensional matter power spectrum response shown in Figure~\ref{fig:ratio} and is consistent with the redistribution of matter by stellar and AGN feedback and by baryonic condensation on smaller scales. The transition to enhanced power occurs beyond the respective particle-resolution indicators marked by the vertical lines, where the lensing signal becomes increasingly sensitive to the numerical accuracy of small-scale matter clustering.

The maximum suppression decreases from approximately $12\%$ at $z_s=0.5$ to $4\%$ at $z_s=5.0$, while its location generally shifts to larger $\ell$. These trends reflect both the redshift evolution of the baryonic modifications to matter clustering and the larger transverse comoving scales probed at a given multipole as the characteristic lens distance increases. Even for the lowest source redshift, the suppression is weaker than the maximum of approximately $18\%$ seen in the matter power spectrum at $z=0$ in Figure~\ref{fig:ratio}, consistent with the weighted averaging over scales and redshifts along the line of sight. For sources at $z_s=2$, the convergence power remains suppressed by up to approximately $6\%$, even though the nonlinear matter power spectrum response at this redshift is predominantly positive, owing to the contribution of foreground structures at later cosmic epochs. Similar trends have been reported for \IllustrisTNG and \MTNG \citep{osato2021,ferlito2023}.

The theoretical prediction reproduces the measured baryonic response to sub-percent accuracy up to the respective particle-resolution indicators for all four source redshifts. At low multipoles, the residuals are substantially smaller than those in Figure~\ref{fig:lensing_validation}, as expected from the partial cancellation of cosmic variance when taking the ratio of power spectra from matched realizations. Toward higher multipoles, the measured ratio tends to exceed the theoretical prediction, although the absolute fractional differences remain below $2\%$ across the full range shown.

Overall, the recovery of the leading-order convergence and post-Born rotation power spectra, alongside the geometric consistency of the measured lensing fields, demonstrates the numerical accuracy of the ray tracing at approximately the percent level down to sub-arcminute scales. The measured baryonic response is also accurately predicted from the evolving three-dimensional matter power spectra, accounting for the numerical treatment of the lens planes. The \FRONTIERE lensing maps thus enable studies of the effects of baryonic physics on weak lensing observables with well-characterized ray-tracing accuracy and reduced cosmic variance through comparison with the matched gravity-only realization.

\section {Clustering on BAO Scales}\label{app:correlationfunction} 

\begin{figure}
\centering
\includegraphics[width=\linewidth]{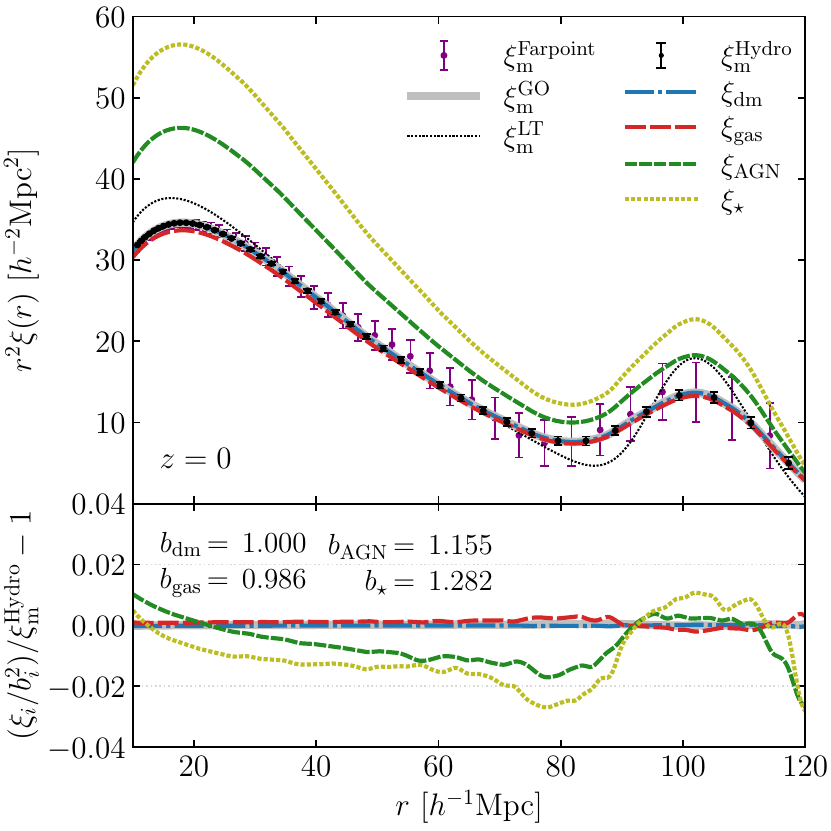}
    
    \caption{Real-space two-point correlation functions at $z=0$ for total matter in the \FRONTIERE\ hydrodynamic and matched gravity-only simulations, together with the dark matter, gas, stellar, and AGN components of the former. The upper panel shows $r^2\xi(r)$, with the linear theory prediction and the gravity-only \FARPOINT\ simulation \citep{frontiere2022farpoint} included for comparison. Error bars on the \FRONTIERE\ hydrodynamic and \FARPOINT\ measurements indicate Gaussian $1\sigma$ sampling uncertainties. The lower panel shows fractional differences relative to the hydrodynamic total matter for the individual components and matched gravity-only simulation; the component amplitudes are normalized by the squared large-scale biases measured from the power spectra in Section~\ref{subsec:matter_stats}. The larger \FRONTIERE\ volume significantly reduces sampling uncertainties relative to the $1\,h^{-1}\mathrm{Gpc}$ \FARPOINT\ simulation, while the individual components exhibit closely aligned BAO peaks and similar bias-normalized clustering over most of the BAO region.}
    \label{fig:cfunction}
\end{figure}

Large-volume cosmological simulations encompass the broad range of halo and galaxy populations relevant to modern surveys, while also improving the sampling of long-wavelength density modes needed for precise measurements of large-scale matter clustering. The baryon acoustic oscillation (BAO) feature provides a useful illustration of this advantage. We examine the real-space two-point correlation function on BAO scales at $z=0$ in \FRONTIERE, complementing the Fourier-space clustering measurements of Section~\ref{subsec:matter_stats}. We compute the correlation function of each matter component $i$ by Fourier transforming its measured power spectrum,
\begin{equation}
\xi_i(r)=\frac{1}{2\pi^2}\int dk\,k^2P_i(k)\frac{\sin(kr)}{kr}\exp(-k^2\sigma^2),
\end{equation}
where the Gaussian damping factor improves the numerical convergence of the integral \citep{kwan2015cosmic}. We adopt $\sigma=0.7\,h^{-1}\mathrm{Mpc}$, with the results on the large scales considered here insensitive to moderate variations in this smoothing width.

Figure~\ref{fig:cfunction} shows the resulting correlation functions, plotted as $r^2\xi(r)$, together with the linear theory prediction. The BAO feature is clearly recovered near $r\sim100\,h^{-1}\mathrm{Mpc}$, with the total matter distributions from the hydrodynamic and matched gravity-only simulations exhibiting nearly identical clustering on these scales. To illustrate the precision afforded by the \FRONTIERE\ volume, we also include the gravity-only \FARPOINT\ simulation \citep{frontiere2022farpoint}, which itself spans a sizeable $1\,h^{-1}\mathrm{Gpc}$ box, approximately 31 times smaller in volume. Although \FARPOINT\ clearly resolves the BAO feature, its considerably larger sampling uncertainties demonstrate the gain in precision achieved by extending the simulation volume well beyond the gigaparsec scale. The $1\sigma$ error bars are estimated using the Gaussian covariance approximation following \citet{heitmann2021}; these uncertainties are correlated between separations and should not be interpreted as errors on the BAO peak position.

The individual matter components exhibit similar correlation-function shapes, including closely aligned BAO peaks, but with different clustering amplitudes. As shown in Section~\ref{subsec:matter_stats}, these amplitude differences are largely described by constant relative biases on large scales, with stronger component-dependent departures emerging in the nonlinear regime. The lower panel of Figure~\ref{fig:cfunction} plots the fractional differences relative to the hydrodynamic total matter correlation function after accounting for the squared large-scale relative biases measured from the power spectra. As expected, the dark matter and gas components closely follow the total matter result, while the stellar and AGN components deviate by only a few percent over most of the BAO region.

The precise characterization of the intrinsic matter BAO feature is particularly valuable in \FRONTIERE, where the hydrodynamic simulation also provides a foundation for constructing mock spectroscopic survey data, such as galaxy redshift catalogs and Ly$\alpha$ forest absorption spectra. The acoustic scale recovered from these tracers can then be compared with that of the underlying matter field at the corresponding redshift within the same cosmological realization, providing a controlled setting for assessing how tracer bias and observational effects influence its inference.

\bibliography{bib}
\bibliographystyle{aasjournalv7}

\end{document}